%% file: main_arxiv.tex
\documentclass[reprint,superscriptaddress,amsmath,amssymb,aip,floatfix,showkeys,onecolumn]{revtex4-2}

\usepackage{amsmath}
\usepackage{amsfonts}
\usepackage{graphicx}

\usepackage{lipsum}

\usepackage{amsmath}
\usepackage{booktabs}
\usepackage{xcolor}
\usepackage{comment}
\usepackage{mathtools}
\usepackage[normalem]{ulem}
\usepackage{color,soul}
\usepackage{booktabs}
\usepackage{subfiles}

\newcommand*{\Boltzmann}{k_{\textnormal{B}}}

\begin{document}

\title{Anharmonic Lattice Free Energies of Molecular Crystals from Normalizing Flows and Fine-Tuned Machine Learning Interatomic Potentials}

\author{Harveen Kaur}
\affiliation{Thomas Young Centre and Department of Chemical Engineering, University College London, London WC1E 7JE, U.K.}
\author{Edgar Olehnovics}
\affiliation{Thomas Young Centre and Department of Chemical Engineering, University College London, London WC1E 7JE, U.K.}
\author{Venkat Kapil}
\affiliation{Department of Physics, University College London, London, WC1E 7JE, UK.}

\author{Matteo Salvalaglio}
\email{Matteo Salvalaglio, m.salvalaglio@ucl.ac.uk.}
\affiliation{Thomas Young Centre and Department of Chemical Engineering, University College London, London WC1E 7JE, U.K.}
\date{\today}

\begin{abstract}
\input{sections/0_abstract}
\end{abstract} 
\maketitle


\section{Introduction}
\input{sections/1_Introduction}

\input{sections/2_Theory_notationJ}\label{theory}

\section{Results and Discussion}\label{results}
\input{sections/3_Results}

\section{Conclusions}\label{sec:conclusions}
\input{sections/4_Conclusions}

\section{Data Availability Statement}
Data availability. Input molecular structures, trained MACE model parameters, and analysis scripts used to generate the results presented in this work will be made available through a public repository upon publication. Additional data are available from the corresponding author upon reasonable request.

\section{Acknowledgements}\label{sec:acknowledgments}
H.K. and M.~S. acknowledge funding from the HT-MATTER UKRI Frontier Research Guarantee Grant (EP/X033139/1). E.~O.~acknowledges funding from AbbVie. Large language models were used to assist in revising text and checking notation consistency. All scientific content, analysis, interpretations, and editorial choices are the authors’ own.

\bibliography{References}

\section*{Appendix A: Comparing Harmonic and NF Free Energies in Gas Phase}
\input{sections/6_Appendix_Derivation_Final_revised}

\newpage

\section*{Appendix B: X23 free energies, and overlap metrics}

\input{sections/7_Appendix_Results_Table}

\input{sections/8_Appendix_Metrics}

\clearpage
\newpage

\begin{center}
\large{\textbf{Anharmonic Lattice Free Energies of Molecular Crystals from Normalizing Flows and Fine-Tuned Machine Learning Interatomic Potentials: Supplementary Materials}} \\ 

Harveen Kaur$^1$, Edgar Olehnovics$^1$, Venkat Kapil$^2$, Matteo Salvalaglio$^{1,*}$\\

* m.salvalaglio@ucl.ac.uk\\
$^1$: {Thomas Young Centre and Department of Chemical Engineering, University College London, London, WC1E 7JE, UK.}
$^2$: {Department of Physics, University College London, London, WC1E 7JE, UK.}
\end{center}

\renewcommand\thefigure{S\arabic{figure}}
\renewcommand\thetable{S\arabic{table}}
\renewcommand\theequation{S\arabic{equation}}
\renewcommand\thesection{S\arabic{section}}

\subfile{Supplementary_joint}

\end{document}

%% file: sections/0_abstract.tex
Predicting thermodynamic stability of molecular crystals requires accurate free energy calculations where both the energetic and entropic contributions are estimated from first-principles-derived anharmonic potential energy surfaces. Traditionally, thermodynamic integration-based approaches are used for free energy estimation, but the need for multiple intermediate states to achieve sufficient configurational overlap between consecutive states under free energy perturbation makes these approaches computationally expensive, even for simulations using (fine-tuned) foundation machine learning interatomic potentials. In this work, we apply normalizing flows in combination with fine-tuned machine learning interatomic potentials to estimate first-principles-quality anharmonic free energy in a computationally efficient single-shot manner. We use fine-tuned MACE-MP0-b3 foundation models at the vdW-DF2 level to sample potential energy surfaces via classical NVT simulations, thereby including anharmonic energetic contributions. Samples from molecular dynamics were then used to train normalizing-flow models to obtain anharmonic entropic contributions. Anharmonic lattice free energies calculated using this approach are compared with the harmonic approximation, which acts as a baseline reference here. Across X23, anharmonic lattice free-energy corrections have a mean absolute magnitude of 0.81 kJ mol$^{-1}$, exceed 1 kJ mol$^{-1}$ for approximately 40\% of the systems, and are predominantly associated with entropic contributions (approximately 0.96 kJ mol$^{-1}$ of mean absolute magnitude), rather than energetic contributions (approximately 0.27 kJ mol$^{-1}$). These corrections are comparable to the free-energy differences separating competing molecular crystal polymorphs, highlighting the importance of accounting for anharmonicity when predicting their relative thermodynamic stability.

%% file: sections/1_Introduction.tex
Molecular crystals find applications in a variety of fields, including pharmaceuticals \cite{morissette_high-throughput_2004, lee_crystal_2011}, organic semiconductors \cite{sawatzki-park_highly_2023}, and optoelectronics \cite{wei_flexible_2024}. Highly-specific solid-state synthesis \cite{beran2023frontiers}, mechanical flexibility and versatility \cite{sawatzki-park_highly_2023, wei_flexible_2024} are some of the attributes that contribute to the active interest in molecular crystals in these fields. Thermodynamic stability of molecular crystals can be determined by estimating their free energies, also allowing one to distinguish between polymorphs, or crystal forms arising from a given molecular structure \cite{Bellucci_2020}. Polymorphs can differ on the order of $ 1 \text{ kJ mol}^{-1}$ \cite{nyman_static_2015}. A similar order of error can arise in free energy calculations from both energetic and entropic contributions, the choice of potential, (for example an empirical potential vs a first-principles potential energy surface (PES)), as well as the nature of anharmonic contribution included in the free energy estimates. 

Free energy perturbation (FEP) \cite{zwanzig} and its derivatives \cite{bennett_efficient_1976,shirts_mBAR_2008} can be used to calculate absolute free energies given an analytical reference; however, sufficient overlap between consecutive states is required to obtain a low-variance estimate. Thermodynamic integration (TI) \cite{Kirkwood1935} offers an alternative approach by integrating over ensemble-averaged energy changes along a continuous path connecting the reference and final state of interest. In the Einstein Crystal Method (ECM) \cite{frenkel1984new}, the reference is an Einstein crystal, where each particle is modelled as an independent harmonic oscillator. TI-based approaches have several limitations. In the case of an ill-behaved integrand between the reference and target states, regularization is needed for free energy estimation \cite{kapil_harmonic--anharmonic_2026}. These approaches are also computationally expensive, as multiple intermediate states connecting the reference and target states are generally needed for sufficient phase-space overlap, and the cost of sampling increases linearly with the number of intermediate states \cite{olehnovics_accurate_2025,lin_integrated_2026}. This becomes especially important when estimating free energies with ab-initio molecular dynamics (AIMD) simulations \cite{tuckerman_ab_1996}, where the electronic structure problem needs to be solved afresh at each timestep.

Targeted free energy perturbation (TFEP) \cite{jarzynski} is a generalisation of FEP, where an invertible map transforms the configuration space in reference to the target state (or vice versa), avoiding the need for multiple intermediate states. TFEP has been implemented using generative modelling approaches to optimise the parameters of a learnable map in order to obtain free energy estimates. This includes Boltzmann Generators \cite{noe_boltzmann_2019, rigid}, and their derivatives\cite{schebek_scalable_2025, klein_transferable_2025,hoffmann_boltzmann_2026}, normalizing flow architectures developed by Wirnsberger et al.\cite{wirnsberger_2020, wirnsberger_2022,wirnsberger_gibbs_2023}, Olehnovics et al. \cite{olehnovics_assessing_2024,olehnovics_accurate_2025,olehnovics_lattice_2026} and Rizzi et al. \cite{rizzi_free_2023}. Neural TI approaches \cite{ho_denoising_2020,mate_neural_2024} and non-equilibrium approaches based on stochastic interpolants have also been developed \cite{he_feat_2026} to estimate free energies. In the context of applications to molecular crystals, \citet{olehnovics_lattice_2026} learn the map for $\sim 3000$ degrees of freedom, obtaining free energies using Bennett Acceptance Ratio (BAR) reweighting \cite{bennett_efficient_1976}, albeit for configurations sampled from empirical potentials. Although normalizing flows reduce the cost associated with sampling intermediate states, the architecture of \citet{olehnovics_lattice_2026} still requires configurations and energies sampled from the target state. The accuracy and computational efficiency of this approach have been extensively benchmarked against conventional free-energy perturbation methods in previous work \cite{olehnovics_accurate_2025,olehnovics_lattice_2026}. To reduce the cost associated with sampling configurations at the electronic structure level of theory, foundation MLIPs \cite{yuan_foundation_2026} can be fine-tuned to the required level of theory and can be used directly for sampling, taking only a fraction of the cost compared to AIMDs.

In this work, we combine machine learning interatomic potentials (MLIPs), specifically MACE-MP-0b3 foundation models fine-tuned at the vdW-DF2 level \cite{pia_accurate_2025} and normalizing flow architectures based on \citet{olehnovics_lattice_2026} to obtain lattice free energies under the NVT ensemble of the X23 dataset, a diverse set of small molecular crystals with intermolecular interactions including dispersion forces and hydrogen bonding \cite{reilly_understanding_2013}. The lattice free energy contributions consist of anharmonic free energies of the solids under the centre-of-mass constraint and total free energy contributions from gases incorporating translational, vibrational, and rotational free energy contributions, where the momentum contribution, as well as translational and rotational DOFs, are accounted for exactly. Anharmonic vibrational configurational space approximated under the NF representation is transformed to that under the Eckart projection for gases, which is consistent with the harmonic reference calculation to draw the baseline comparison. The free energy associated with this transformation is evaluated using Hessians calculated at potential energy minima of the gas-phase structures, making it accurate to harmonic order. Based on our calculations for the X23 dataset, we conclude that anharmonic entropic correction is significant on the scale that separates polymorphs ($ \sim 1 \text{ kJ mol}^{-1}$), demonstrating the need for anharmonic entropy estimation.

%% file: sections/2_Theory_notationJ.tex
\section{Lattice Free Energy: Theory and Methods}

The lattice free energy of a molecular crystal, by analogy with the \emph{lattice energy}\cite{7th_blind_test_structure_generation,reilly2016report}, is defined as the free-energy change associated with the transition of a molecule from the gas phase to the crystalline phase. It is calculated as: 

\begin{align}\label{Eqn: latt anharm}
    \Delta F_{\mathrm{latt}} =  F_{\mathrm{tot, solid}} / n_{\mathrm{mol}} -  F_{\mathrm{tot, gas}},
\end{align}

where $F_{\mathrm{tot, solid}}$ is the free energy of a supercell of $n_{\mathrm{mol}}$ molecules, and $F_{\mathrm{tot, gas}}$ is the total free energy of an isolated molecule. 

It is useful to split the lattice free energy into its energetic and entropic contributions, and is given as follows:
\begin{align}\label{Eqn: Anharm latt FE}
    \Delta F_{\mathrm{latt}} &= \Delta U_{\mathrm{latt}} - T\Delta S_{\mathrm{latt}} \\
    &= \Delta E_{p,\mathrm{ latt}} + U_{\mathrm{kin, solid}} - U_{\mathrm{kin, gas}} - T\Delta S_{\mathrm{latt}} \\
    & = \Delta E_{p,\mathrm{ latt}} + \frac{(3N_{\mathrm{solid}} - 3)}{2 \beta n_{\mathrm{mol}}} - \frac{(3N_{\mathrm{gas}})}{2 \beta} - T\Delta S_{\mathrm{latt}}
\end{align}

where $\Delta U_{\mathrm{latt}}$ is the internal energy difference between the solid and gas, while $\Delta E_{p,\mathrm{latt}}$ is the potential energy difference obtained here from MD. $U_{\mathrm{kin, solid}} - U_{\mathrm{kin, gas}} = \frac{(3N_{\mathrm{solid}} - 3)}{2 \beta n_{\mathrm{mol}}} - \frac{(3N_{\mathrm{gas}})}{2 \beta}$ is added, which is the difference in kinetic contribution from the solid (scaled by $n_{\mathrm{mol}}$)  and gas respectively. The solid has a constrained COM while all $3N$ DOFs are accounted for in the reported total gaseous free energy. This exclusion of rigid translation modes in internal energy and free energy estimation for the solids is performed by convention \cite{togo_first_2015}. In the thermodynamic limit, the kinetic terms would cancel, but as the unit cells are fairly small, the kinetic energy contribution is explicitly taken into account here.

\subsection{Lattice free energy from Normalizing Flows}

The crystal free energy term of Eq.~\ref{Eqn: latt anharm}, $F_{\mathrm{tot, solid}}=  F_{\mathrm{conf, solid}} + F_{\mathrm{kin, solid}}$, accounts for both configurational and kinetic contributions. The configurational contribution includes $U_{\mathrm{solid}}(\mathbf{R}_0)$, the potential energy of the optimsied geometry of the solid at 0 K. Here we compute the configurational contribution with NF-based FE calculations ($F_{\mathrm{tot:conf, solid}}^{\mathrm{NF: Anharm}}$), while adopting the analytical contribution for the kinetic part, yielding the expression: 
\begin{equation}\label{Eqn: Anharm solid}
    F_{\mathrm{tot, solid}}^{\mathrm{NF: Anharm}} =  F_{\mathrm{tot:conf, solid}}^{\mathrm{NF: Anharm}} -\frac{1}{\beta}\left[\sum_{i=1}^{N} \log\left  (\frac{2 \pi m_i}{\beta {h^2}}\right )^{\frac{3}{2}}   + \log\left  (\frac{2 \pi M}{\beta {h^2}}\right )^{\frac{3}{2}} \right]
\end{equation}

where $m_i$ is the mass of atom $i$, $M$ is the total mass of the system, and $h$ is Planck's constant. 

Accurate estimates of the configurational contribution $F_{\mathrm{tot:conf, solid}}$ require evaluating the configurational partition function of molecular crystal polymorphs at finite temperature, while retaining full anharmonic and conformational fluctuations effects. In this work, targeted \cite{jarzynski,wirnsberger_2020} free energy calculations\cite{olehnovics_accurate_2025,olehnovics_lattice_2026} are used to evaluate the configurational contribution $F_{\mathrm{tot:conf, solid}}^{\mathrm{NF:Anharm}}$. More in detail, we adopt a targeted free energy calculation framework in which \emph{targeting} is achieved with a normalizing flow (NF) model \cite{olehnovics_accurate_2025,olehnovics_lattice_2026}, and free energies are computed with the BAR free-energy estimator \cite{olehnovics_assessing_2024,pre_deepBAR,deepBAR}.

The term $F_{\mathrm{tot, gas}}$ in Eq. \ref{Eqn: latt anharm} is the free energy of a molecule in the gas phase under rigid rotor approximation. It consists of translational ($F_{\mathrm{trans, gas}}$), rotational ($F_{\mathrm{rot, gas}}$) and vibrational ($F_{\mathrm{vib, gas}}$) contribution as well as the potential energy minimum $U_{\mathrm{gas}}(\mathbf{R}_0)$. $F_{\mathrm{vib, gas}}$ can be further divided into $F_{\mathrm{vib, gas}} = F_{\mathrm{vib:conf, gas}} + F_{\mathrm{vib:kin, gas}}$, where $F_{\mathrm{vib:conf, gas}}$ and $F_{\mathrm{vib:kin, gas}}$  correspond to vibrational configurational and vibrational kinetic free energy components, respectively.

\begin{align} \label{Eqn: Anharm tot gas}
    F_{\mathrm{tot, gas}} &\approx F_{\mathrm{trans, gas}}+ F_{\mathrm{rot, gas}} +F_{\mathrm{vib, gas}} + U_{\mathrm{gas}}(\mathbf{R}_0)
\end{align}

$F_{\mathrm{tot, gas}}$ using NF models is referred to as $F_{\mathrm{tot, gas}}^{\mathrm{NF:Anharm}}$. For non-linear molecules using the three-atom anchor frame, it is estimated as follows:

\begin{align}\label{eq: Anharm gas}
F_{\mathrm{tot, gas}}^{\mathrm{NF:Anharm}}
    &\approx F_{\mathrm{trans, gas}}+ F_{\mathrm{rot, gas}}
    + F_{\mathrm{vib:kin, gas}}^{\mathrm{cart,eck}} + F_{\mathrm{vib:conf, gas}}^{\mathrm{NF:Anharm,eck}}  + U_{\mathrm{gas}}(\mathbf{R}_0) \\
    &\approx F_{\mathrm{trans, gas}}+ F_{\mathrm{rot, gas}}
    + F_{\mathrm{vib:kin, gas}}^{\mathrm{cart,eck}} \notag\\
    &\quad + F_{\mathrm{vib:conf, gas}}^{\mathrm{NF:Anharm,anc}} + U_{\mathrm{gas}}(\mathbf{R}_0)
    + \beta^{-1}\log J_{\mathrm{anc}\leftarrow\mathrm{cart}} .
\end{align}

$F_{\mathrm{trans, gas}}$, $F_{\mathrm{rot, gas}}$ and the vibrational kinetic contribution $F_{\mathrm{vib:kin, gas}}^{\mathrm{cart, eck}}$ are exact (see Appendix \ref{App: Eckart} for kinetic contribution expression) . The superscripts $"\mathrm{cart, eck}"$ and $"\mathrm{anc}"$ denote Cartesian measure in the Eckart frame and the anchored Cartesian measure, respectively. Here, the anchored measure refers to the coordinate measure associated with the \textit{Cartesian Block} (CB) and internal coordinate-based representation implemented by \citet{olehnovics_lattice_2026}. The NF/BAR estimate $F_{\mathrm{vib:conf, gas}}^{\mathrm{NF:Anharm,anc}}$ is obtained in the anchored measure. The forward volume factor $J_{\mathrm{anc}\leftarrow\mathrm{cart}}$ takes the Eckart projected Cartesian measure to the anchored measure. To express the anchored NF/BAR estimate Eckart-projected Cartesian measure, we use the volume factor at the minimum and add $\beta^{-1}\log J_{\mathrm{anc}\leftarrow\mathrm{cart}}$. The opposite conversion, from the Eckart-projected harmonic reference to the anchored measure, subtracts this term.

At the relaxed minimum, the correction follows directly from the reduced Hessians in the two measures:
\begin{equation}\label{Eqn: Jacobian corr eck to anc}
\log J_{\mathrm{anc}\leftarrow\mathrm{cart}}
=\frac12\log\!\left(
\frac{\det\widetilde{\mathbf H}_{\mathrm{cart, eck}}}
     {\det\widetilde{\mathbf H}_{\mathrm{anc}}}
\right).
\end{equation}
Here $\widetilde{\mathbf H}_{\mathrm{cart, eck}}=\beta\ell_0^2\mathbf H_{\mathrm{cart, eck}}$ and $\widetilde{\mathbf H}_{\mathrm{anc}}=\beta\ell_0^2\mathbf H_{\mathrm{anc}}$, with $\ell_0=1\,\mathrm{nm}$. Where $\mathbf H_{\mathrm{cart, eck}}$ is obtained from Eckart-projected Hessian and $\mathbf H_{\mathrm{anc}}$ by rotating the Cartesian Hessian into the anchor frame and retaining the free components. Appendix A presents a derivation and numerical validation of this comparison.

The lattice free energy is then calculated using Eqn. \ref{Eqn: latt anharm}, with free energies of the solid and gas estimated from NF, i.e. $F_{\mathrm{tot, solid}} = F_{\mathrm{tot, solid}}^{\mathrm{NF:Anharm}}$ and $F_{\mathrm{tot, gas}} = F_{\mathrm{tot, gas}}^{\mathrm{NF:Anharm}}$. 

NFs learn a bijective transformation between the configurational Boltzmann distribution of a molecular state (here, a crystal; in the next section, a gas molecule) and a normalised analytical reference distribution. 
For a polymorphic macrostate $i$, characterised by a configurational Boltzmann distribution $p_i(\mathbf{r}) =  \frac{\exp(-\beta E_p(\mathbf{r}))}{Z_i} $, where $E_p(\mathbf{r})$ is the atomistic potential energy and $Z_i$ is the configurational partition function, the normalizing flow defines an invertible map $M_{i\leftrightarrow0}$ between supercell configurations $\mathbf{r}$ and latent variables sampled from a simple base distribution $p_0$, also named \emph{prior}. In practice, the reference state was chosen to be a uniform distribution over the latent representation coordinates, allowing the learned model to express the configurational density analytically via the Jacobian of the transformation. The \emph{posterior} distribution for state $i$, in configurational space, $q_i$ is thus defined as: 
\begin{equation}\label{eq:qi}
q_i(\mathbf{r}) = Z_0^{-1}\left|\det \frac{\partial M_{i\leftrightarrow0}(\mathbf{r};\Theta)}{\partial\mathbf{r}}\right|,
\end{equation}

where $\Theta$ denotes the trainable model parameters and $Z_0 = 2^{n}$ is the partition function of the base distribution, where $n = 3N-3$ for solids and $n = 3N-6$ for gases ($n = 3N-5$ DOFs linear gas molecules). The model is trained directly on equilibrium molecular dynamics data by maximising the likelihood of configurations sampled from the physical Boltzmann ensemble. It has been shown that this is equivalent to minimising the Kullback–Leibler divergence between $q_i$ and $p_i$\cite{noe_BG_2019}. Since the likelihoods are exact and analytically tractable, the resulting model can be rigorously incorporated within standard free-energy estimators. The BAR reweighting is performed as follows:

\begin{align}\label{Eqn: BAR}
    \left\langle\sigma\left(E_{p,i}- (-\log q_i) - F_{\mathrm{vib:conf, i}}^{\mathrm{NF: Anharm}}\right)\right\rangle_{\mathrm{MD}} = \left\langle\sigma\left(-\log q_i- (E_{p,i}) + F_{\mathrm{vib:conf, i}}^{\mathrm{NF: Anharm}}\right) \right\rangle_{\mathrm{NF}},
\end{align}

where $i$ refers to the specific macrostate of interest (solid, gas phase, etc.), $q_i$ is the posterior computed from Eq. \ref{eq:qi} using a model trained by example on MD data generated for macrostate $i$, and $\sigma$ is the Fermi function ( $1/(1+ \exp{(x)}$). Equation \ref{Eqn: BAR} applies in the case of an equal number of samples from BG and NF, but more general expressions exist \cite{bennett}. The subscript MD implies averaging over configurations sampled from MD, while NF implies averaging over samples generated from the \textit{posterior} distribution. NF model choice is made based on the criterion stated in Section \ref{sec: training details}.

A key feature of our implementation of the NF model defining $M_{i\leftrightarrow0}(\mathbf{r};\Theta)$ \cite{olehnovics_accurate_2025,olehnovics_lattice_2026} is a physically informed representation layer that separates translational, rotational, and conformational degrees of freedom before applying the trainable coupling transformations. Internal coordinates, quaternion-derived rotational variables, and centre-of-mass-free translational coordinates are transformed independently, reducing the learning complexity while preserving exact invertibility. The trainable component of the map employs spline-coupling layers with shared parameters across crystallographically analogous molecules in the supercell, together with intermolecular attention mechanisms that explicitly couple molecular environments across the lattice.  This architecture enables the model to learn highly correlated anharmonic configurational distributions in supercells containing up to $3\times10^3$ degrees of freedom. 
Moreover, using BAR, the free-energy estimate remains formally rigorous provided sufficient overlap exists between the learned and target ensembles. Because the flow already captures most of the relevant configurational probability mass, the overlap problem becomes substantially easier than in conventional alchemical approaches such as the ECM\cite{olehnovics_accurate_2025,olehnovics_lattice_2026}, which require sampling multiple intermediate thermodynamic states. 

Unlike the harmonic or quasi-harmonic approximations, this framework does not assume Gaussian fluctuations around a reference minimum and naturally captures the effect of conformational flexibility, multimodal torsional distributions, and anharmonic intermolecular correlations within $F_{\mathrm{vib:conf, solid}}^{\mathrm{NF:Anharm}}$. 
For consistency across methods, systems, and representations, we evaluate configurational free energies using a unit reference length. Using SI units to define the reference, for a solid we subtract $(3N-3)\ln 10^{-9}$ from the $\beta$-scaled free energy defined in Eq. \ref{Eqn: Anharm solid}.

\subsection{Deviation from the Harmonic Lattice Free Energy} 

NF-enabled targeted free energy estimators enable the systematic evaluation of anharmonic contributions to the thermodynamic stability of a crystalline lattice. To evaluate such a contribution, we shall start by writing the \emph{harmonic} free energy of an isolated molecule and of a crystalline solid. 

Within the harmonic approximation, the potential energy surface is expanded to the second order around an equilibrium configuration $\mathbf{R}_0$, such that $U(\mathbf{R}) \approx U(\mathbf{R}_0) + \tfrac{1}{2} (\mathbf{R}-\mathbf{R}_0)^T \mathbf{H} (\mathbf{R}-\mathbf{R}_0) $, where $ \mathbf{H} $ is the Hessian matrix. Diagonalising the mass-weighted Hessian yields independent normal modes with frequencies ${\omega_i}$, allowing the system to be treated as a collection of harmonic oscillators.

The free energy of a solid under the harmonic approximation in the classical limit is given by: 

\begin{align}\label{Eqn: Harmonic FE solid}
    F^{\mathrm{Harm}}_{\mathrm{tot, solid}} = \frac{1}{\beta}\sum_{i=4}^{3N} \log {(\hbar\omega_i \beta)} + U_{\mathrm{solid}}(\mathbf{R}_0),
\end{align}
where $\omega_i$ is the phonon frequency for mode $i$ in radians obtained through diagonalisation of the dynamical matrix \cite{gonze_dynamical_1997} (obtained here using phonopy \cite{togo_first_2015}) and $U_{\mathrm{solid}}(\mathbf{R}_0)$ is the potential energy minimum of the solid. It is included here to make  $F^{\mathrm{Harm}}_{\mathrm{tot, solid}}$ comparable to $F^{\mathrm{NF: Anharm}}_{\mathrm{tot, solid}}$.

Analogous to Eq. \ref{Eqn: Anharm tot gas}, within the rigid rotor approximations, the total \emph{Harmonic} free energy of gas molecules includes translational and rotational contributions:

\begin{align}\label{Eqn: Harmonic FE gas}
    F^{\mathrm{Harm}}_{\mathrm{tot, gas}}&\approx F_{\mathrm{trans, gas}}+ F_{\mathrm{rot, gas}} + F_{\mathrm{vib, gas}}^{\mathrm{Harm,eck}} + U _{\mathrm{gas}}(\mathbf{R}_0),
\end{align}

In the classical limit, the vibrational contribution to the Helmholtz free energy in gas phase is computed similarly to that in the solid and is given by $ F_{\mathrm{vib, gas}}^{\mathrm{Harm,eck}} =  1/\beta\sum_i \log (\hbar \omega_i \beta)$, differing in the number of DOFs for vibrational modes (consistent with NF treatment). $U_{\mathrm{gas}}(\mathbf{R}_0)$ is included to make it comparable to $F^{\mathrm{NF: Anharm}}_{\mathrm{tot, gas}}$. The configurational part of this harmonic reference is already in the Eckart frame used in Eq.~\ref{eq: Anharm gas}.

The harmonic lattice free energy can be obtained by applying Eq. \ref{Eqn: latt anharm} with the harmonic counterparts with a similar expression to that of the anharmonic lattice free energy as follows:
\begin{align}\label{Eqn: Harm latt fe}
        \Delta F_{\mathrm{latt}}^{\mathrm{Harm}} &= \Delta U_{\mathrm{latt}}^{\mathrm{Harm}} - T\Delta S_{\mathrm{latt}}^{\mathrm{Harm}}\\
        &= U_{\mathrm{ solid}}^{\mathrm{Harm}}(\mathbf{R}_0)+ \frac{(3N_{\mathrm{solid}} -3)}{ \beta n_{\mathrm{mol}}} - U_{ \mathrm{gas}}^{\mathrm{Harm}}(\mathbf{R}_0) - \frac{(3N_{\mathrm{gas}} -6)}{ \beta} - \frac{3}{ \beta}- T\Delta S_{\mathrm{latt}}^{\mathrm{Harm}}
\end{align}
where $\frac{(3N_{\mathrm{solid}} -3)}{ \beta n_{\mathrm{mol}}}$ is the vibrational internal energy contribution to the solid scaled by the number of molecules and $\frac{(3N_{\mathrm{gas}} -6)}{ \beta} - \frac{3}{ \beta}$ is the translational, rotational and vibrational internal energy contribution of the non-linear gas molecule under the equipartition principle. For carbon dioxide, the translational, rotational and vibrational contributions equal $\frac{(3N_{\mathrm{gas}} -5)}{ \beta} - \frac{5}{ 2\beta}$ instead. 

The anharmonic correction to the lattice free energy is calculated as:  
\begin{align}\label{Eqn: Anharm corr latt FE}
    \Delta \Delta F_{\mathrm{latt}}^{\mathrm{NF: Anharm, Harm}} &= \Delta F_{\mathrm{latt}}^{\mathrm{NF: Anharm}} - \Delta F_{\mathrm{latt}}^{\mathrm{Harm}} \\
    &=  \Delta U_{\mathrm{latt}}^{\mathrm{NF:Anharm}} - \Delta U_{\mathrm{latt}}^{\mathrm{Harm}}    -T\Delta S_{\mathrm{latt}}^{\mathrm{NF: Anharm}} + T\Delta S_{\mathrm{latt}}^{\mathrm{Harm}} \\
    &= \Delta \Delta U_{\mathrm{latt}}^{\mathrm{NF: Anharm, Harm}} - T \Delta \Delta S_{\mathrm{latt}}^{\mathrm{NF: Anharm, Harm}}   ,
\end{align}

Although the harmonic approximation provides a widely used baseline for estimating lattice free energies of crystalline solids due to efficiency and often qualitative reliability, this approximation neglects anharmonic effects arising from finite-temperature fluctuations, molecular flexibility, and collective motions, which are particularly pronounced in molecular crystals. As a result, harmonic estimates can significantly misrepresent energetic and entropic contributions to lattice stability, especially in systems with soft modes, large-amplitude librations, or conformational disorder. These limitations become evident when comparing harmonic predictions with fully anharmonic approaches, where deviations are often dominated by entropic terms. Consequently, although the harmonic approximation remains a useful reference and a computationally inexpensive screening tool, it is insufficient for quantitatively accurate free energy predictions in complex molecular materials.

\subsection{Training Details}\label{sec: training details}
\begin{figure}[ht]
    \centering
    \includegraphics[width=1.0\linewidth]{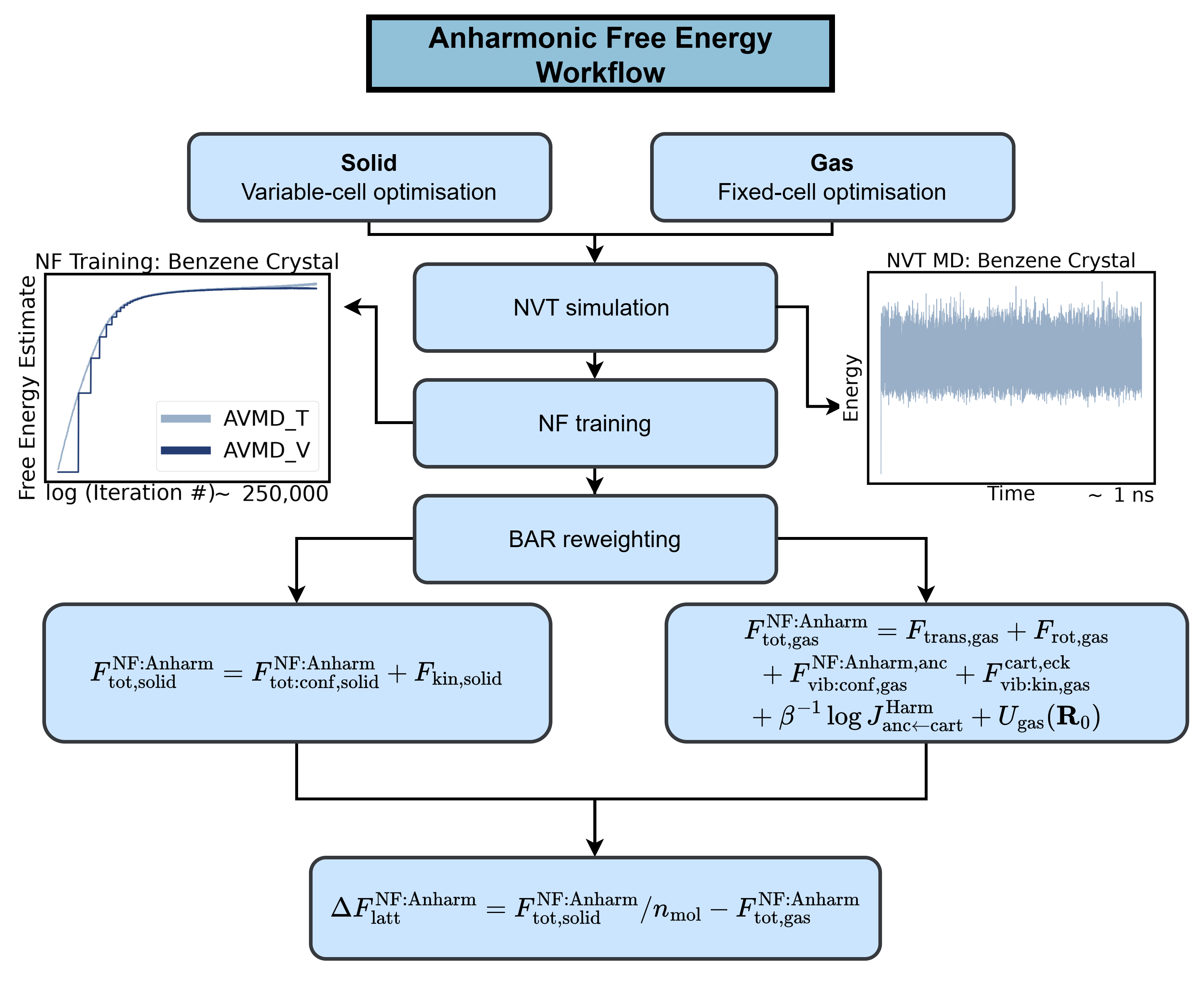}
    \caption{Workflow adopted to obtain anharmonic lattice free energies of the X23 dataset. Geometry optimisation was performed on geometries obtained from \citet{della_pia_how_2024}, except for the hexamine solid, which was obtained from the training set in \citet{pia_accurate_2025}. Classical NVT simulation was performed using the Langevin algorithm with \textit{ase} and i-PI. NF training was performed using the architecture of \citet{olehnovics_lattice_2026} except for carbon dioxide (see Section \ref{sec: training details}). The BAR calculation was performed to obtain the vibrational configurational free energy for the solid and gas. Lattice free energy was calculated by subtracting the anharmonic free energy of an isolated molecule from that of the crystalline solid. To allow comparison with the harmonic reference, the anchored NF/BAR configurational free energy of an isolated molecule is converted to Eckart projected Cartesian measure by adding $\beta^{-1}\log J_{\mathrm{anc}\leftarrow\mathrm{cart}}$.}
 \label{fig: Anharmonic FE workflow}
\end{figure}

Figure \ref{fig: Anharmonic FE workflow} shows the workflow used to obtain the anharmonic lattice free energies of molecular crystals. Using the configurations and their respective potential energies from the NVT simulation, separate NF models were trained for each solid and gaseous system. Training was performed with 199,000 configurations (skipping the first 10000 steps). 250,000 iterations of training were performed with a training: validation split of 80:20. Each iteration drew 1000 configurations randomly from the training data, training with two coupling layers and attention heads, except for carbon dioxide. Solid carbon dioxide has 3 atoms per molecule, so the training of the solid used the architecture from \citenum{olehnovics_accurate_2025}, which does not implement attention heads. For the carbon dioxide molecule, we used a Cartesian-based representation instead to account for $(3N-5)$ DOFs. The coordinates of C were set to [0,0,0], O1 to $[d_1,0,0]$ where $d_1$ is the C-O distance and O2 coordinates are given by $[a_2, b_2, c_2]$. This accounts for the four DOFs expected in a carbon dioxide molecule. The number of spline coupling layers was also set to two. Training was performed for 4000 iterations for both the solid and gaseous states of carbon dioxide. The NF model was used to generate 5000 configurations at every 50$^{\mathrm{th}}$ iteration, along with an entropy estimate for each configuration, and 5000 configurations were randomly selected from the validation set. The \textit{posterior} distribution closest to the target distribution was determined using the largest AVMD\_V estimate, which stands for 'AVerage on MD Validation data'. AVMD\_V \cite{olehnovics_assessing_2024} gives a lower bound to the free energy estimate of the target distribution. The \textit{posterior} distribution does not necessarily equal the target distribution and, therefore, BAR reweighting was performed to obtain the vibrational configurational free energy of the system to obtain a low-variance FE estimate using Eqn \ref{Eqn: BAR}. The lattice free energies were calculated using Eqns \ref{Eqn: latt anharm}, \ref{Eqn: Anharm solid} and \ref{eq: Anharm gas}.  Cyanamide has a nitrile group which is close to linear; in this case, the upper bound for bond angles was changed from $\pi$ to $\pi +10^{-5}$ as bond angle calculations were limited by the calculation precision. The log of the bond-angle Jacobian at $\log \sin{\theta}$ diverges as $\theta$ approaches $\pi$. Therefore, the lower bound for $\log \sin{\theta}$ was set to $10^{-8}$. This restriction was implemented for solid and gas-phase cyanamide alike.  With the default lower bound of $10^{-8}$ for angles in conformational DOFs, we set the lower bound to $10^{-4}$ for the solid phase of carbon dioxide, and it is a global constant. It also changes the bound in the CB to $[10^{-4}$, $\pi - 10^{-4}]$. The hemisphere representation of the quaternion also implements the same bounds for $\theta_0$ and $\theta_1$ calculations \cite{olehnovics_accurate_2025}, as well as the log Jacobian calculation associated with the representation. We implemented this restriction for the solid, which limits the accuracy of learning the transformation to a uniform distribution; hence, the poor overlap observed for cyanamide (see SI) for solid is a limitation of the current architecture. Although carbon dioxide suffers from a similar limitation to cyanamide, better overlap in potential energy distribution between MD and generated configurations is observed. To circumvent limitations with the orientational representation of linear molecules in the case of carbon dioxide, we used a Cartesian representation\cite{olehnovics_accurate_2025}, so no such restriction was needed.

\subsection{Classical MD using MLIPs}
To calculate the absolute free energy of solids and gases in the X23 Dataset, configurational sampling for each system needs to be performed. The MLIPs fine-tuned by Della Pia et al. \cite{pia_accurate_2025} were used to approximate the PES of the crystals and gaseous systems. This was achieved by performing an NVT simulation on optimised solid and gas phase geometries. The protocol for geometry optimisation and NVT sampling is given below: 
\subparagraph{Solid} The initial geometries used in this work were taken from \citet{della_pia_how_2024}, except for the hexamine crystal unit cell, which was obtained from \citet{pia_accurate_2025} (a single hexamine molecule in the unit cell \cite{della_pia_how_2024} cannot be used for training NF: 2 or more molecules in the unit cell are required). Variable cell geometry optimisation of the solid was performed under a FixedSymmetry constraint, with a maximum force converged to $10^{-5} \mathrm{eV} / \AA$ using \textit{UnitCellFilter} and the $QuasiNewton$ algorithm. Following this, fixed cell geometry optimisation was performed using \textit{QuasiNewton} algorithm with a maximum force converging to $10^{-5} \mathrm{eV / \AA}$.  
NVT simulation with constrained COM was performed using the i-PI engine and MACE calculator implemented in \textit{ase}. The simulations were performed for $\sim 1 \text{ ns}$ with $0.5 \text{ fs}$ timstep. Configurations were stored every tenth step. Target temperature (given in Table \ref{tab:fe_results_temp_n_mol}) was maintained using a Langevin thermostat with a coupling time constant of $100 \text{ fs}$.  
\subparagraph{Gas} Fixed cell geometry optimisation of the gaseous systems in the X23 dataset was performed using the \textit{QuasiNewton} algorithm, with the maximum force converged to $10^{-8} \mathrm{eV / \AA}$. Small random noise of the order $\sim 0.001 \mathrm{\AA}$ was added to remove any imaginary modes, and a further geometry optimisation using the LBFGS algorithm was performed with a maximum force constraint of $10^{-5} \mathrm{eV / \AA}$ or 20,000 steps. These geometries were then used to perform NVT simulations using the protocol outlined in the solid without implementing periodic boundary conditions. 

%% file: sections/3_Results.tex
The X23 dataset comprises molecular crystals characterised by a variety of functional groups, such as carboxylic acid groups (acetic and succinic acid), nitrile groups (cyanamide), and conjugated rings (anthracene, benzene, naphthalene). Polymorphs of oxalic acid, alpha and beta, also appear in the X23 dataset, making them useful candidates for comparing relative thermodynamic stabilities based on anharmonic lattice free energies. Using the MACE-MP-0b3 fine-tuned models from \citenum{pia_accurate_2025}, we first show that the sampling level accessible with MLIPs, while substantially lower than that accessible with classical potentials \cite{olehnovics_lattice_2026}, is sufficient to effectively train NF-based maps for targeted FE calculations. 

\subsection{Training NF Models}

\begin{figure}[ht]
    \centering
    \includegraphics[width=1.0\linewidth]{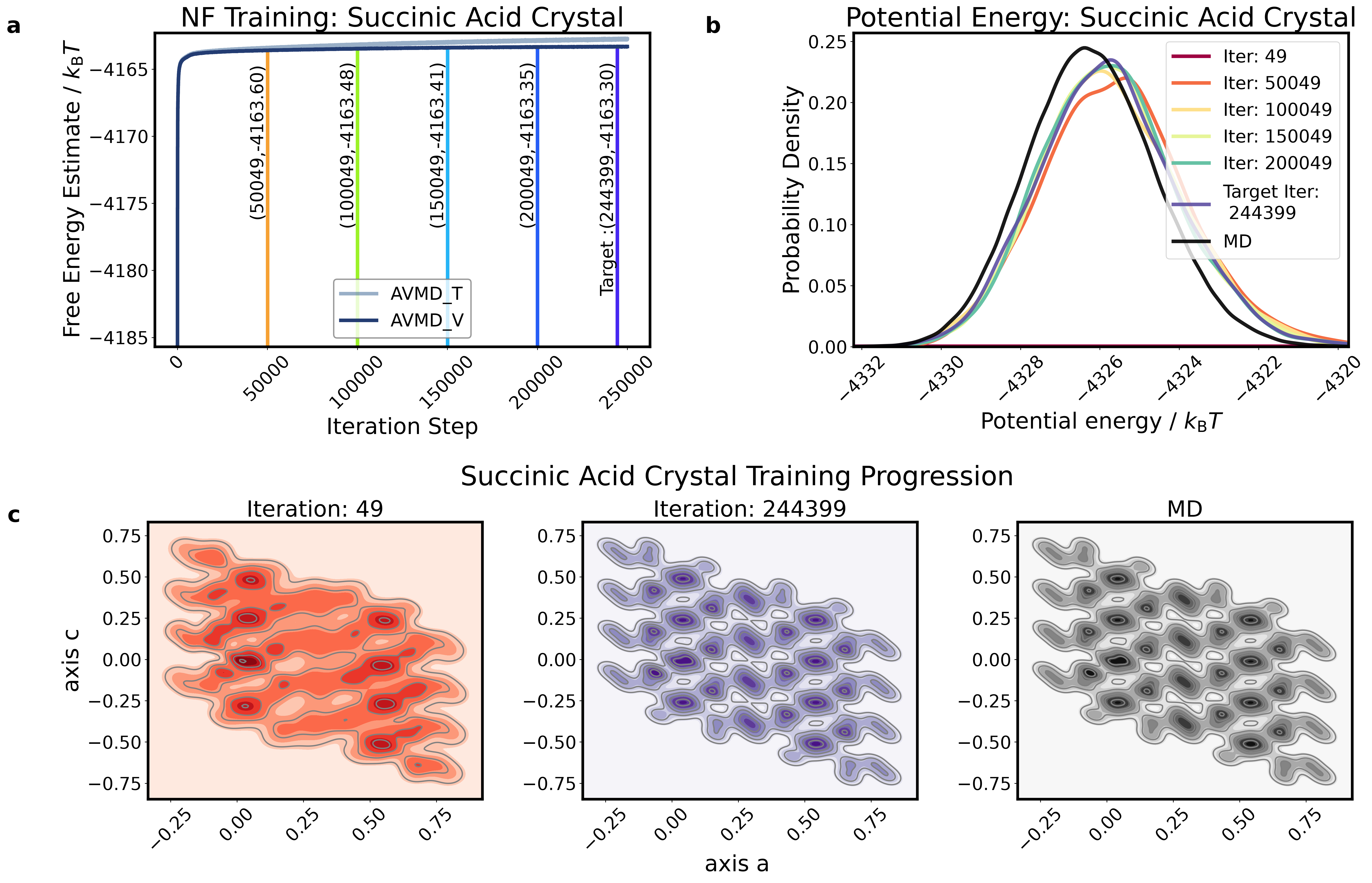}
    \caption{Training progression of succinic acid crystal is shown in the figure. \textbf{a}: NF models trained from NVT MD configurations. 250,000 batches were trained in total; each batch trained on 1000 configurations. The target model used for calculating the vibrational configurational free energy of the solid was chosen based on the highest AVMD\_V, corresponding to the free energy estimate of the validation data. \textbf{b}: Potential energy distribution of succinic acid crystal configurations generated using NF (in color, with the same colors corresponding to the specified iterations in \textbf{a}) and MD (in black). For clarity, the potential energy distribution shown here includes the 0.01$^{st}$ to 97.8$^{th}$ percentiles of the data points. \textbf{c}: Training progression of succinic acid crystal, showing probability density plots in \textit{ac} plane of succinic acid crystal. Fractional coordinates are used along both axes a and c. 'MD' represents a subsample (5000 randomly chosen configurations) of NVT simulation configurations and is shown here to qualitatively compare NF-learned density with MD. } 
    \label{fig:suc_acid_training}
\end{figure}

\subparagraph{Training NF-based maps from MLIP-generated data} For all the molecular crystals and gas-phase molecules of the X23 dataset, NF models were trained to obtain anharmonic lattice free energies using Eq. \ref{Eqn: Anharm latt FE}. The training progression of one of the systems, succinic acid crystal containing 8 molecules in the unit cell, is shown in Figure \ref{fig:suc_acid_training}. Figure \ref{fig:suc_acid_training}\textbf{a} shows the AVMD\_V and AVMD\_T plots ('V' for Validation data and 'T' for training data) as a function of the number of iterations performed to train the model. AVMD\_V plateaus toward the last 50,000 iterations, and the highest AVMD\_V, corresponding to the lower bound of the free energy estimate, corresponds to iteration 244399. As training progresses, AVMD\_T diverges from the AVMD\_V estimate because the NF model learns the training data rather than the target distribution. Figure \ref{fig:suc_acid_training}\textbf{b} shows that the potential energy overlap between configurations generated by NF and MD does not differ significantly from iteration 50049 onward and that no iteration can perfectly reproduce the potential energy distribution from MD. However, given sufficient overlap, BAR reweighting can be performed to obtain low-variance free energy estimates of the target distribution of the succinic acid crystal. Figure \ref{fig:suc_acid_training}\textbf{c} displays a qualitative comparison of the \textit{ac} plane projection of the succinic acid crystal, comparing the NF \textit{posterior} distribution at the beginning (iteration 49), at the target iteration (iteration 244,399) and the target distribution labelled MD, represented by calculating the probability density in the \textit{ac} plane using 5000 randomly selected samples from MD. The projection from the target iteration qualitatively matches the target distribution significantly better compared to the NF unlearned distribution at iteration 49. Differences between the MD and target iteration are observed in the \textit{ac} projection; hence, the need for reweighting is warranted, as shown by the imperfect potential energy overlap in Figure \ref{fig:suc_acid_training}\textbf{b}. 

\subparagraph{NF configurations and Potential Energy Overlap: X23 Dataset}
The SI reports training curves for all solids, as well as the potential energy overlap between the target distribution and the \textit{posterior} trained on the X23 dataset. Density plots of potential energy from NF-trained model (5000) configurations and randomly subsampled MD ($1\,\mathrm{ns} \sim 199000 $) configurations of size 5000 are shown, covering 99.95\% of the data unless otherwise stated. On average, $\sim 0.30\%$ of configurations have potential energy outside the MD potential energy range. Some systems have configurations with positive potential energy (including the potential energy minimum): acetic acid, cyanamide, and ethylcarbamate. Cyanamide has a nitrile bond, which, being linear, is not efficiently represented by our current model. Regardless, the fraction of configurations outside the MD potential energy range is $0.42 \%$ for acetic acid, $0.28 \%$ for cyanamide, and $0.18 \%$ for ethylcarbamate. These systems show weaker overlap with the MD potential energy density, especially cyanamide and ethylcarbamate. However, a few outliers significantly distort the density curve, and the BAR overlap is still sufficient to output a free energy with an error on the order of $10^{-2} \text{ kJ mol}^{-1}$. The overlap matrix \cite{klimovich_guidelines_2015} outputs 0.30, 0.23 and 0.37 for acetic acid, cyanamide and ethylcarbamate as the off-diagonal components measuring the probability of finding a microstate from the MD distribution in the NF distribution. While the recommended value is as low as $\sim 0.03$ when a low-variance estimate is obtained \cite{klimovich_guidelines_2015}, the values lie comfortably above this threshold for all solid- and gas-phase systems. For gas-phase molecules of the X23 molecular crystals, the fraction of configurations with potential energy outside the MD range, based on the 5000 configurations generated by NF models, averages to $\sim 0.25 \%$. Cyanamide, ethylcarbamate, and succinic acid have configurations with positive potential energy, and the percentage of potential energies outside the MD range corresponds to 0.04, 0.38, and 2.30\% for these molecules, respectively. For succinic acid, the fraction of configurations with positive potential energy is 0.24\%. For these systems and 1,4-cyclohexanedione, we report the overlap matrix to quantify overlap between the \textit{posterior} and target distributions, given the apparent poor energy-density overlap. The off-diagonal output evaluates to 0.39, 0.49, 0.41, and 0.39 for 1,4-cyclohexanedione, cyanamide, ethylcarbamate, and succinic acid.  Given the low variance in the BAR estimate of free energy of order  $10^{-2} \text{ kJ mol}^{-1}$ or better for all systems in the X23 dataset, accompanied by sufficient overlap from the overlap matrix, the free energy estimates reported here can be used for lattice free energy calculations regardless of poorer overlap in potential energy density due to outliers. The off-diagonal components of the overlap matrix for all solids and gases in the X23 dataset are provided in Table \ref{Tab: overlap matrix contribution} for reference. 

\subsection{Anharmonic Free Energies: Solid and Gas}
\begin{figure}[ht]
    \centering
    \includegraphics[width=1.0\linewidth]{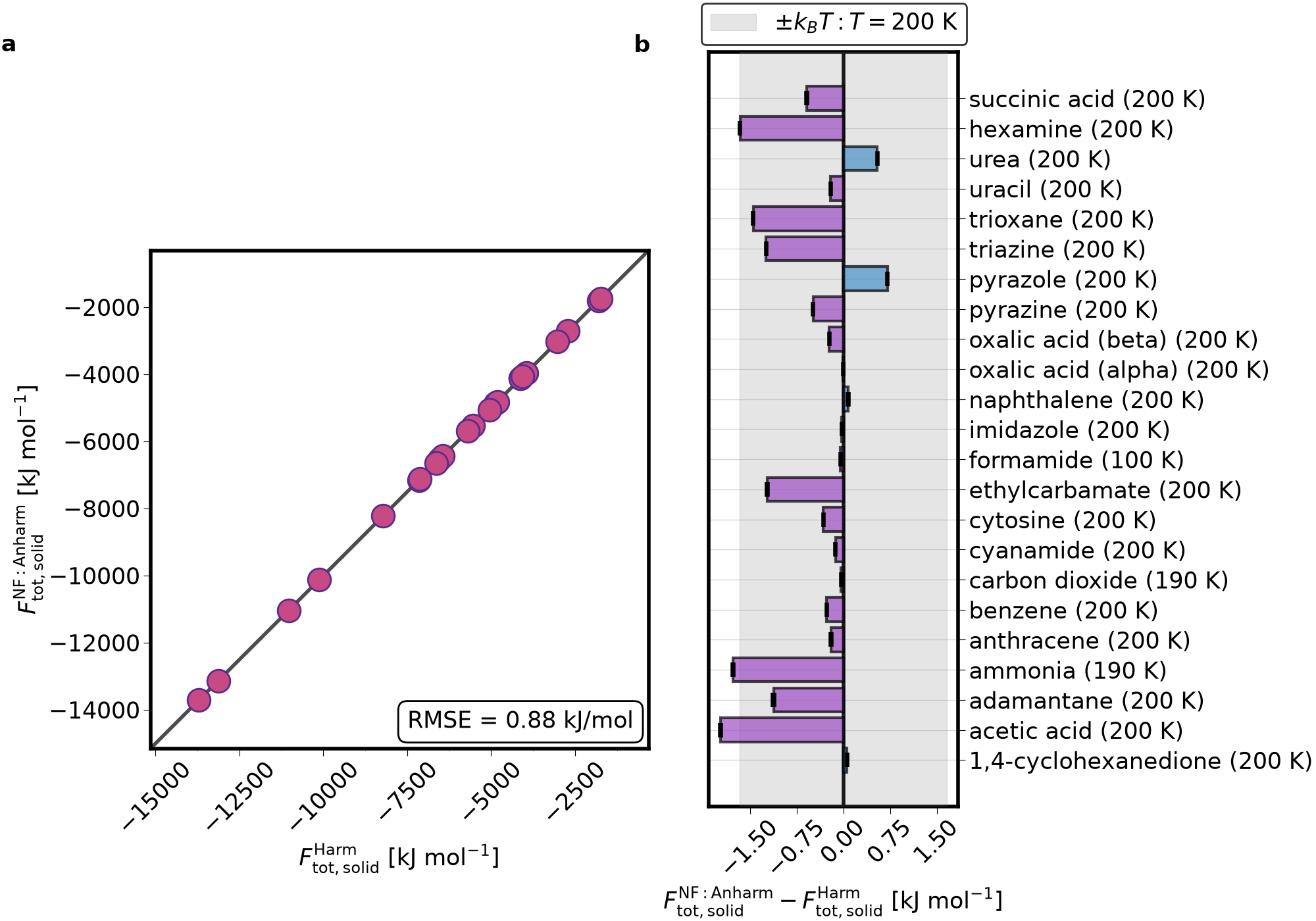}
    \caption{Comparison between anharmonic (NF + BAR reweighting) and harmonic free energy of the solid phase of the X23 dataset presented in \textbf{a}: as a parity plot and \textbf{b}: as a bar plot of the anharmonic correction to the harmonic reference. The underlying PES was modelled by using fine-tuned MLIPs from \citet{pia_accurate_2025}. The free energy differences are reported here scaled by the number of molecules in the solids, in units of $\text{kJ mol}^{-1}$. All systems used the representation outlined in \citet{olehnovics_accurate_2025,olehnovics_lattice_2026}. See Section \ref{sec: training details} for training details.}
    \label{fig:solid NF output}
\end{figure}

Anharmonic lattice free energy requires evaluating the solid- and gas-phase free energy contributions. The anharmonic total free energy of the solid per molecule calculated using Eq. \ref{Eqn: Anharm solid} was compared to the harmonic reference, and the corresponding free energy difference is reported in Figure \ref{fig:solid NF output}. The root mean squared error (RMSE) between $F_{\mathrm{tot,solid}}^{\mathrm{NF:Anharm}}$ and $F_{\mathrm{tot,solid}}^{\mathrm{Harm}}$ is $\sim 0.88 \text{ kJ mol}^{-1}$ as reported in Figure \ref{fig:solid NF output}\textbf{a}, which can be significant when comparing polymorphs with free energy differences of the order of $\sim 1 \text{ kJ mol}^{-1}$. The free energy difference between the analytical harmonic and machine learned anharmonic approximations for the solid can be seen more clearly in Figure \ref{fig:solid NF output}\textbf{b}, where the free energy difference lies in the range of $-1.97 \text{ kJ mol}^{-1}$ for acetic acid and $0.71 \text{ kJ mol}^{-1}$ for pyrazole. As shown in Fig. \ref{fig:solid NF output}\textbf{b}, most systems have negative free energy differences, implying that anharmonicities tend to stabilize crystalline solids. Exceptions to this observation are urea and pyrazole, where the opposite effect is observed, and naphthalene and 1,4-cyclohexanedione, characterised by anharmonic-harmonic free energy differences only slightly positive, (0.06 and 0.08 $ \text{ kJ mol}^{-1}$, respectively), implying that the harmonic approximation is accurate for modelling these systems at the simulated temperature (200 K).

\begin{figure}[ht]
    \centering
    \includegraphics[width=1.0\linewidth]{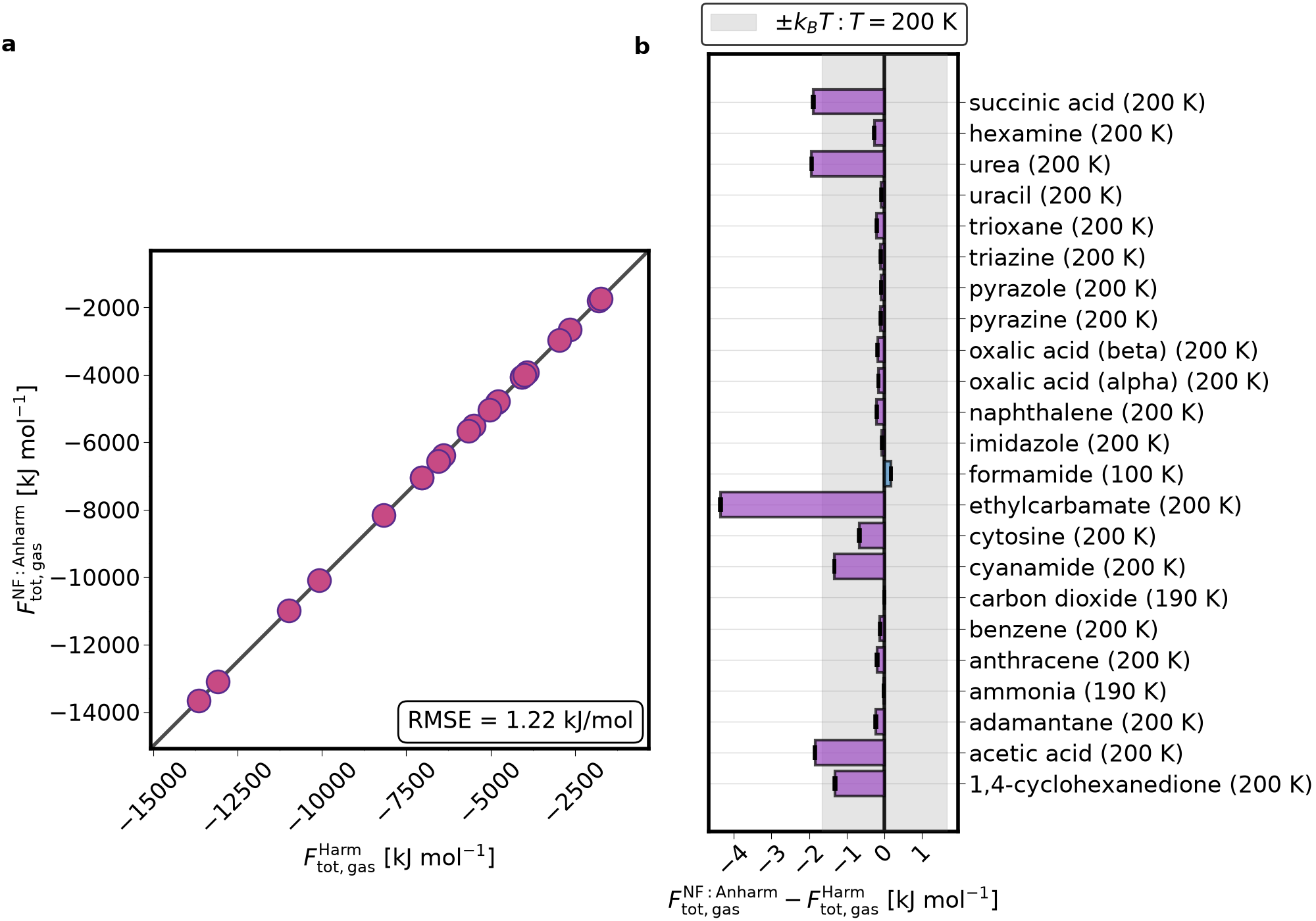}
    \caption{Total free energy of the gaseous molecules of the X23 dataset compared under anharmonic (NF+BAR) and harmonic approximation, presented \textbf{a}: as a parity plot and \textbf{b}: as a bar plot of the anharmonic correction to the harmonic reference. Only the vibrational configurational contribution was approximated by the NF model. The remaining contributions are the same for harmonic and anharmonic comparisons, except for an extra correction term needed to transform between the vibrational space under the NF representation and that under Eckart conditions. The underlying PES was approximated by using MACE-MP-0b3 models fine-tuned at the vdW-DF2 level as obtained from ~\citet{pia_accurate_2025}. Except for the carbon dioxide molecule (see Section \ref{sec: training details} for details about representation), all molecules used the NF architecture from \citet{olehnovics_lattice_2026}. }
    \label{fig:gas NF output}
\end{figure}

The total free energy of gas molecules calculated using the harmonic and anharmonic (NF+BAR) approaches (see Eqs. \ref{eq: Anharm gas} and \ref{Eqn: Harmonic FE gas}) is shown in Figure \ref{fig:gas NF output}. An RMSE of $1.22 \text{ kJ mol}^{-1}$ (Figure \ref{fig:gas NF output}\textbf{a}) is reported between the total anharmonic and harmonic free energies for the X23 molecules, which is larger in magnitude than for the solid. 

Such a strong average deviation from the harmonic limit is dominated by a few cases characterised by anharmonic degrees of freedom, as highlighted by a negative free energy difference in Figure \ref{fig:gas NF output}\textbf{b}. For instance, the anharmonic free energy contribution from ethylcarbamate, $-4.35 \text{ kJ mol}^{-1}$, is the largest among the gas-phase systems. This contribution reflects flexibility in torsional DOFs, also observed for acetic and succinic acid, with corrections of $-1.84$ and $-1.90$ $\text{kJ mol}^{-1}$, respectively. The same argument, however, does not support the deviations observed for urea, where the significant anharmonic free-energy correction for the gas molecule is $-1.94 \text{ kJ mol}^{-1}$.   Conjugated systems, including planar rings such as benzene, imidazole, naphthalene, pyrazine, pyrazole, triazine and uracil, have low flexibility and an average anharmonic correction of $-0.11\,\text{kJ mol}^{- 1} $ to the total gas-phase free energies. An average anharmonic correction of  $-0.18\,\text{kJ mol}^{-1}$ is reported for anthracene, oxalic acid (alpha) and oxalic acid (beta), which, although also conjugated, have marginally larger anharmonic contributions. 1,4-cyclohexanedione, adamantane, trioxane and hexamine are rings or cage-like structures. Trioxane takes a chair conformation and has an anharmonic correction of ($-0.20\text{ kJ mol}^{-1}$), while adamantane also has a smaller anharmonic correction, possibly due to the rigidity imposed by more bonds and stress points ($-0.24\,\text{kJ mol}^{-1}$) compared to 1,4-cyclohexanedione ($-1.32\,\text{kJ mol}^{-1}$). Formamide (100 K) has a small positive anharmonic correction, implying that the harmonic approximation overestimates the stability of the gaseous species at the temperature investigated here. Finally, ammonia and carbon dioxide have corrections smaller than $ -0.03\,\text{kJ mol}^{-1}$ at 190 K, implying that the harmonic approximation suffices to compute the free energy at the temperature investigated for these systems. Although the free energies reported here are system-specific, the trends across the data indicate that greater conformational flexibility, is qualitatively associated with larger anharmonic free-energy corrections.

\subsection{Lattice Free Energies}
\begin{figure}[h]
    \centering
    \includegraphics[width=1.0\linewidth]{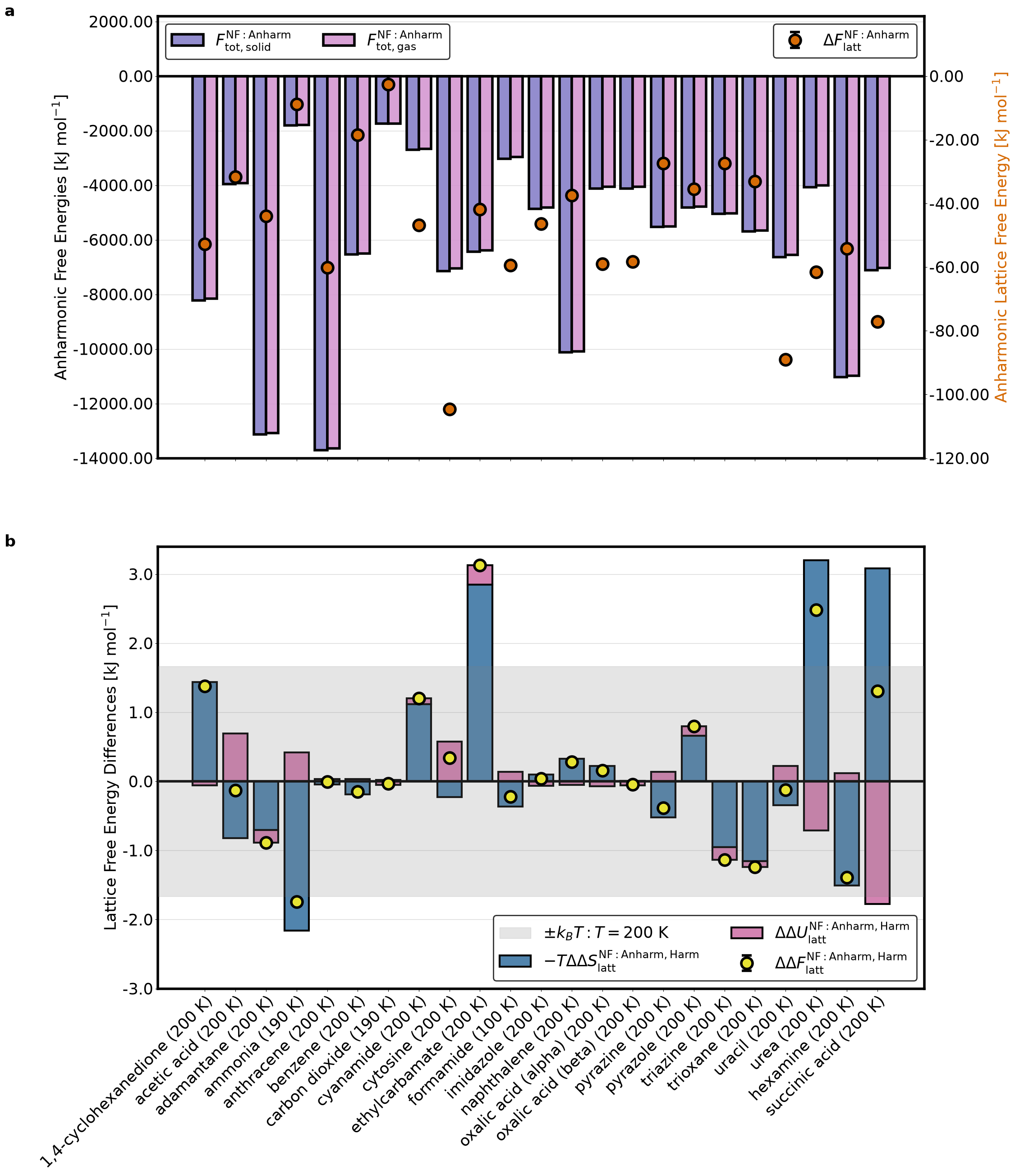}
    \caption{Lattice free energies of the X23 dataset \textbf{a}: The anharmonic free energies of solids and gases were calculated by training NF models for estimating the vibrational configurational contribution. Absolute free energies calculated according to Eqs. \ref{Eqn: Anharm solid} and \ref{eq: Anharm gas} are reported in the figure along with the lattice free energies of the X23 dataset. \textbf{b}: Anharmonic lattice free energy correction to the harmonic approximation for the X23 dataset. The energetic and entropic contributions to the anharmonic contributions are also shown in the figure. The horizontal axis provides the system name as well as the temperature used for performing MD simulations in brackets.}
    \label{fig:latt_fe_anharm_harm}
\end{figure}

Figure \ref{fig:latt_fe_anharm_harm}\textbf{a} reports the anharmonic lattice free energies, along with their solid and gaseous components, calculated using Eqs. \ref{Eqn: Anharm solid}, \ref{eq: Anharm gas}, and \ref{Eqn: Anharm latt FE}. All lattice free energies in the X23 dataset are negative, indicating that the solid phase is more stable at the temperature conditions investigated. An ideal gas correction term of $\Boltzmann T$ in $\text{ kJ mol}^{-1}$ was subtracted from anharmonic lattice free energy of carbon dioxide to obtain a Gibbs lattice free energy estimate of $ -4.22\text{ kJ mol}^{-1}$ at 190 K. The solid phase is predicted to be more stable under the given conditions \cite{span_new_1996}, which is consistent with the conclusion from the anharmonic lattice free energy calculation performed under the current approach. However, the entropic contribution from thermal expansion was omitted here. The stability of the oxalic acid alpha and beta polymorphs in the X23 dataset can also be compared based on anharmonic lattice free energies calculated using NF models trained for each polymorph and the gaseous molecules separately. Oxalic acid beta has a larger lattice free energy by $0.76 \text{ kJ mol}^{-1}$, while the harmonic approximation predicts a slightly larger difference of $0.96 \text{ kJ mol}^{-1} $ for the same. Thus, the anharmonic correction accounts for a $\sim 21\%$ decrease in the predicted difference, but both approaches predict oxalic acid alpha to be more stable. Although the free energies compared here were scaled by the number of molecules, oxalic acid alpha and beta had four and two molecules in the unit cell, respectively. Therefore, the comparison may have finite-size effects that affect one form more than the other, which is a limitation of the comparison drawn here. 
The anharmonic lattice free energy correction calculated using Eq. \ref{Eqn: Anharm corr latt FE} with the anharmonic free energy calculated using NF models for solids and gases and the harmonic lattice free energy calculated as outlined in the previous section is shown in Figure \ref{fig:latt_fe_anharm_harm}\textbf{b}. The anharmonic lattice free energy correction can be further divided into energetic and entropic contributions, as shown in the figure, to distinguish the significance of energetic and entropic anharmonic corrections in determining thermodynamic stability. Overall, the energetic anharmonic correction is smaller (a mean absolute magnitude of $ 0.27 \text{ kJ mol}^{-1}$) for all the molecular crystals in the X23 compared to the entropic contribution ( $ 0.96 \text{ kJ mol}^{-1}$). For some of the conjugated rings, anthracene, benzene, naphthalene, and imidazole, the anharmonic energetic contribution is negligible ($\sim 0.05 \text{ kJ mol}^{-1}$ mean absolute magnitude). 
The largest anharmonic entropic correction is observed for urea, $3.20  \text{ kJ mol}^{-1}$, which arises from $0.56 \text{ kJ mol}^{-1}$ from the solid and negative of $-2.63 \text{ kJ mol}^{-1}$ from the gas, therefore stabilising the gas. Ammonia has the largest negative entropic contribution of $-2.16 \text{ kJ mol}^{-1}$ instead and stabilises the solid phase at 190 K. From Figure \ref{fig:latt_fe_anharm_harm}\textbf{b}, the range of anharmonic lattice free energy corrections lies from $-1.75 \text{ kJ mol}^{-1}$ for ammonia to $3.13 \text{ kJ mol}^{-1}$ for ethylcarbamate, which is the same order of magnitude separating polymorphs. Thus, anharmonic free-energy corrections are necessary to determine thermodynamic stability accurately, and both energetic and entropic contributions must include anharmonicity to differentiate between polymorphs. 

\subsection{Training Cost}
\begin{figure}[ht]
    \centering
    \includegraphics[width=1.0\linewidth]{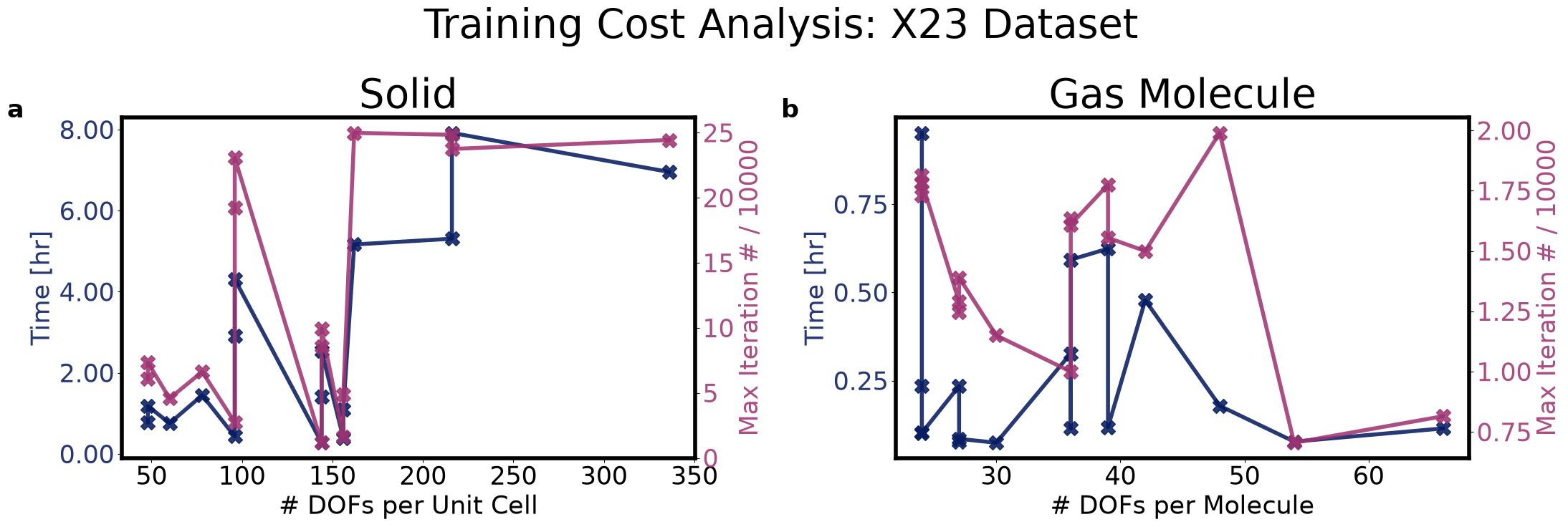}
    \caption{Training time and number of batches required to obtain estimates of the lower bound to the free energy obtained by training NF models for \textbf{a}: solid phase; \textbf{b}: gas-phase molecule of the X23 dataset. Training time and iterations required, which are reported here, are based on employing Tesla-V100-PCIE-32GB GPUs.}
    \label{fig:GPU_costs_solid_and_gas}
\end{figure}

Training of the NF models was performed using the Myriad Cluster and NVIDIA RTX PRO 6000 (for carbon dioxide and cyanamide) at UCL. In the Myriad cluster, Tesla-V100-PCIE-32GB GPUs were used for training most systems. Exceptions include gaseous systems (adamantane and anthracene) and crystalline systems (imidazole and naphthalene), which used NVIDIA A100 GPUs with 80 GB of memory. Crystalline systems: formamide and hexamine used  NVIDIA-A100-PCIE-40GB instead. To assess how the lower-bound free-energy estimate and training time depend on the number of DOFs in solid and gaseous systems, Figure \ref{fig:GPU_costs_solid_and_gas} summarises the NF model training time for systems trained on Tesla-V100-PCIE-32GB. Training time and maximum iterations corresponding to the highest AVMD\_V follow a similar trend overall; however, no systematic relation between molecular size and training cost can be established. The complexity of molecular systems goes beyond the raw number of DOFs; hence relatively higher training costs can be observed for systems with fewer DOFs. In solids, pyrazole with 216 DOFs takes the longest time to train an efficient model to be used in free energy calculations ($\sim 7.9$ hours). Triazine, with 162 DOFs per unit cell, requires the highest number of iterations to obtain an estimate of its free energy with accptable errorbars, at 249,899. This is close to the iteration limit imposed for solids, but sufficient overlap between the target and \textit{posterior} distributions is achieved, as reported in the effect overlap metric in Table \ref{Tab: overlap matrix contribution} (see Appendix A). As expected, the training of configurational maps for computing free energy estimates of gas molecules is overall significantly cheaper compared to training maps for solids. In the gas phase, 1,4-cyclohexanedione with 48 DOFs requires the most iterations (19,949), while acetic acid requires the longest overall training time at $\sim 1$ hour. 

%% file: sections/4_Conclusions.tex
In this work, we demonstrate that normalizing flows, combined with Bennett acceptance ratio (BAR) estimation and fine-tuned machine-learned interatomic potentials, provide an efficient approach to computing anharmonic lattice free energies of molecular crystals. We applied this framework to the complete X23 dataset, using MACE-MP-0b3 models fine-tuned at the vdW-DF2 level to describe the potential energy surfaces of both crystalline and isolated molecular systems. By combining normalising-flow-based estimates of configurational free energies with the corresponding energetic contributions, we obtained anharmonic lattice free energies with statistical uncertainties typically of the order of 0.01 kJ mol\(^{-1}\). The calculations were performed in the NVT ensemble, enabling a consistent comparison with harmonic reference free energies and isolating the effects of anharmonicity at fixed volume.

An important methodological aspect of this work is the consistent treatment of configurational measures in the harmonic reference and anharmonic free-energy calculations. The harmonic reference free energies were evaluated analytically, accounting for the transformation between Eckart-projected Cartesian coordinates and the anchored Cartesian representation used by the normalizing flows. We independently validated this treatment by constructing harmonic potentials directly in anchored coordinates, sampling the corresponding distributions using normalizing flows, and comparing the resulting BAR free-energy estimates with the analytical harmonic references (see Appendix A). This validation establishes the numerical consistency of the reference-state implementation, including contributions from fluctuations away from equilibrium configurations, and ensures that the harmonic and anharmonic free energies are evaluated using the same configurational measure.

Our results show that anharmonic contributions to lattice free energies are significant but strongly system-dependent. Across the 23 systems, the mean absolute anharmonic correction is 0.81 kJ mol\(^{-1}\). Nine of the 23 systems exhibit corrections exceeding 1 kJ mol\(^{-1}\) in magnitude. The corrections range from -1.75 kJ mol\(^{-1}\) for ammonia to +3.13 kJ mol\(^{-1}\) for ethylcarbamate, demonstrating that anharmonicity can either stabilise or destabilise the crystalline phase relative to the isolated molecule. Decomposition of the lattice free-energy corrections into energetic and entropic contributions reveals that the latter are generally more important, with average magnitudes of approximately 0.96 and 0.27 kJ mol\(^{-1}\), respectively. These results indicate that accounting for anharmonicity in the potential energy alone is insufficient: the associated changes in the configurational distribution and entropy can dominate the resulting free-energy correction.

The magnitude of these contributions is comparable to the free-energy differences that commonly separate competing molecular crystal polymorphs. For the two oxalic acid polymorphs included in X23, anharmonicity reduces the predicted free-energy difference from 0.96 to 0.76 kJ mol\(^{-1}\), without changing their relative stability. This example illustrates how anharmonic corrections can quantitatively alter polymorph stability predictions, even when the harmonic approximation provides the correct ordering. 

The present calculations nevertheless have limitations. Using relatively small simulation cells may introduce finite-size effects, while the fixed-volume treatment neglects thermal expansion. Moreover, nuclear quantum effects \cite{zhang_neural_2025, zhang_quantum_2025} are not included in the classical configurational sampling, and the accuracy of the resulting free energies remains dependent on the underlying machine-learned potential. 

Overall, this study establishes a framework for computing anharmonic free energies using normalizing flows and fine-tuned foundation-model potentials and provides a systematic quantification of anharmonic lattice free-energy corrections across X23. The results demonstrate that these corrections are frequently comparable to the energy differences relevant to polymorph stability, with configurational entropy playing a particularly important role. Beyond the present dataset, the approach offers a route towards finite-temperature thermodynamic benchmarks for machine-learned interatomic potentials, complementing existing assessments based primarily on potential energies and structural properties.

%% file: sections/6_Appendix_Derivation_Final_revised.tex
\subsubsection*{A.1 Configurational measure}
Only the vibrational configurational free energy $F_{\mathrm{vib:conf,gas}}$ of Eq.~\ref*{eq: Anharm gas} is estimated with a normalizing flow (NF) and the BAR estimator. Within the rigid-rotor approximation, all other terms factor out and are analytical~\cite{McQuarrie2000}. The harmonic reference and the NF/BAR estimate evaluate the same quantity, but they integrate over internal configurations in different coordinate systems, characterised by a different measure. By configurational measure, we mean the normalised reference volume element used for this integration. For a chosen reference volume element $\mathrm d\mu$, the internal configurational partition function and free energy are
\begin{equation}\label{eq: internal configurational reference}
Z^{\mathrm{conf}}=\int_{\Gamma} e^{-\beta U (\mathbf{r})}\,\mathrm d\mu (\mathbf{r}),\qquad
F^{\mathrm{conf}}=-\beta^{-1}\log Z^{\mathrm{conf}},
\end{equation}
where $\Gamma$ is the set of the $n=3N-6$ dimensional internal configurations of a non-linear molecule with $N$ atoms. Reference scales make the volume element and the partition function dimensionless. This Appendix defines the factor necessary to consistently convert the coordinate measure, and thus the partition function and ultimately $F_{\mathrm{vib:conf,gas}}$, computed in the harmonic approximation to that adopted in NF calculations.

\subsubsection*{A.2 Harmonic reference: Eckart frame}\label{App: Eckart}
Let $\mathbf r_0$ be the relaxed geometry, $U_0=U(\mathbf r_0)$, $\mathbf H$ the Cartesian Hessian at $\mathbf r_0$, and $\mathbf M$ the diagonal mass matrix. The harmonic reference uses standard normal-mode analysis~\cite{Wilson1955}, in which the six rigid translations and rotations are projected out of the mass-weighted Hessian $[ \mathbf M^{-1/2}\mathbf H\mathbf M^{-1/2}]$~\cite{Miller1980}. The retained displacements are those orthogonal to the rigid motions in the mass-weighted inner product, $\sum_i m_i\,\Delta\mathbf r_i\cdot\Delta\mathbf r'_i$. These are exactly the displacements that satisfy the Eckart conditions~\cite{Eckart1935,Louck1976}. The \emph{mass-weighted normal coordinates} $\mathbf q$ are therefore the \emph{Eckart coordinates}, and we label quantities expressed in them by ``mw, eck''. Let the columns of $\mathbf U_{\mathrm{mw,eck}}\in\mathbb R^{3N\times n}$ be the orthonormal normal-mode vectors in mass-weighted space. A displacement in the mass weighted normal coordinates is $\Delta\mathbf r=\mathbf  U_{\mathrm{mw,eck}}\,\mathbf q$,  thus: 
\begin{equation}
\mathbf H_{\mathrm{mw,eck}}=\mathbf U_{\mathrm{mw,eck}}^{\mathsf T}\mathbf H\,\mathbf U_{\mathrm{mw,eck}}=\operatorname{diag}(\omega_1^2,\ldots,\omega_n^2),
\end{equation}
where $\omega_j$ is the angular frequency of mode $j$ and $n$ is the number of vibrational DOFs. With the flat measure $\mathrm d\mu_{\mathrm{eck}}=\mathrm d^n\mathbf q/q_*^n$, where $q_*=\ell_0\sqrt{m_*}$, $\ell_0=1\,\mathrm{nm}$ and $m_*=1\,\mathrm u$, the Gaussian integral gives
\begin{equation}
\beta F_{\mathrm{mw, eck}}^{\mathrm{conf,Harm}}
=\beta U_0+\tfrac12\log\det\!\left(\frac{\widetilde{\mathbf H}_{\mathrm{mw, eck}}}{2\pi}\right),
\qquad \widetilde{\mathbf H}_{\mathrm{mw,eck}}=\beta q_*^{2}\mathbf H_{\mathrm{mw, eck}} .
\end{equation}
Combined with the analytical kinetic term, this gives the classical harmonic vibrational free energy $F_{\mathrm{eck}}^{\mathrm{Harm}} = U_0+\beta^{-1}\sum_j\log(\beta\hbar\omega_j)$ of Eq.~\ref{Eqn: Harmonic FE gas}~\cite{McQuarrie2000}.

As NF computes configurational free energy in Cartesian space without mass-weighting, it is useful to compute harmonic configuration free energy in Eckart-projected Cartesian space. The eigenvectors in Cartesian space are obtained as follows: 
\begin{align}
    \mathbf{E} &= \mathbf{M}^{{-1}/{2}} \mathbf{U}_{\mathrm{mw,eck}} \\
    \mathbf{P}_{\mathrm{E}} &= \mathrm{qr}(\mathbf{E}) ,\Delta \mathbf{r} =  \mathbf{P}_{\mathrm{E}} \mathbf{e}  
\end{align}
Here,  $\mathbf{E}$ is the Cartesian space in the Eckart projection and $\mathbf{P}_{\mathrm{E}}$ are the eigenvectors of this space obtained by using the QR algorithm (represented by qr in the equation above) \cite{francis_qr_1961}. $\mathbf{e}$  are the coordinates in this Eckart-projected Cartesian basis $\mathbf{P}_{\mathrm{E}}$.  The Hessian, $\mathbf{H}_{\mathrm{cart, eck}} = \mathbf{P}_{\mathrm{E}}^{\mathrm{T}} \mathbf{H} \mathbf{P}_{\mathrm{E}}$, in this Eckart frame is used to calculate the configurational free energy contribution in Cartesian space,  $F_{\mathrm{cart, eck}}^{\mathrm{conf, Harm}} = U_0 + \frac{1}{2 \beta} \log \mathrm{det} \left ( \frac{\widetilde{\mathbf{H}}_{\mathrm{cart, eck}}}{2 \pi}\right )$, where $\widetilde{\mathbf{H}}_{\mathrm{cart, eck}} = \beta l_0^{2}\mathbf{H}_{\mathrm{cart, eck}}$.
$F^{\mathrm{cart, eck}}_{\mathrm{vib: kin, gas}}$ in Eq. \ref{eq: Anharm gas}  is the corresponding kinetic free energy contribution, which is obtained as $F_{\mathrm{eck}}^{\mathrm{Harm}} - F_{\mathrm{cart, eck}}^{\mathrm{conf, Harm}}$. 

\subsubsection*{A.3 NF/BAR: anchored Cartesian coordinates}
The NF/BAR density is expressed in the anchored Cartesian frame of Ref.~[26], defined by three non-collinear atoms: $A$ at the origin, $B$ on the positive $z$ axis, and $C$ in the $xz$ plane with positive $x$. These conditions remove rigid roto-translation by fixing six degrees of freedom: $A_x,A_y,A_z,B_x,B_y,C_y$. Let $\mathbf a$ be the remaining $n$ Cartesian components, measured from the anchored minimum, with measure $\mathrm d\mu_{\mathrm{anc}}=\mathrm d^n\mathbf a/\ell_0^n$. The change of volume from the internal coordinates of the normalizing flow is included in the NF density used by BAR. We align $\mathbf r_0$ to the anchored minimum by a mass-weighted Kabsch fit~\cite{Kabsch1976}. Let the columns of $\mathbf A$ select the $n$ free components. A displacement in the anchored coordinates is then $\Delta\mathbf r=\mathbf A\,\mathbf a$,  yielding the Hessian in anchored coordinates: 
\begin{equation}
\mathbf H_{\mathrm{anc}}=\mathbf A^{\mathsf T}\mathbf H\,\mathbf A,\qquad
\widetilde{\mathbf H}_{\mathrm{anc}}=\beta\ell_0^2\mathbf H_{\mathrm{anc}} .
\label{eq: anchor hessian}
\end{equation}

\subsubsection*{A.4 Measure correction from the reduced Hessians}
Two displacements describe the same internal deformation if and only if they differ by a rigid motion. Let the
columns of $\mathbf G\in\mathbb R^{3N\times6}$ span the rigid translations and rotations of $\mathbf r_0$. Equivalent
small displacements in the Eckart-projected Cartesian (Sec.~A.2) and anchored (Sec.~A.3) coordinates satisfy
$\mathbf A\,\delta\mathbf a=\mathbf P_{\mathrm{E}}\,\delta\mathbf e+\mathbf G\,\mathbf c$ for some $\mathbf c\in\mathbb R^6$. Applying
$\boldsymbol\Pi=\mathbf I-\mathbf G(\mathbf G^{\mathsf T}\mathbf G)^{-1}\mathbf G^{\mathsf T}$, which removes rigid motions,
eliminates $\mathbf c$ and gives the local map
\begin{equation}
\delta\mathbf a=\mathbf T\,\delta\mathbf e,
\qquad
\mathbf T=\left(\mathbf A^{\mathsf T}\boldsymbol\Pi\mathbf A\right)^{-1}\mathbf A^{\mathsf T}\boldsymbol\Pi\,\mathbf P_\mathrm{E} .
\end{equation}
Since $\mathrm d\mu_{\mathrm{cart, eck}}=\mathrm d^n\mathbf e/\ell_0^n$ and $\mathrm d\mu_{\mathrm{anc}}=\mathrm d^n\mathbf a/\ell_0^n$,
the measure-correcting Jacobian is
\begin{equation}\label{eq: volume change}
\mathrm d\mu_{\mathrm{anc}}=J_{\mathrm{anc}\leftarrow\mathrm{cart}}\,\mathrm d\mu_{\mathrm{cart, eck}},
\qquad
J_{\mathrm{anc}\leftarrow\mathrm{cart}}=\left|\det\mathbf T\right| ,
\end{equation}
so that $Z^{\mathrm{conf}}_{\mathrm{anc}}=J_{\mathrm{anc}\leftarrow\mathrm{cart}}Z^{\mathrm{conf}}_{\mathrm{cart, eck}}$ and
$F^{\mathrm{conf}}_{\mathrm{anc}}=F^{\mathrm{conf}}_{\mathrm{cart, eck}}-\beta^{-1}\log J_{\mathrm{anc}\leftarrow\mathrm{cart}}$.

Since the potential is unchanged by rigid motions ($\mathbf H\mathbf G=\mathbf 0$) the Hessians in the two measures can be mapped as: $\mathbf H_{\mathrm{cart, eck}}=\mathbf T^{\mathsf T}\mathbf H_{\mathrm{anc}}\mathbf T$.
With $\widetilde{\mathbf H}_{\mathrm{anc}}=\beta\ell_0^2\mathbf H_{\mathrm{anc}}$ (Eq.~\ref{eq: anchor hessian}),
$\det\widetilde{\mathbf H}_{\mathrm{cart, eck}}=(\det\mathbf T)^2\det\widetilde{\mathbf H}_{\mathrm{anc}}$. 

This allows us to write  Eq. ~\ref*{Eqn: Jacobian corr eck to anc} of the main text:
\begin{equation}\label{eq: two Hessian Jacobian}
\log J_{\mathrm{anc}\leftarrow\mathrm{cart}}
=\tfrac12\log\!\left(
\frac{\det\widetilde{\mathbf H}_{\mathrm{cart, eck}}}
{\det\widetilde{\mathbf H}_{\mathrm{anc}}}\right).
\end{equation}

$J_{\mathrm{anc}\leftarrow\mathrm{cart}}$ has the meaning of a coordinate-volume factor defined by the specific choice of Cartesian block\cite{olehnovics_accurate_2025,olehnovics_lattice_2026}, and enables one to correctly compare vibrational free energies computed with different internal coordinate measures. 


\subsubsection*{A.5 Comparing harmonic and NF free-energy estimates}
BAR estimates the configurational free energy $F_{\mathrm{NF}}^{\mathrm{conf}}$ in the anchor measure. Its harmonic counterpart in the same measure is
\begin{equation}\label{eq: NF harmonic counterpart}
F_{\mathrm{anc}}^{\mathrm{conf, Harm}}=F_{\mathrm{mw, eck}}^{\mathrm{conf,Harm}}
-\beta^{-1}\log J_{\mathrm{anc}\leftarrow\mathrm{mw,eck}}
=U_0+\tfrac12\beta^{-1}\log\det\!\left(\frac{\widetilde{\mathbf H}_{\mathrm{anc}}}{2\pi}\right).
\end{equation}
The residual $F_{\mathrm{NF}}^{\mathrm{conf}}-F_{\mathrm{anc}}^{\mathrm{conf,Harm}}$ compares the two results in the same measure. $J_{\mathrm{anc}\leftarrow\mathrm{mw,eck}}$ represents the correction associated with transforming mass-weighted normal coordinates to the anchored representation, and its negative is reported in Table \ref{Table: mw vs anchor X23: harm}.  It is zero for an exact estimate of the same harmonic target. When the target samples the full potential, it equals the anharmonic configurational contribution, which equals the difference between the anharmonic and harmonic gas-phase free energies. In the main text, the Cartesian-based measure correction, $J_{\mathrm{anc}\leftarrow\mathrm{cart}}$, derived in the previous section, is used instead, staying in Cartesian space for configurational free energy estimation.

\subsubsection*{Numerical validation of the measure correction}
We checked the harmonic reference for 21 distinct gas-phase molecules from X23. The 23 crystal entries represent 22 molecular species: $\alpha$- and $\beta$-oxalic acid are crystal polymorphs, so oxalic acid is counted once in the gas-phase benchmark. Carbon dioxide (\(\mathrm{CO}_2\)) was excluded because the anchor frame used for this check requires three non-collinear atoms.

For this check, we constructed harmonic potentials from MACE-OFF-small Hessians and compared NF/BAR estimates with the analytical harmonic free energies in the anchored measure (Table~\ref{tab:harmonic_measure_validation}). The production calculations use fine-tuned MACE-MP-0b3. The largest absolute discrepancy is about $0.10\,\Boltzmann{T}$ (anthracene). Eighteen of the 21 residuals are within one reported standard error of zero. Benzene has the largest discrepancy relative to its uncertainty, at about $2.01$ standard errors.

\begin{table}[!htbp]
\centering
\caption{Comparison of NF/BAR and analytical harmonic configurational free energies for the MACE-OFF-small gas-phase benchmarks. The measure correction $\Delta(\beta F)_{\mathrm{meas}}=-\log J_{\mathrm{anc}\leftarrow\mathrm{mw, eck}}$ converts the mass-weighted (Eckart) harmonic reference to the anchored measure. The residual is $\epsilon_{\mathrm{Hess}}=\beta(F_{\mathrm{NF}}^{\mathrm{conf}}-F_{\mathrm{anc}}^{\mathrm{conf,Harm}})$, where the harmonic reference is evaluated from the Hessians. Uncertainties are one NF/BAR standard error (SE), with the analytical reference held fixed. All values are dimensionless.}
\label{tab:harmonic_measure_validation}
\begin{tabular}{lrr}
\hline
Molecule & $\Delta(\beta F)_{\mathrm{meas}}$ & $\epsilon_{\mathrm{Hess}}\pm\mathrm{SE}$ \\
\hline
Acetic acid & 4.461 & $+0.024 \pm 0.072$ \\
Adamantane & 22.786 & $-0.056 \pm 0.132$ \\
Ammonia & -1.280 & $+0.025 \pm 0.024$ \\
Anthracene & 35.655 & $+0.100 \pm 0.117$ \\
Benzene & 9.687 & $+0.094 \pm 0.047$ \\
Cyanamide & 2.116 & $+0.017 \pm 0.024$ \\
Cyclohexanedione & 16.644 & $+0.015 \pm 0.083$ \\
Cytosine & 16.594 & $+0.046 \pm 0.062$ \\
Ethylcarbamate & 10.334 & $+0.020 \pm 0.088$ \\
Formamide & 1.766 & $+0.010 \pm 0.042$ \\
Hexamine & 23.652 & $+0.075 \pm 0.10$ \\
Imidazole & 7.410 & $+0.030 \pm 0.035$ \\
Naphthalene & 22.299 & $+0.078 \pm 0.080$ \\
Oxalic acid & 11.070 & $+0.058 \pm 0.063$ \\
Pyrazine & 10.113 & $+0.020 \pm 0.040$ \\
Pyrazole & 7.479 & $+0.026 \pm 0.036$ \\
Succinic acid & 17.207 & $+0.095 \pm 0.089$ \\
Triazine & 10.393 & $+0.011 \pm 0.039$ \\
Trioxane & 10.818 & $+0.025 \pm 0.049$ \\
Uracil & 16.843 & $+0.008 \pm 0.055$ \\
Urea & 4.484 & $+0.003 \pm 0.042$ \\
\hline
\end{tabular}\label{Table: mw vs anchor X23: harm}
\end{table}

%% file: sections/7_Appendix_Results_Table.tex
\begin{table*}[ht]
\caption{Lattice free energy calculations harmonic and anharmonic for the X23 dataset in $\text{  kJ mol}^{-1}$}
\label{tab:fe_results_temp_n_mol}
\begin{ruledtabular}
\begin{tabular}{lccrrr}
System & $T$/ K & $n_{\mathrm{mol}}$ & $\Delta F_{\mathrm{latt}}^{\mathrm{NF:Anharm}}$  & $\Delta F_{\mathrm{latt}}^{\mathrm{Harm}}$  & $\Delta \Delta F_{\text{latt}}^{\mathrm{NF:Anharm, Harm}}$  \\
\midrule
1,4-cyclohexanedione & 200 & 2 & -52.718 ± 0.020 & -54.099  & 1.380 ± 0.020 \\
acetic acid & 200 & 4 & -31.678 ± 0.010 & -31.548  & -0.130 ± 0.010 \\
adamantane & 200 & 2 & -43.973 ± 0.023 & -43.086  & -0.887 ± 0.023 \\
ammonia & 190 & 4 & -8.776 ± 0.008 & -7.030  & -1.746 ± 0.008 \\
anthracene & 200 & 2 & -60.171 ± 0.023 & -60.163  & -0.008 ± 0.023 \\
benzene & 200 & 4 & -18.512 ± 0.010 & -18.363  & -0.150 ± 0.010 \\
carbon dioxide & 190 & 4 & -2.639 ± 0.007 & -2.605  & -0.034 ± 0.007 \\
cyanamide & 200 & 8 & -46.764 ± 0.007 & -47.968  & 1.204 ± 0.007 \\
cytosine & 200 & 4 & -104.599 ± 0.012 & -104.942  & 0.343 ± 0.012 \\
ethylcarbamate & 200 & 2 & -41.874 ± 0.019 & -45.005  & 3.131 ± 0.019 \\
formamide & 100 & 4 & -59.384 ± 0.003 & -59.161  & -0.223 ± 0.003 \\
imidazole & 200 & 4 & -46.399 ± 0.008 & -46.439  & 0.040 ± 0.008 \\
naphthalene & 200 & 2 & -37.471 ± 0.017 & -37.751  & 0.280 ± 0.017 \\
oxalic acid (alpha) & 200 & 4 & -59.002 ± 0.008 & -59.158  & 0.156 ± 0.008 \\
oxalic acid (beta) & 200 & 2 & -58.243 ± 0.008 & -58.196  & -0.047 ± 0.008 \\
pyrazine & 200 & 2 & -27.457 ± 0.010 & -27.074  & -0.383 ± 0.010 \\
pyrazole & 200 & 8 & -35.512 ± 0.009 & -36.307  & 0.795 ± 0.009 \\
triazine & 200 & 6 & -27.416 ± 0.010 & -26.278  & -1.138 ± 0.010 \\
trioxane & 200 & 6 & -33.084 ± 0.011 & -31.843  & -1.241 ± 0.011 \\
uracil & 200 & 4 & -89.076 ± 0.011 & -88.952  & -0.124 ± 0.011 \\
urea & 200 & 2 & -61.585 ± 0.009 & -64.069  & 2.484 ± 0.009 \\
hexamine & 200 & 8 & -54.209 ± 0.017 & -52.822  & -1.387 ± 0.017 \\
succinic acid & 200 & 8 & -77.185 ± 0.019 & -78.491  & 1.306 ± 0.019 \\
\end{tabular}
\end{ruledtabular}
\end{table*}

\begin{table*}[ht]
\caption{Solid and gas free energy contributions using harmonic approximation and anharmonic model based on classical MD for the X23 dataset in $\text{ kJ mol}^{-1}$. All contributions are scaled by the number of molecules in the unit cell.}
\label{tab:fe_results lattice NF}
\begin{ruledtabular}
\begin{tabular}{lrrrr}
System & $F_{\mathrm{tot, solid}}^{\mathrm{NF:Anharm}}$  & $ F_{\mathrm{tot,gas}}^{\mathrm{NF:Anharm}}$  & $F_{\mathrm{tot, solid}}^{\mathrm{Harm}}$  & $ F_{\mathrm{tot,gas}}^{\mathrm{Harm}}$  \\
\midrule
1,4-cyclohexanedione & -8216.010 ± 0.008 & -8163.292 ± 0.018 & -8216.070 & -8161.972 \\
acetic acid & -3959.711 ± 0.007 & -3928.033 ± 0.008 & -3957.740 & -3926.192 \\
adamantane & -13134.307 ± 0.013 & -13090.334 ± 0.019 & -13133.186 & -13090.099 \\
ammonia & -1803.563 ± 0.007 & -1794.787 ± 0.003 & -1801.794 & -1794.763 \\
anthracene & -13709.385 ± 0.012 & -13649.214 ± 0.020 & -13709.183 & -13649.020 \\
benzene & -6529.251 ± 0.006 & -6510.739 ± 0.008 & -6528.980 & -6510.618 \\
carbon dioxide & -1743.077 ± 0.007 & -1740.438 ± 0.002 & -1743.040 & -1740.436 \\
cyanamide & -2706.928 ± 0.004 & -2660.164 ± 0.006 & -2706.802 & -2658.834 \\
cytosine & -7151.896 ± 0.006 & -7047.298 ± 0.011 & -7151.574 & -7046.633 \\
ethylcarbamate & -6432.549 ± 0.010 & -6390.675 ± 0.016 & -6431.331 & -6386.326 \\
formamide & -3026.245 ± 0.002 & -2966.861 ± 0.002 & -3026.198 & -2967.037 \\
imidazole & -4866.224 ± 0.004 & -4819.825 ± 0.006 & -4866.197 & -4819.757 \\
naphthalene & -10125.321 ± 0.008 & -10087.850 ± 0.014 & -10125.398 & -10087.647 \\
oxalic acid (alpha) & -4123.837 ± 0.005 & -4064.835 ± 0.006 & -4123.834 & -4064.675 \\
oxalic acid (beta) & -4123.075 ± 0.005 & -4064.832 ± 0.006 & -4122.847 & -4064.650 \\
pyrazine & -5531.009 ± 0.006 & -5503.552 ± 0.008 & -5530.525 & -5503.451 \\
pyrazole & -4814.576 ± 0.006 & -4779.064 ± 0.006 & -4815.282 & -4778.976 \\
triazine & -5056.467 ± 0.006 & -5029.051 ± 0.007 & -5055.228 & -5028.950 \\
trioxane & -5687.782 ± 0.006 & -5654.698 ± 0.009 & -5686.337 & -5654.494 \\
uracil & -6642.903 ± 0.006 & -6553.828 ± 0.010 & -6642.698 & -6553.746 \\
urea & -4066.837 ± 0.006 & -4005.252 ± 0.007 & -4067.382 & -4003.313 \\
hexamine & -11035.204 ± 0.006 & -10980.995 ± 0.016 & -11033.545 & -10980.723 \\
succinic acid & -7117.687 ± 0.007 & -7040.502 ± 0.018 & -7117.099 & -7038.607 \\
\end{tabular}
\end{ruledtabular}
\end{table*}

%% file: sections/8_Appendix_Metrics.tex
\begin{table}[ht]
\caption{X23 dataset off-diagonal component from MBAR overlap matrix calculated using \textit{pymbar} for two states: target distribution and NF \textit{posterior} distribution for solid state and gas phase molecule. An overlap above $\sim 0.03$ conventionally gives a good free energy estimate. The overlap measure is lowest at 0.14 for succinic acid in solid and 0.37 for anthracene in gas molecules. Thus, all free energy estimates lie comfortably above the suggested threshold.}
\label{Tab: overlap matrix contribution}
\centering
\begin{ruledtabular}
\begin{tabular}{lrr}
System & Solid & Gas \\
\midrule
1,4-cyclohexanedione & 0.40 & 0.39 \\
acetic acid & 0.30 & 0.48 \\
adamantane & 0.31 & 0.38 \\
ammonia & 0.27 & 0.50 \\
anthracene & 0.34 & 0.37 \\
benzene & 0.32 & 0.47 \\
carbon dioxide & 0.29 & 0.50 \\
cyanamide & 0.23 & 0.49 \\
cytosine & 0.34 & 0.45 \\
ethylcarbamate & 0.37 & 0.41 \\
formamide & 0.39 & 0.49 \\
imidazole & 0.38 & 0.48 \\
naphthalene & 0.40 & 0.42 \\
oxalic acid (alpha) & 0.36 & 0.48 \\
oxalic acid (beta) & 0.46 & 0.48 \\
pyrazine & 0.44 & 0.47 \\
pyrazole & 0.17 & 0.48 \\
triazine & 0.21 & 0.48 \\
trioxane & 0.22 & 0.47 \\
uracil & 0.33 & 0.46 \\
urea & 0.44 & 0.48 \\
hexamine & 0.16 & 0.40 \\
succinic acid & 0.14 & 0.39 \\
\end{tabular}
\end{ruledtabular}
\end{table}

\subsection*{Effective Sample Size Analysis}
Effective sample size ($\widehat{ESS}$) can be used as a measure of estimating the number of independent samples from boltzmann distribution of the target distribution, when provided a given number of generated samples from the normalizing flow model. $\widehat{ESS}$ is calculated as follows \cite{martino_effective_2017}: 
\begin{align}\label{eqn: ESS formula}
    \widehat{ESS} = \frac{(\sum_{i=1}^{N} w_i)^2}{\sum_{i=1}^{N}w_i^2},
\end{align}

where $w_i$ is the weight of sample $i$ and equals $ \exp{(-u_i  -\log q_i)}$ for the generated sample. 
$\widehat{ESS}$ for solid and gas is reported in Table \ref{tab: ESS data X23 solid and gas}. Many systems have a poor $\widehat{ESS}$ in the solid, with 11 systems having $\widehat{ESS}$ below 10 \%. However, this does not necessarily imply a poor free energy estimate using BAR, as can be seen from the effective overlap in Table \ref{Tab: overlap matrix contribution}. As reported in the Results section, there are configurations of the order $\sim 1 \%$ in generated samples which do not lie in the MD range with respect to potential energy distribution and, therefore, skew the $\widehat{ESS}$ metric. 


\begin{table}[ht]
\caption{$\widehat{ESS}$ calculated for generated samples from NF models trained for the X23 dataset. 5000 samples were used for each system for both solid and gas phase.}
\label{tab: ESS data X23 solid and gas}
\begin{ruledtabular}
\begin{tabular}{lrr}
System & Solid & Gas \\
\midrule
1,4-cyclohexanedione & 1806.50 & 644.96 \\
acetic acid & 204.23 & 3980.61 \\
adamantane & 647.88 & 1354.10 \\
ammonia & 60.19 & 4882.04 \\
anthracene & 647.06 & 1258.54 \\
benzene & 169.42 & 3904.04 \\
carbon dioxide & 627.65 & 4911.48 \\
cyanamide & 1.38 & 4489.54 \\
cytosine & 916.25 & 2812.57 \\
ethylcarbamate & 19.45 & 1214.61 \\
formamide & 174.44 & 4734.19 \\
imidazole & 589.20 & 4301.79 \\
naphthalene & 1265.42 & 1069.25 \\
oxalic acid (alpha) & 551.49 & 4372.60 \\
oxalic acid (beta) & 3289.37 & 4466.92 \\
pyrazine & 2835.47 & 3986.08 \\
pyrazole & 35.72 & 4212.61 \\
triazine & 5.12 & 4106.30 \\
trioxane & 61.37 & 3747.44 \\
uracil & 545.32 & 3548.90 \\
urea & 2597.51 & 4128.09 \\
hexamine & 38.32 & 1990.55 \\
succinic acid & 18.01 & 726.96 \\
\end{tabular}
\end{ruledtabular}
\end{table}

%% file: Supplementary_joint.tex
\section{X23: Solid Phase}
\begin{figure}[htbp]
  \centering
  \includegraphics[width=\linewidth]{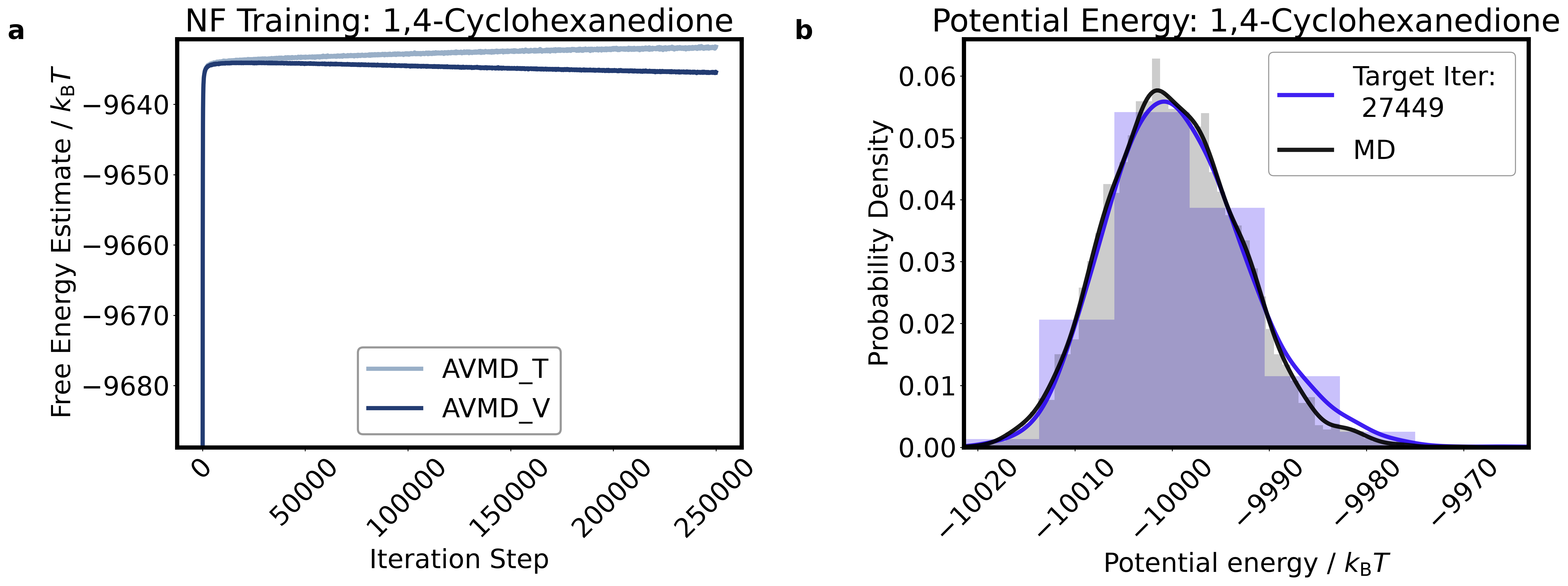}
  \caption[1,4-cyclohexanedione (solid phase): NF training and potential energy density]{\textbf{a} Training progression of the normalizing flow trained for the solid phase of 1,4-cyclohexanedione. \textbf{b} Potential energy density of the normalizing flow model chosen for the free energy calculation, compared with configurations from NVT simulation of 1,4-cyclohexanedione. 99.95\% of data points from the normalizing flow model are plotted.}
  \label{fig:si-solid-01_cyclohexanedione}
\end{figure}

\begin{figure}[htbp]
  \centering
  \includegraphics[width=\linewidth]{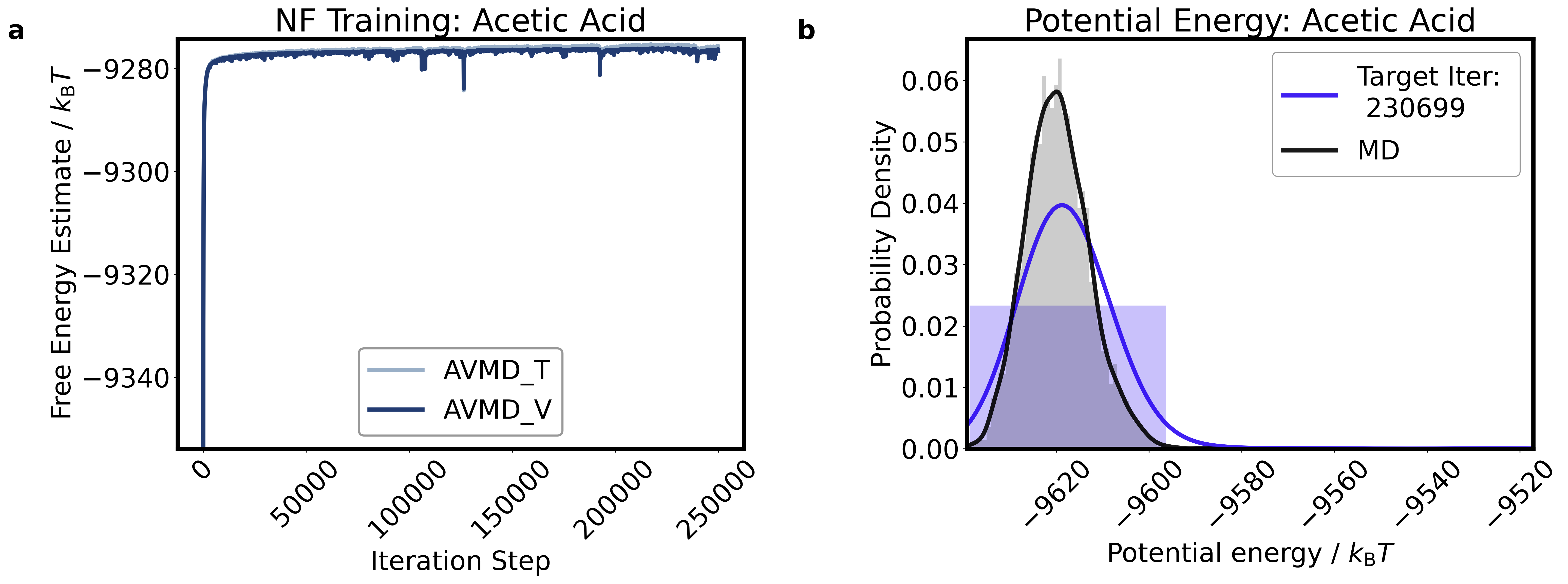}
  \caption[Acetic acid (solid phase): NF training and potential energy density]{\textbf{a} Training progression of the normalizing flow trained for the solid phase of acetic acid. \textbf{b} Potential energy density of the normalizing flow model chosen for the free energy calculation, compared with configurations from NVT simulation of acetic acid. 99.95\% of data points from the normalizing flow model are plotted.}
  \label{fig:si-solid-02_acetic_acid}
\end{figure}

\begin{figure}[htbp]
  \centering
  \includegraphics[width=\linewidth]{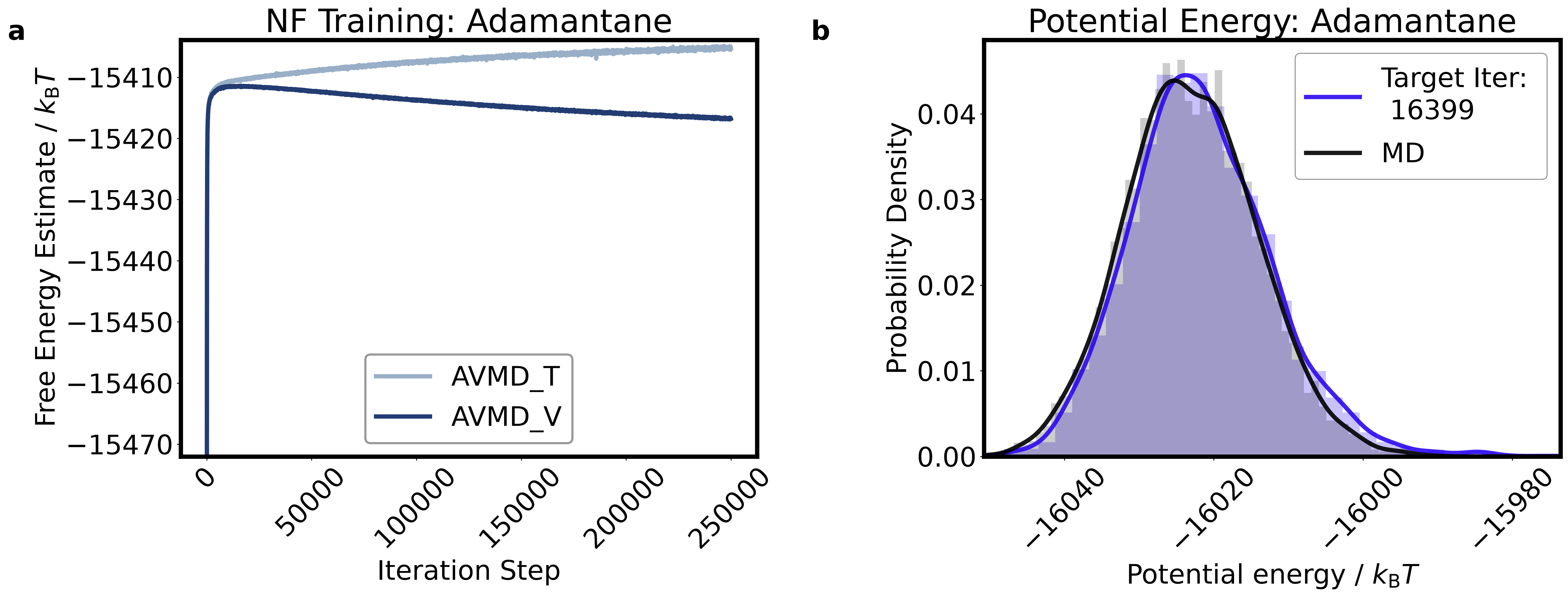}
  \caption[Adamantane (solid phase): NF training and potential energy density]{\textbf{a} Training progression of the normalizing flow trained for the solid phase of adamantane. \textbf{b} Potential energy density of the normalizing flow model chosen for the free energy calculation, compared with configurations from NVT simulation of adamantane. 99.95\% of data points from the normalizing flow model are plotted.}
  \label{fig:si-solid-03_adamantane}
\end{figure}

\begin{figure}[htbp]
  \centering
  \includegraphics[width=\linewidth]{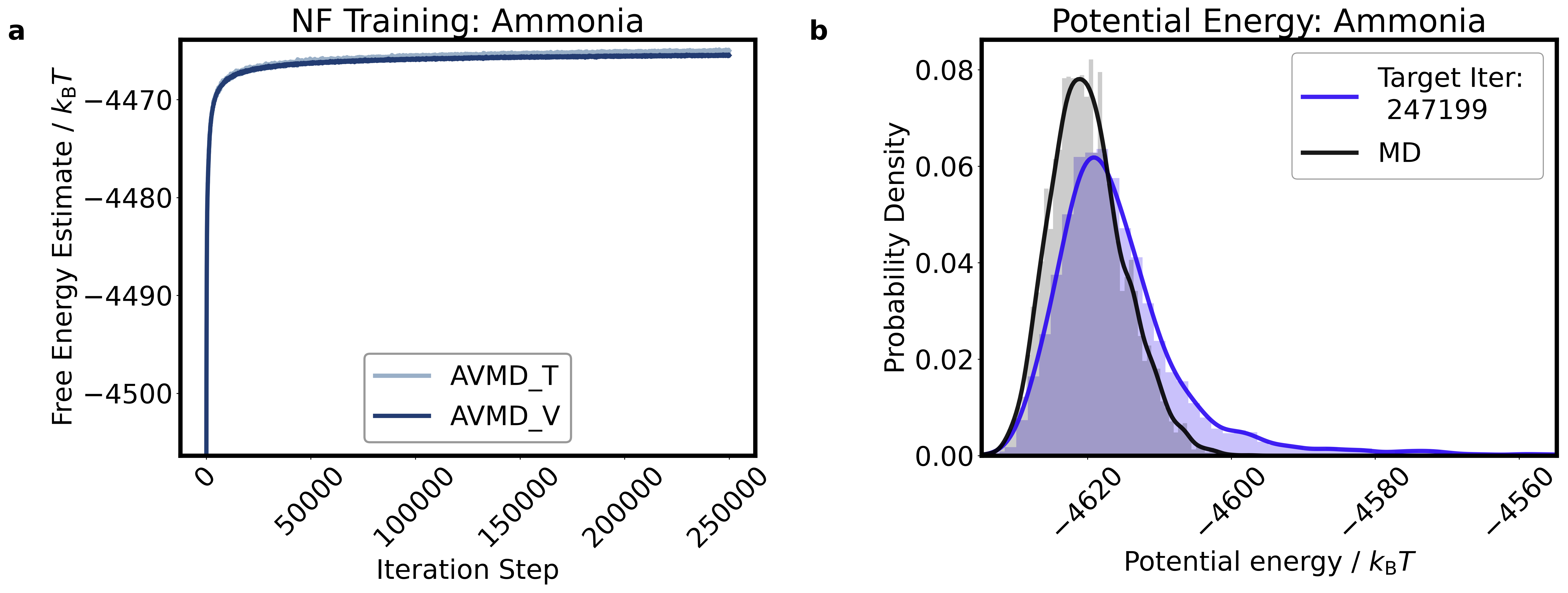}
  \caption[Ammonia (solid phase): NF training and potential energy density]{\textbf{a} Training progression of the normalizing flow trained for the solid phase of ammonia. \textbf{b} Potential energy density of the normalizing flow model chosen for the free energy calculation, compared with configurations from NVT simulation of ammonia. 99.95\% of data points from the normalizing flow model are plotted.}
  \label{fig:si-solid-04_ammonia}
\end{figure}

\begin{figure}[htbp]
  \centering
  \includegraphics[width=\linewidth]{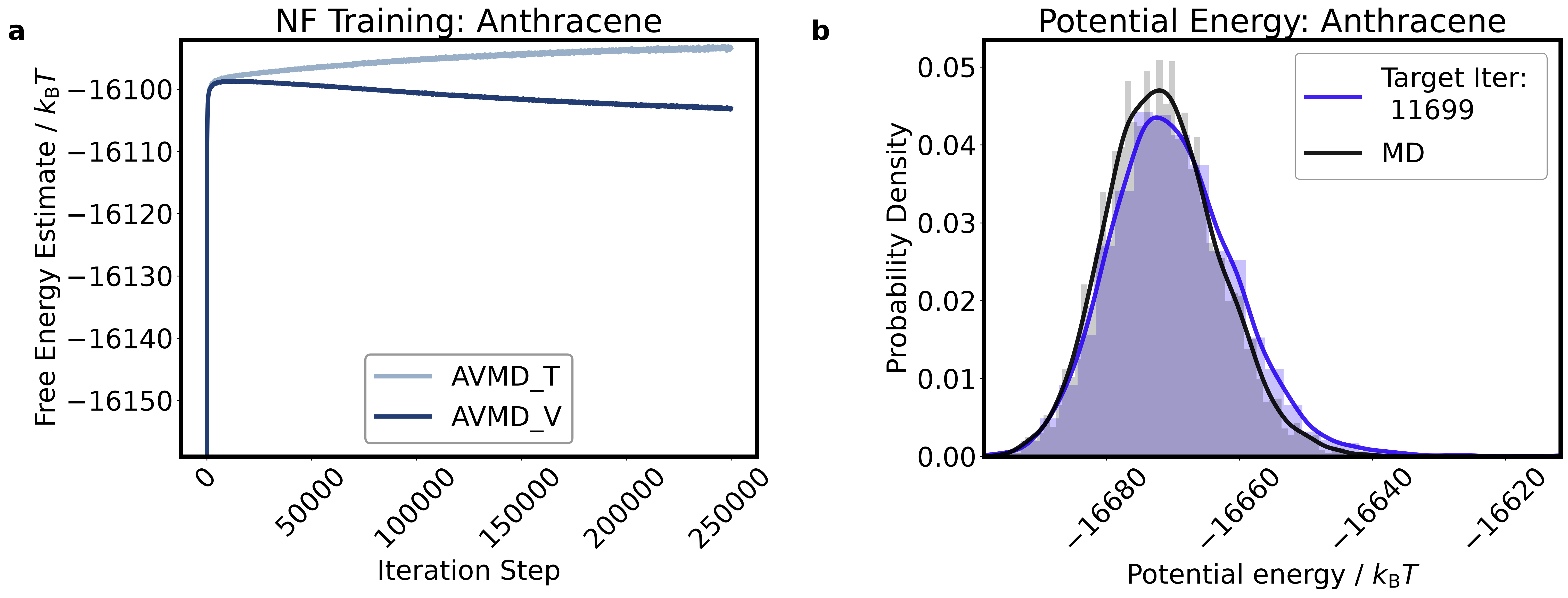}
  \caption[Anthracene (solid phase): NF training and potential energy density]{\textbf{a} Training progression of the normalizing flow trained for the solid phase of anthracene. \textbf{b} Potential energy density of the normalizing flow model chosen for the free energy calculation, compared with configurations from NVT simulation of anthracene. 99.95\% of data points from the normalizing flow model are plotted.}
  \label{fig:si-solid-05_anthracene}
\end{figure}

\begin{figure}[htbp]
  \centering
  \includegraphics[width=\linewidth]{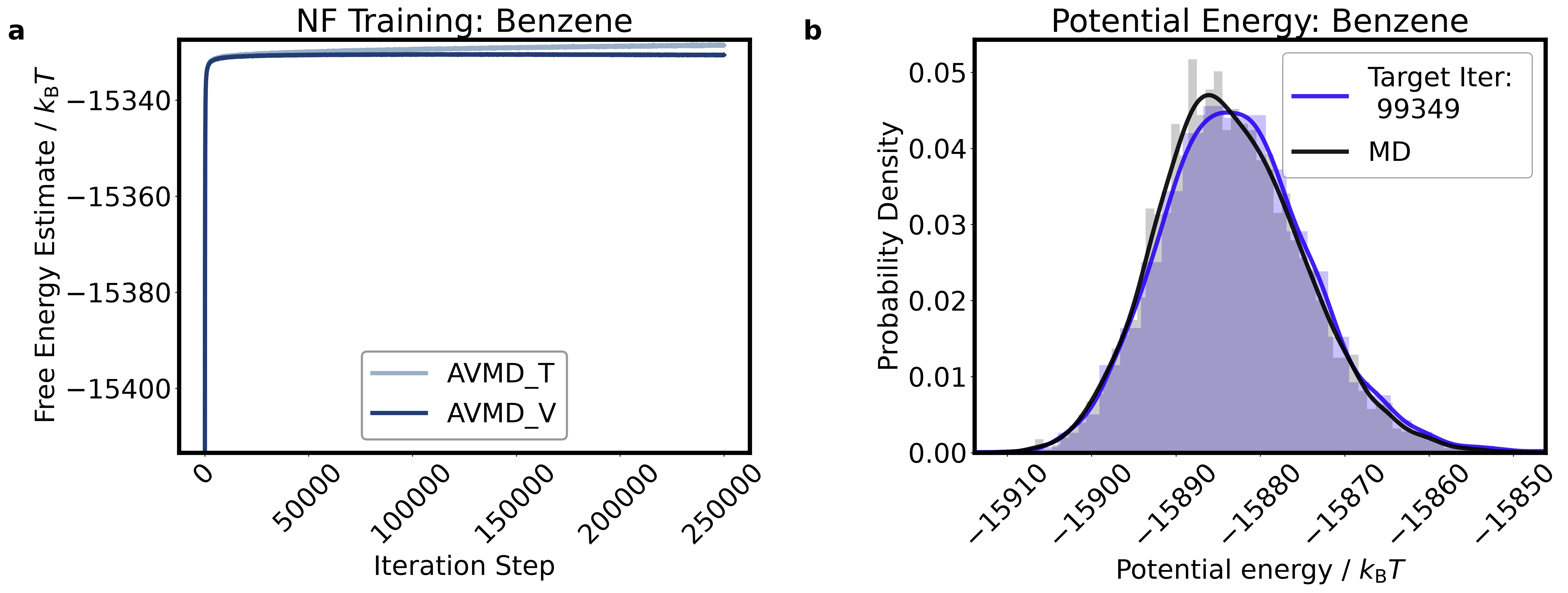}
  \caption[Benzene (solid phase): NF training and potential energy density]{\textbf{a} Training progression of the normalizing flow trained for the solid phase of benzene. \textbf{b} Potential energy density of the normalizing flow model chosen for the free energy calculation, compared with configurations from NVT simulation of benzene. 99.95\% of data points from the normalizing flow model are plotted.}
  \label{fig:si-solid-06_benzene}
\end{figure}

\begin{figure}[htbp]
  \centering
  \includegraphics[width=\linewidth]{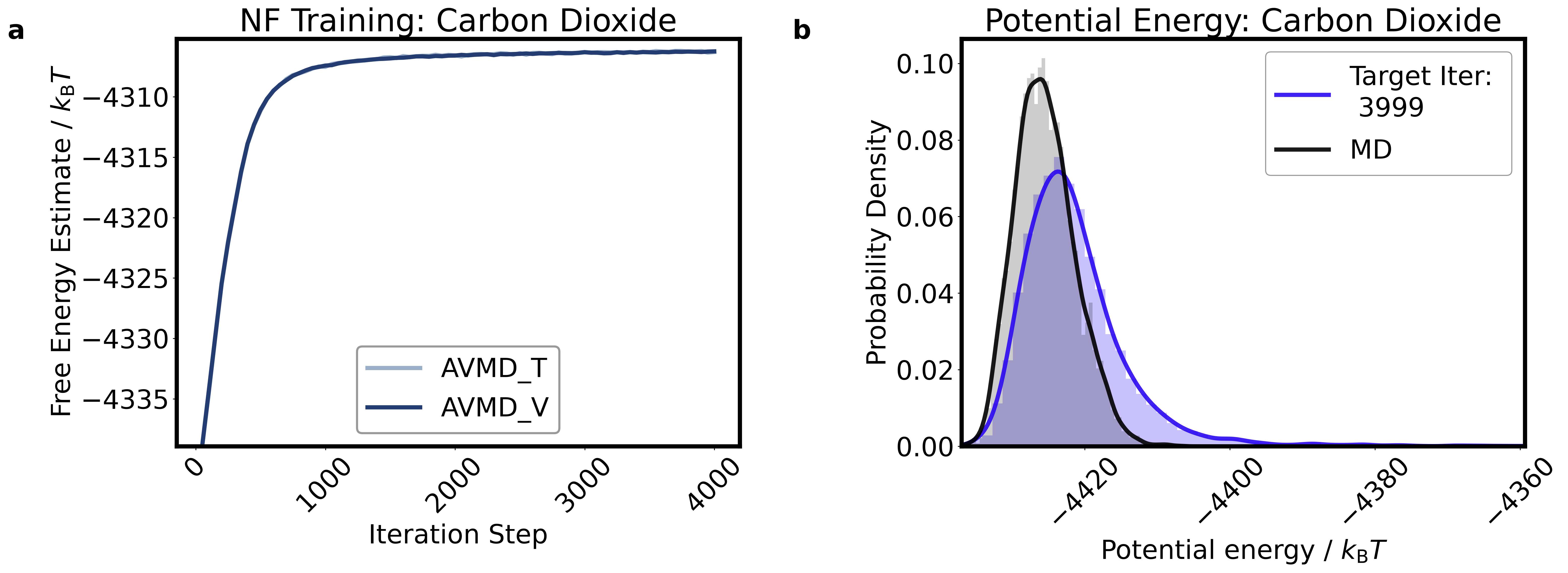}
  \caption[Carbon dioxide (solid phase): NF training and potential energy density]{\textbf{a} Training progression of the normalizing flow trained for the solid phase of carbon dioxide. \textbf{b} Potential energy density of the normalizing flow model chosen for the free energy calculation, compared with configurations from NVT simulation of carbon dioxide. 99.95\% of data points from the normalizing flow model are plotted.}
  \label{fig:si-solid-07_co2}
\end{figure}

\begin{figure}[htbp]
  \centering
  \includegraphics[width=\linewidth]{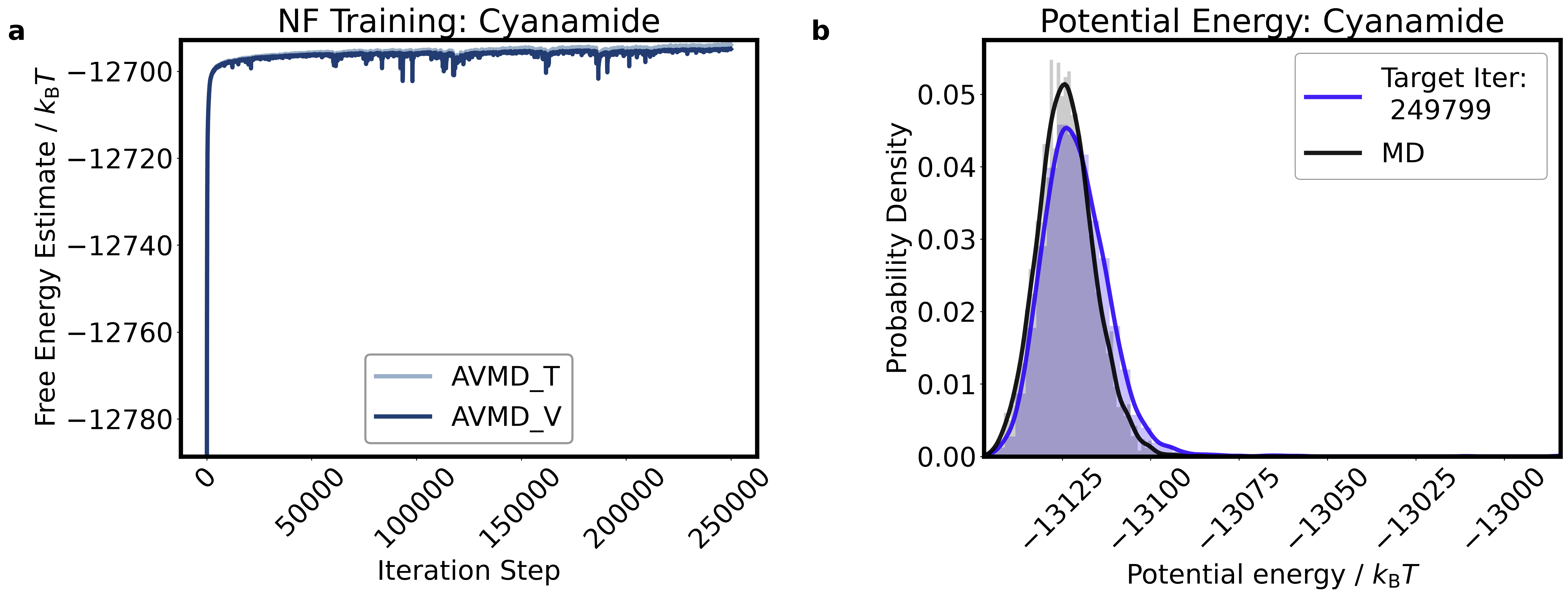}
  \caption[Cyanamide (solid phase): NF training and potential energy density]{\textbf{a} Training progression of the normalizing flow trained for the solid phase of cyanamide. \textbf{b} Potential energy density of the normalizing flow model chosen for the free energy calculation, compared with configurations from NVT simulation of cyanamide. 99.95\% of data points from the normalizing flow model are plotted.}
  \label{fig:si-solid-08_cyanamide}
\end{figure}

\begin{figure}[htbp]
  \centering
  \includegraphics[width=\linewidth]{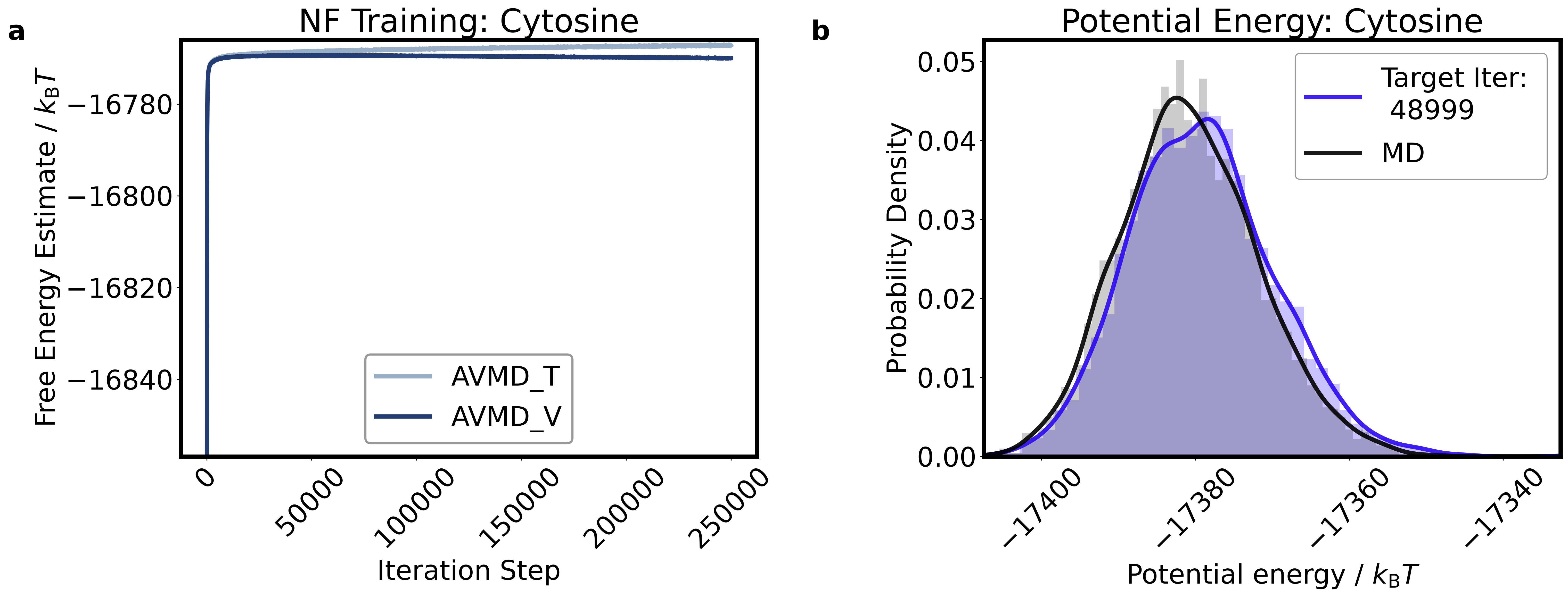}
  \caption[Cytosine (solid phase): NF training and potential energy density]{\textbf{a} Training progression of the normalizing flow trained for the solid phase of cytosine. \textbf{b} Potential energy density of the normalizing flow model chosen for the free energy calculation, compared with configurations from NVT simulation of cytosine. 99.95\% of data points from the normalizing flow model are plotted.}
  \label{fig:si-solid-09_cytosine}
\end{figure}

\begin{figure}[htbp]
  \centering
  \includegraphics[width=\linewidth]{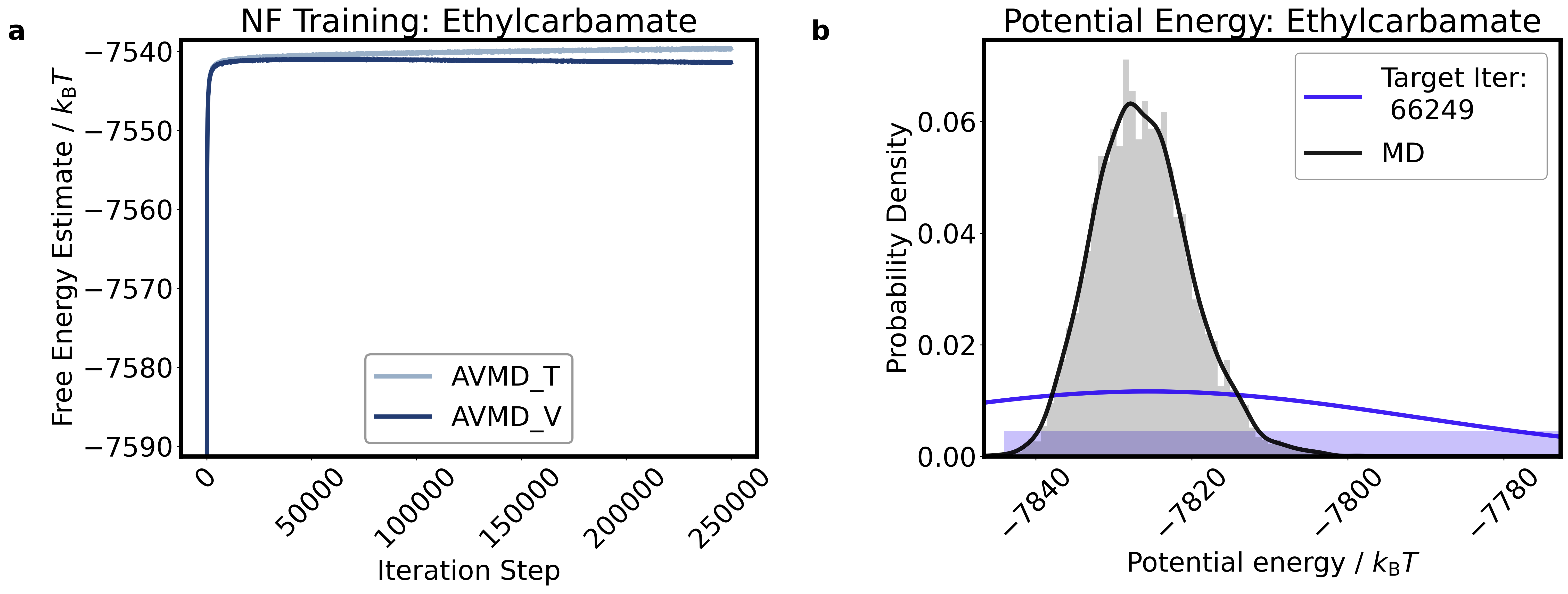}
  \caption[Ethyl carbamate (solid phase): NF training and potential energy density]{\textbf{a} Training progression of the normalizing flow trained for the solid phase of ethyl carbamate. \textbf{b} Potential energy density of the normalizing flow model chosen for the free energy calculation, compared with configurations from NVT simulation of ethyl carbamate. 99.95\% of data points from the normalizing flow model are plotted.}
  \label{fig:si-solid-10_ethylcarbamate}
\end{figure}

\begin{figure}[htbp]
  \centering
  \includegraphics[width=\linewidth]{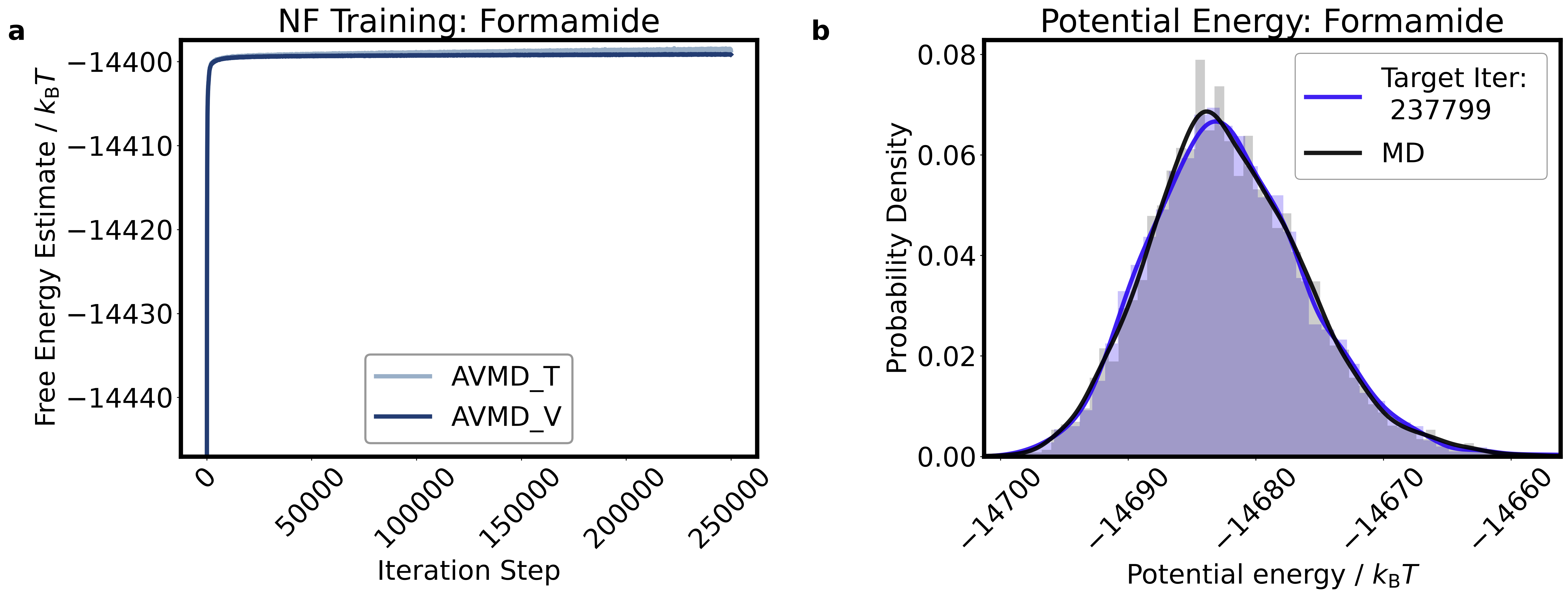}
  \caption[Formamide (solid phase): NF training and potential energy density]{\textbf{a} Training progression of the normalizing flow trained for the solid phase of formamide. \textbf{b} Potential energy density of the normalizing flow model chosen for the free energy calculation, compared with configurations from NVT simulation of formamide. 99.95\% of data points from the normalizing flow model are plotted.}
  \label{fig:si-solid-11_formamide}
\end{figure}

\begin{figure}[htbp]
  \centering
  \includegraphics[width=\linewidth]{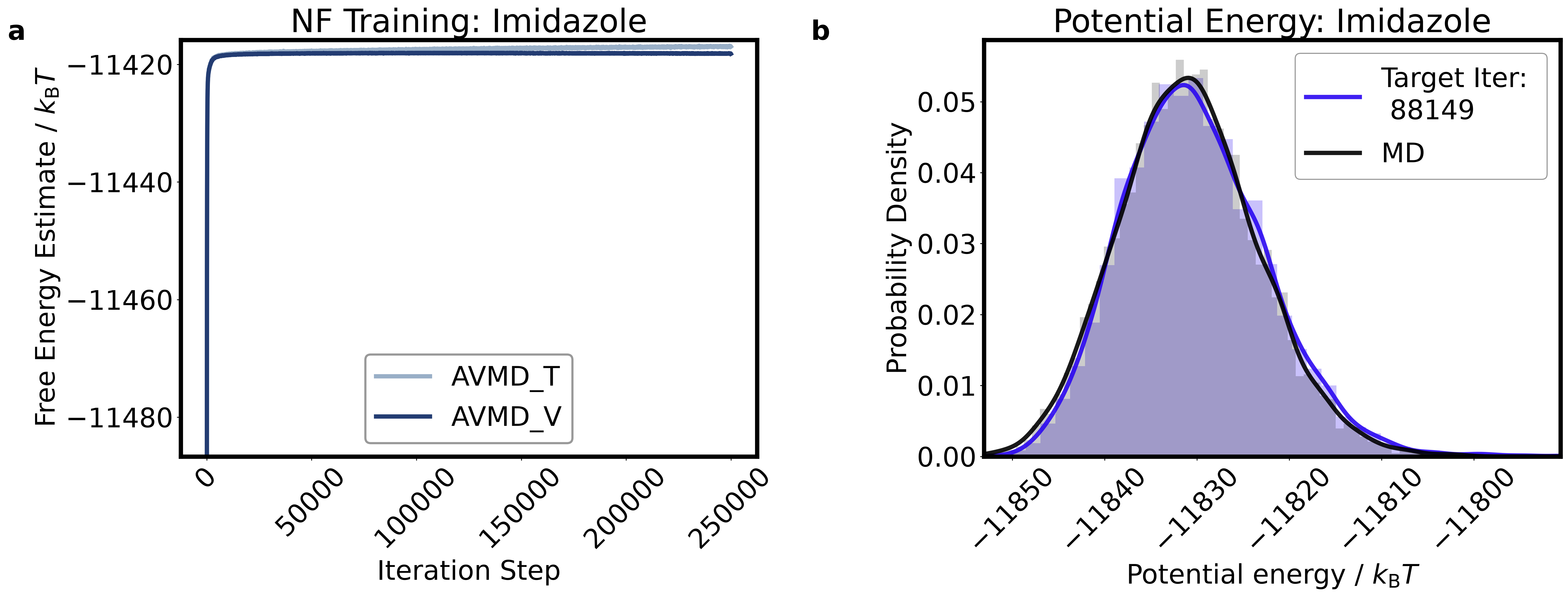}
  \caption[Imidazole (solid phase): NF training and potential energy density]{\textbf{a} Training progression of the normalizing flow trained for the solid phase of imidazole. \textbf{b} Potential energy density of the normalizing flow model chosen for the free energy calculation, compared with configurations from NVT simulation of imidazole. 99.95\% of data points from the normalizing flow model are plotted.}
  \label{fig:si-solid-12_imidazole}
\end{figure}

\begin{figure}[htbp]
  \centering
  \includegraphics[width=\linewidth]{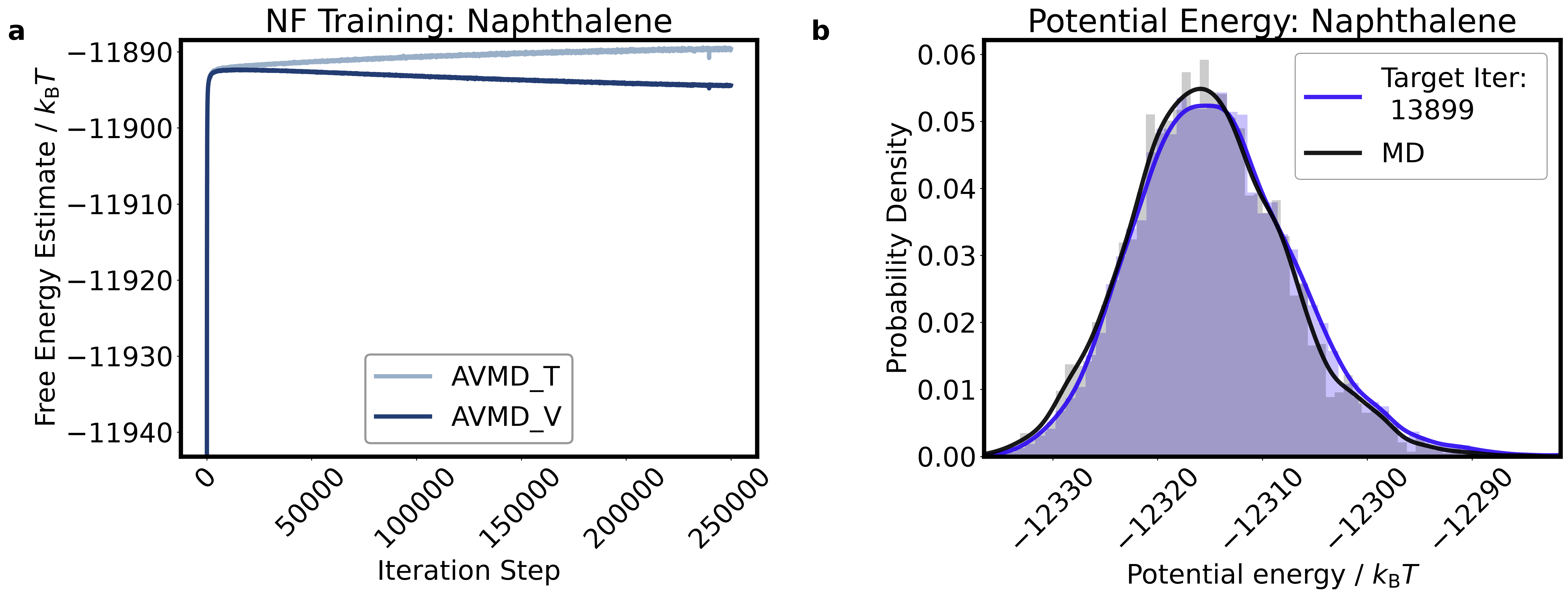}
  \caption[Naphthalene (solid phase): NF training and potential energy density]{\textbf{a} Training progression of the normalizing flow trained for the solid phase of naphthalene. \textbf{b} Potential energy density of the normalizing flow model chosen for the free energy calculation, compared with configurations from NVT simulation of naphthalene. 99.95\% of data points from the normalizing flow model are plotted.}
  \label{fig:si-solid-13_naphthalene}
\end{figure}

\begin{figure}[htbp]
  \centering
  \includegraphics[width=\linewidth]{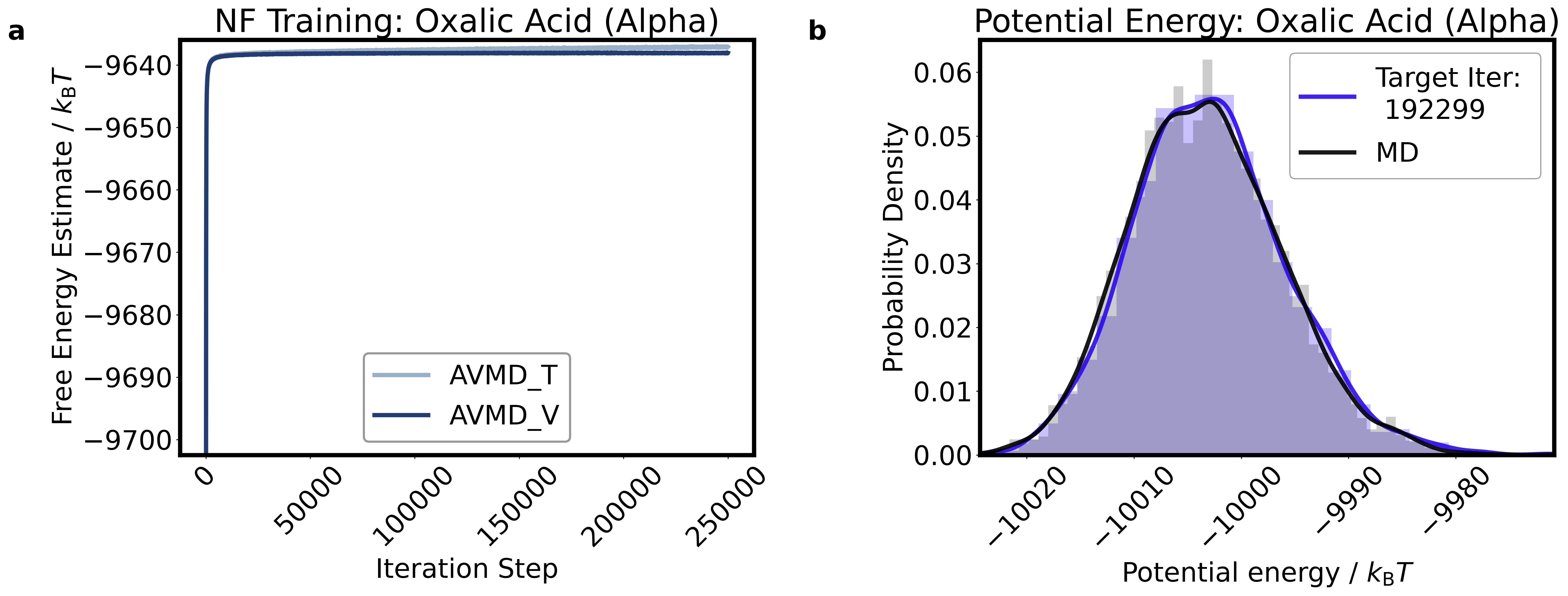}
  \caption[$\alpha$-oxalic acid (solid phase): NF training and potential energy density]{\textbf{a} Training progression of the normalizing flow trained for the solid phase of $\alpha$-oxalic acid. \textbf{b} Potential energy density of the normalizing flow model chosen for the free energy calculation, compared with configurations from NVT simulation of $\alpha$-oxalic acid. 99.95\% of data points from the normalizing flow model are plotted.}
  \label{fig:si-solid-14_oxalic_acid_alpha}
\end{figure}

\begin{figure}[htbp]
  \centering
  \includegraphics[width=\linewidth]{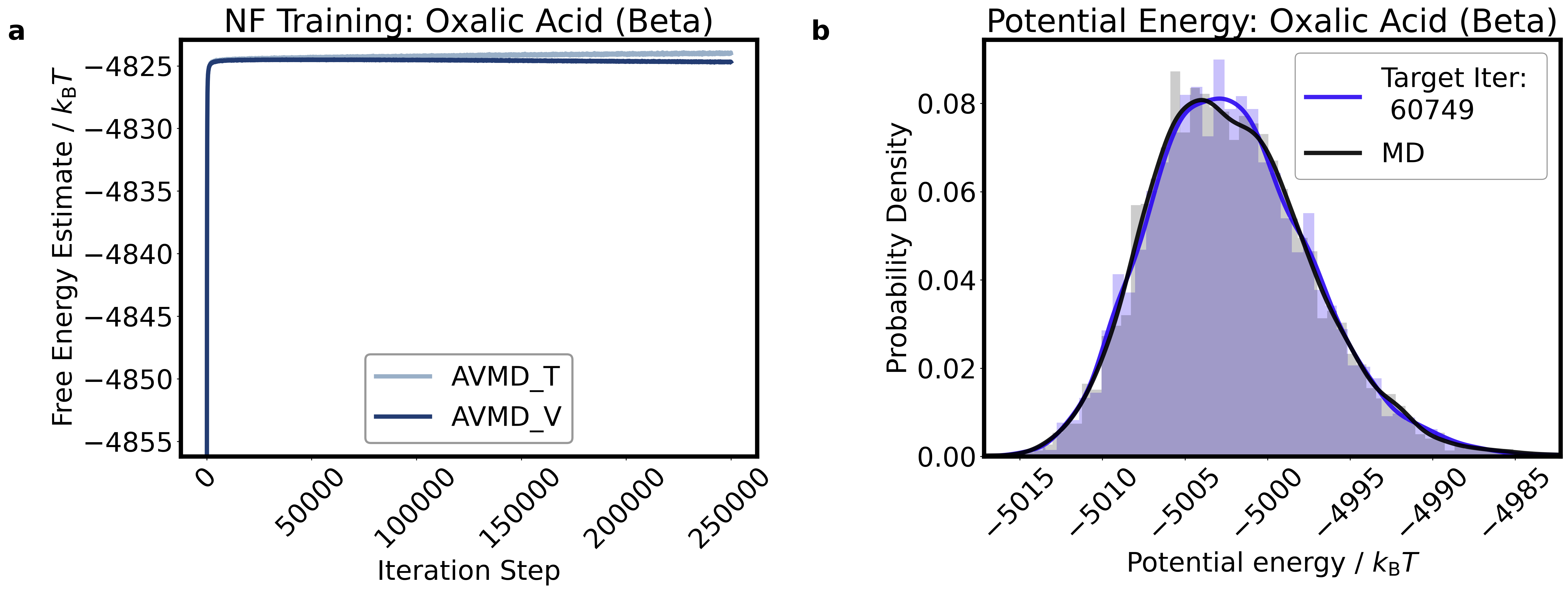}
  \caption[$\beta$-oxalic acid (solid phase): NF training and potential energy density]{\textbf{a} Training progression of the normalizing flow trained for the solid phase of $\beta$-oxalic acid. \textbf{b} Potential energy density of the normalizing flow model chosen for the free energy calculation, compared with configurations from NVT simulation of $\beta$-oxalic acid. 99.95\% of data points from the normalizing flow model are plotted.}
  \label{fig:si-solid-15_oxalic_acid_beta}
\end{figure}

\begin{figure}[htbp]
  \centering
  \includegraphics[width=\linewidth]{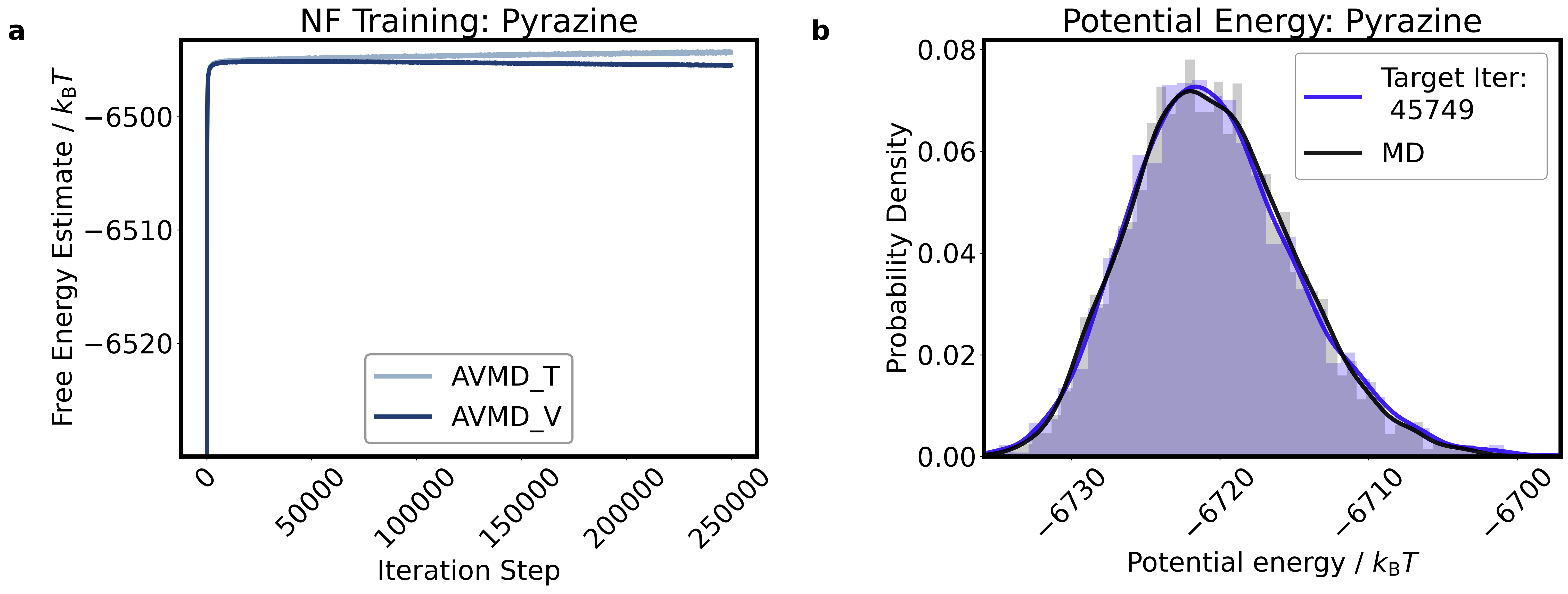}
  \caption[Pyrazine (solid phase): NF training and potential energy density]{\textbf{a} Training progression of the normalizing flow trained for the solid phase of pyrazine. \textbf{b} Potential energy density of the normalizing flow model chosen for the free energy calculation, compared with configurations from NVT simulation of pyrazine. 99.95\% of data points from the normalizing flow model are plotted.}
  \label{fig:si-solid-16_pyrazine}
\end{figure}

\begin{figure}[htbp]
  \centering
  \includegraphics[width=\linewidth]{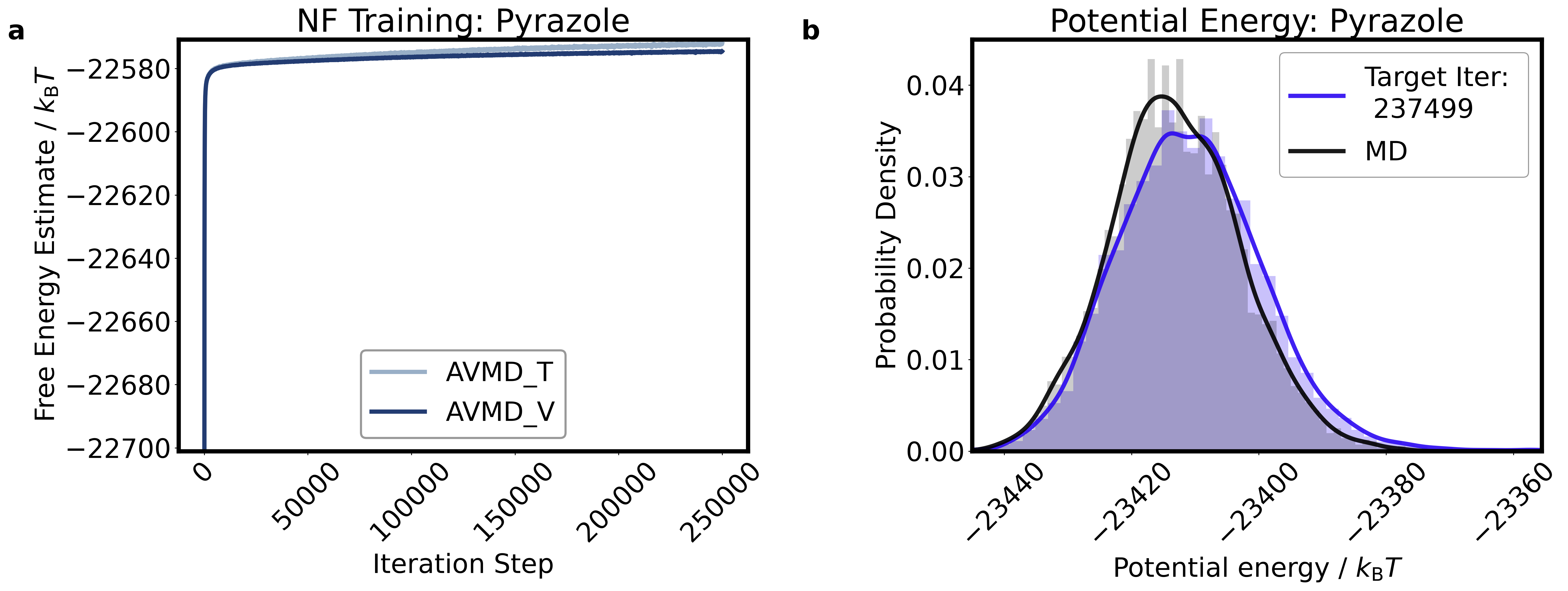}
  \caption[Pyrazole (solid phase): NF training and potential energy density]{\textbf{a} Training progression of the normalizing flow trained for the solid phase of pyrazole. \textbf{b} Potential energy density of the normalizing flow model chosen for the free energy calculation, compared with configurations from NVT simulation of pyrazole. 99.95\% of data points from the normalizing flow model are plotted.}
  \label{fig:si-solid-17_pyrazole}
\end{figure}

\begin{figure}[htbp]
  \centering
  \includegraphics[width=\linewidth]{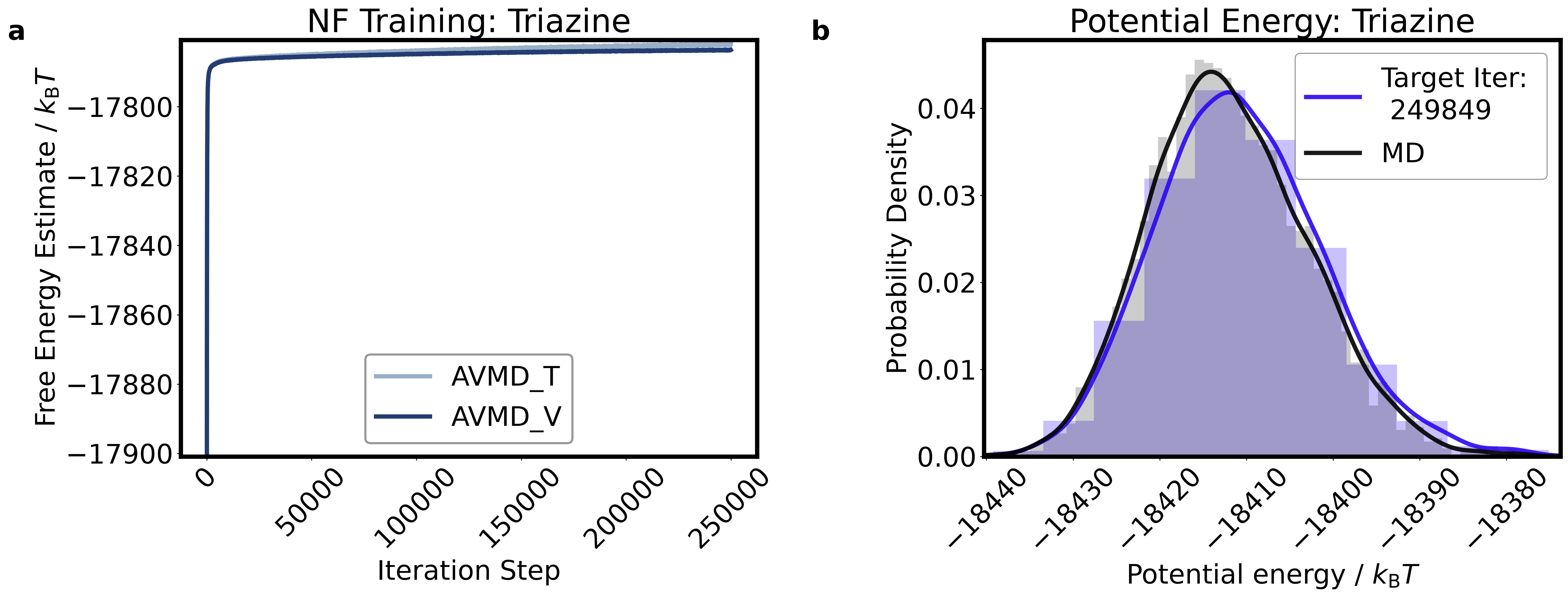}
  \caption[Triazine (solid phase): NF training and potential energy density]{\textbf{a} Training progression of the normalizing flow trained for the solid phase of triazine. \textbf{b} Potential energy density of the normalizing flow model chosen for the free energy calculation, compared with configurations from NVT simulation of triazine. 99.95\% of data points from the normalizing flow model are plotted.}
  \label{fig:si-solid-18_triazine}
\end{figure}

\begin{figure}[htbp]
  \centering
  \includegraphics[width=\linewidth]{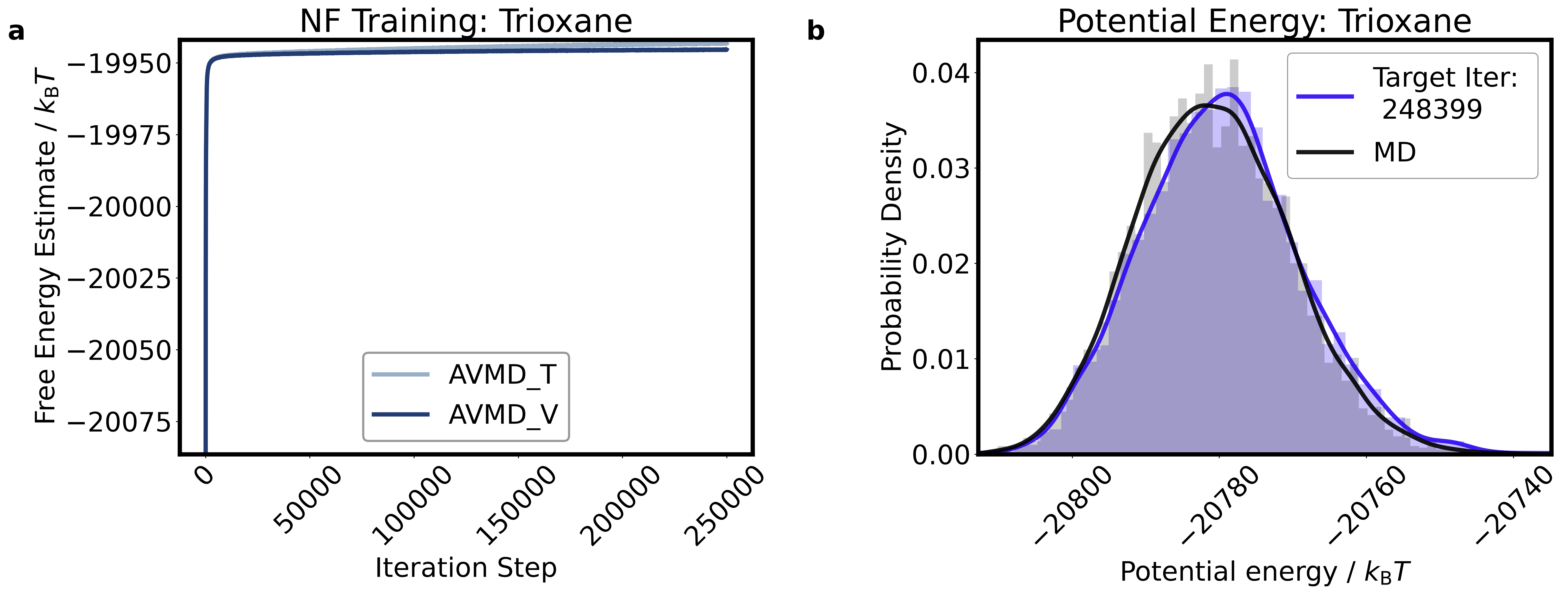}
  \caption[Trioxane (solid phase): NF training and potential energy density]{\textbf{a} Training progression of the normalizing flow trained for the solid phase of trioxane. \textbf{b} Potential energy density of the normalizing flow model chosen for the free energy calculation, compared with configurations from NVT simulation of trioxane. 99.95\% of data points from the normalizing flow model are plotted.}
  \label{fig:si-solid-19_trioxane}
\end{figure}

\begin{figure}[htbp]
  \centering
  \includegraphics[width=\linewidth]{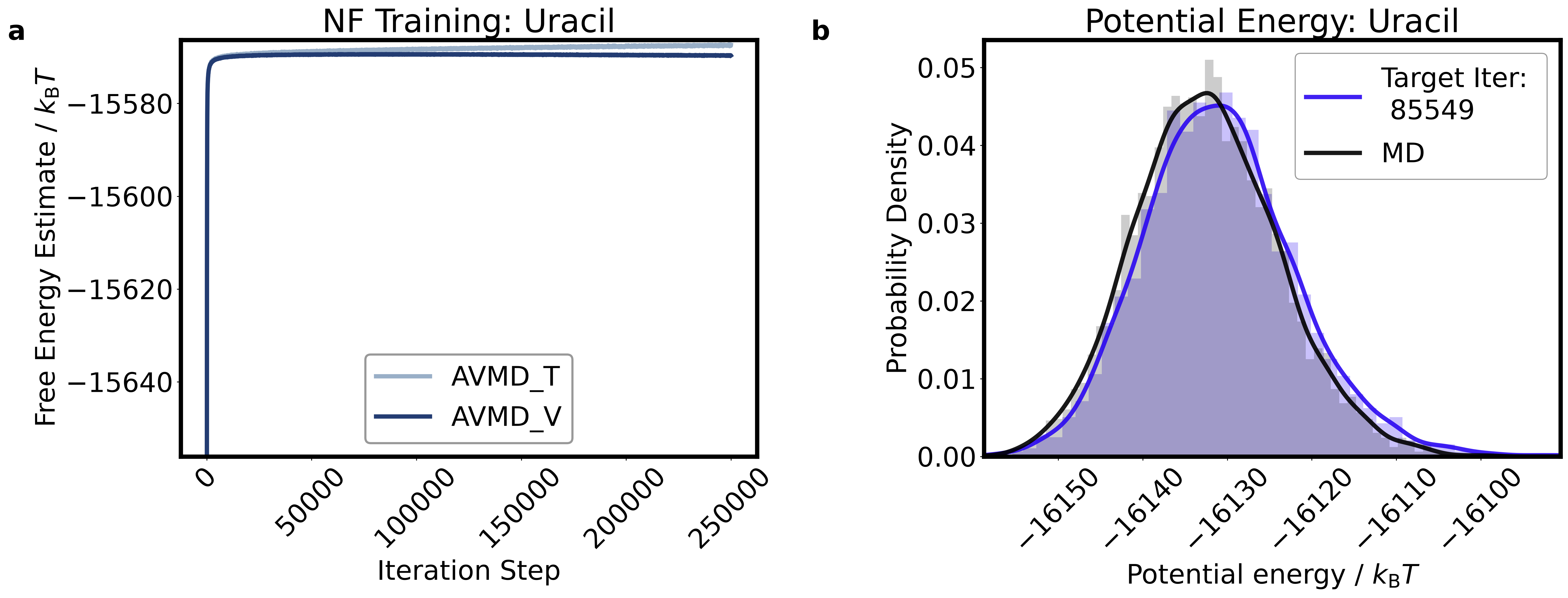}
  \caption[Uracil (solid phase): NF training and potential energy density]{\textbf{a} Training progression of the normalizing flow trained for the solid phase of uracil. \textbf{b} Potential energy density of the normalizing flow model chosen for the free energy calculation, compared with configurations from NVT simulation of uracil. 99.95\% of data points from the normalizing flow model are plotted.}
  \label{fig:si-solid-20_uracil}
\end{figure}

\begin{figure}[htbp]
  \centering
  \includegraphics[width=\linewidth]{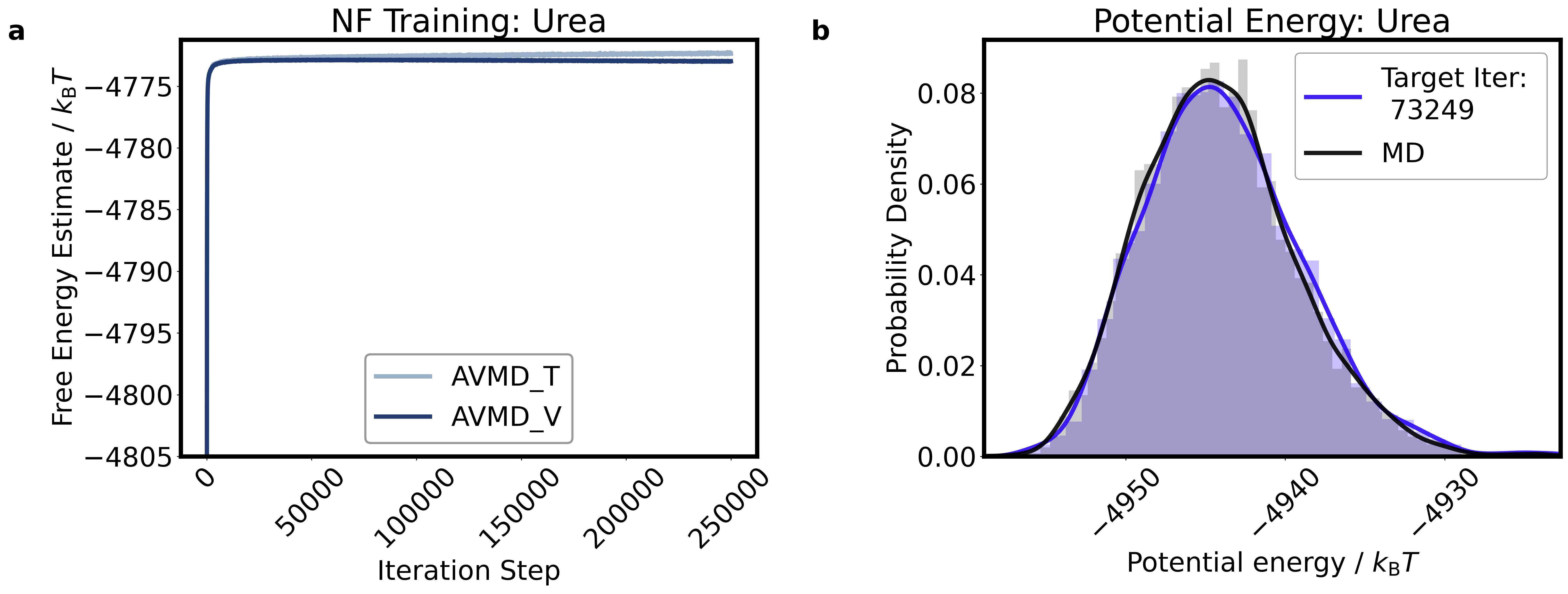}
  \caption[Urea (solid phase): NF training and potential energy density]{\textbf{a} Training progression of the normalizing flow trained for the solid phase of urea. \textbf{b} Potential energy density of the normalizing flow model chosen for the free energy calculation, compared with configurations from NVT simulation of urea. 99.95\% of data points from the normalizing flow model are plotted.}
  \label{fig:si-solid-21_urea}
\end{figure}

\begin{figure}[htbp]
  \centering
  \includegraphics[width=\linewidth]{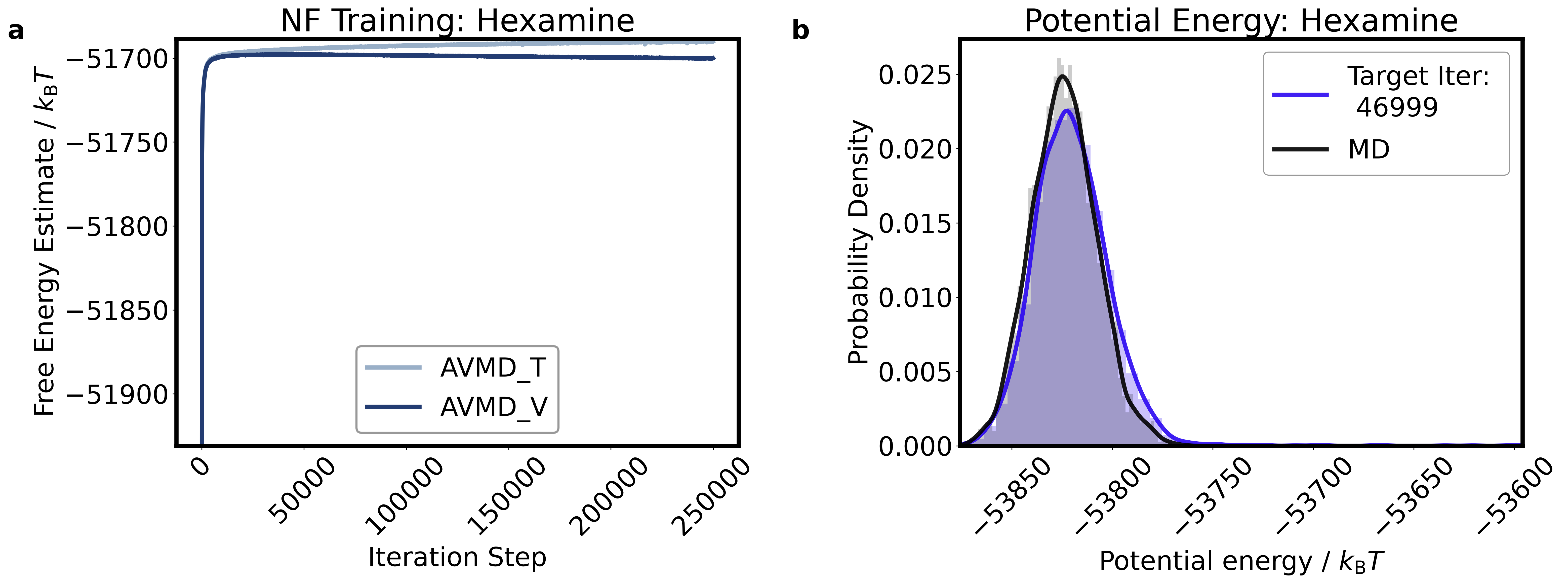}
  \caption[Hexamine (solid phase): NF training and potential energy density]{\textbf{a} Training progression of the normalizing flow trained for the solid phase of hexamine. \textbf{b} Potential energy density of the normalizing flow model chosen for the free energy calculation, compared with configurations from NVT simulation of hexamine. 99.95\% of data points from the normalizing flow model are plotted.}
  \label{fig:si-solid-22_hexamine}
\end{figure}

\begin{figure}[htbp]
  \centering
  \includegraphics[width=\linewidth]{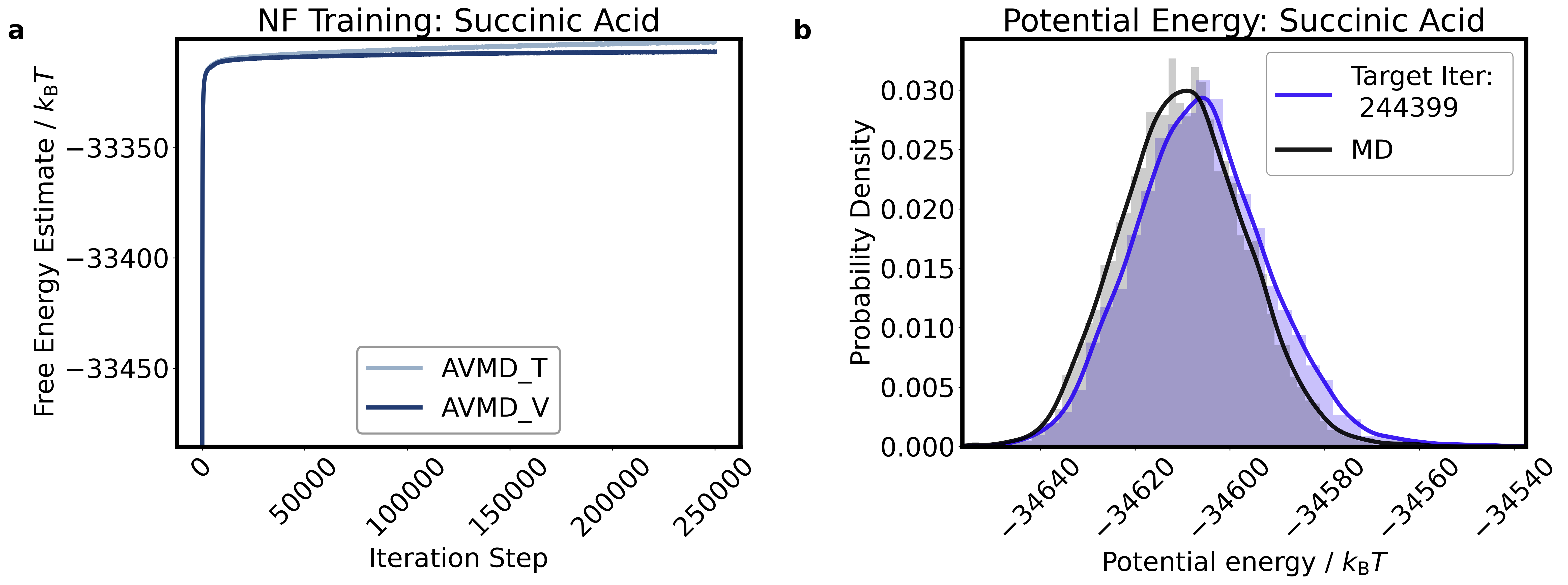}
  \caption[Succinic acid (solid phase): NF training and potential energy density]{\textbf{a} Training progression of the normalizing flow trained for the solid phase of succinic acid. \textbf{b} Potential energy density of the normalizing flow model chosen for the free energy calculation, compared with configurations from NVT simulation of succinic acid. 99.95\% of data points from the normalizing flow model are plotted.}
  \label{fig:si-solid-23_succinic_acid}
\end{figure}

The training progression of the normalizing flows (NF) for the solid phase of the X23 dataset is shown in Figures~\ref{fig:si-solid-01_cyclohexanedione}--\ref{fig:si-solid-23_succinic_acid} (part \textbf{a} of each figure). Part \textbf{b} shows the potential energy density obtained from the normalizing flow that maximises the free energy estimate, together with the potential energy distribution from NVT simulations of each system. Unless otherwise stated, the potential energy distributions show 99.95\% of data points from the normalizing flow models. For each system, 5000 configurations were generated from the model; the model used is indicated in the legend of part \textbf{b}. Further implementation details are provided in the main text.

\clearpage

\clearpage
\section{X23: Gas Phase}
\begin{figure}[htbp]
  \centering
  \includegraphics[width=\linewidth]{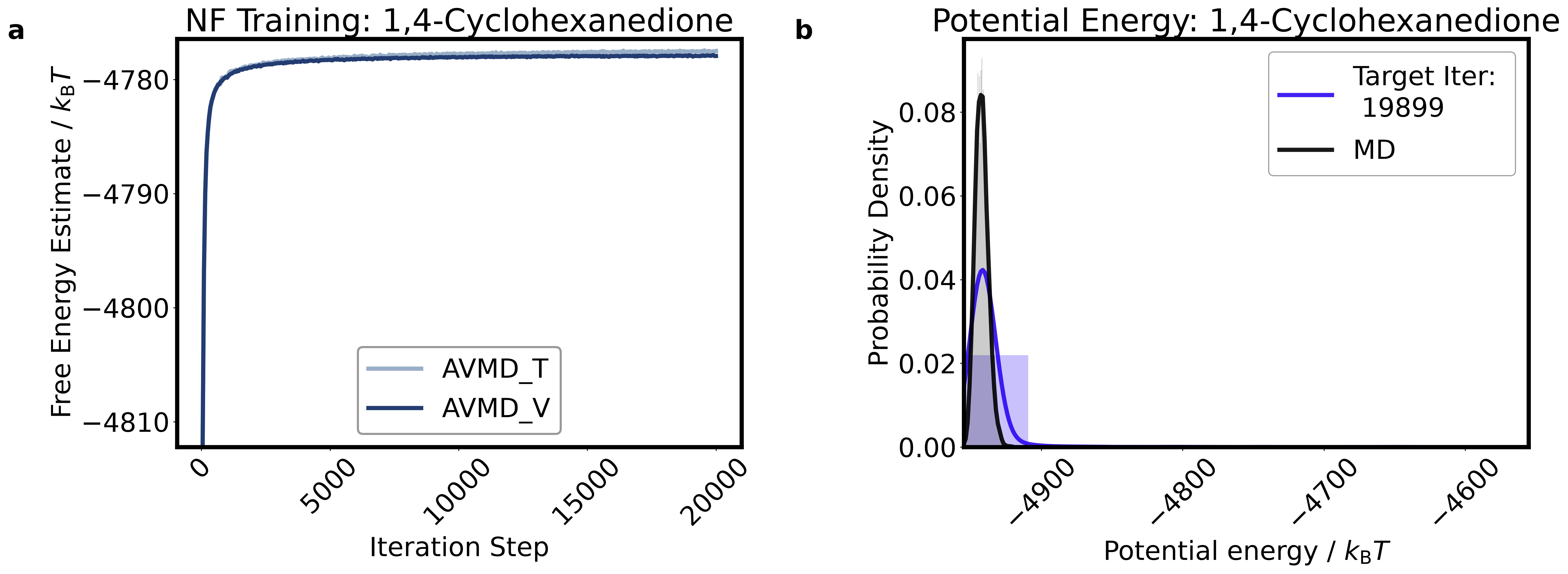}
  \caption[1,4-cyclohexanedione (gas phase): NF training and potential energy density]{\textbf{a} Training progression of the normalizing flow trained for the gas phase of 1,4-cyclohexanedione. \textbf{b} Potential energy density of the normalizing flow model chosen for the free energy calculation, compared with configurations from NVT simulation of 1,4-cyclohexanedione. 99.95\% of data points from the normalizing flow model are plotted.}
  \label{fig:si-gas-01_cyclohexanedione}
\end{figure}

\begin{figure}[htbp]
  \centering
  \includegraphics[width=\linewidth]{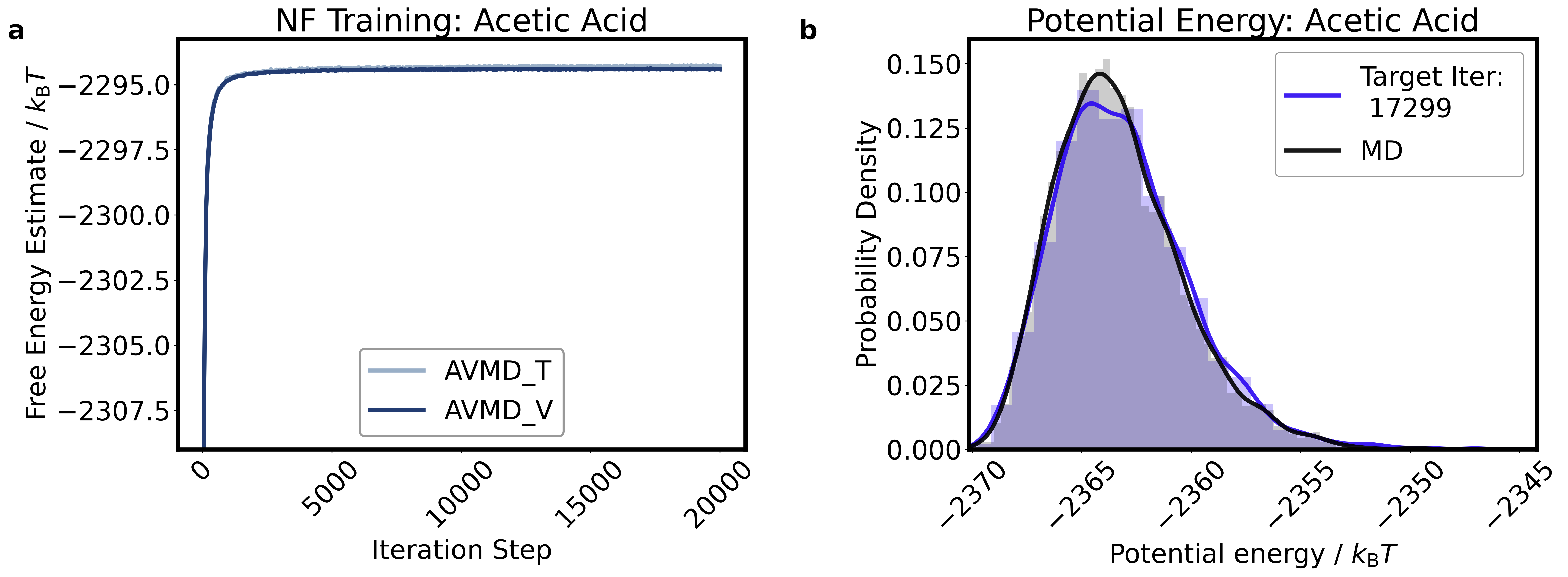}
  \caption[Acetic acid (gas phase): NF training and potential energy density]{\textbf{a} Training progression of the normalizing flow trained for the gas phase of acetic acid. \textbf{b} Potential energy density of the normalizing flow model chosen for the free energy calculation, compared with configurations from NVT simulation of acetic acid. 99.95\% of data points from the normalizing flow model are plotted.}
  \label{fig:si-gas-02_acetic_acid}
\end{figure}

\begin{figure}[htbp]
  \centering
  \includegraphics[width=\linewidth]{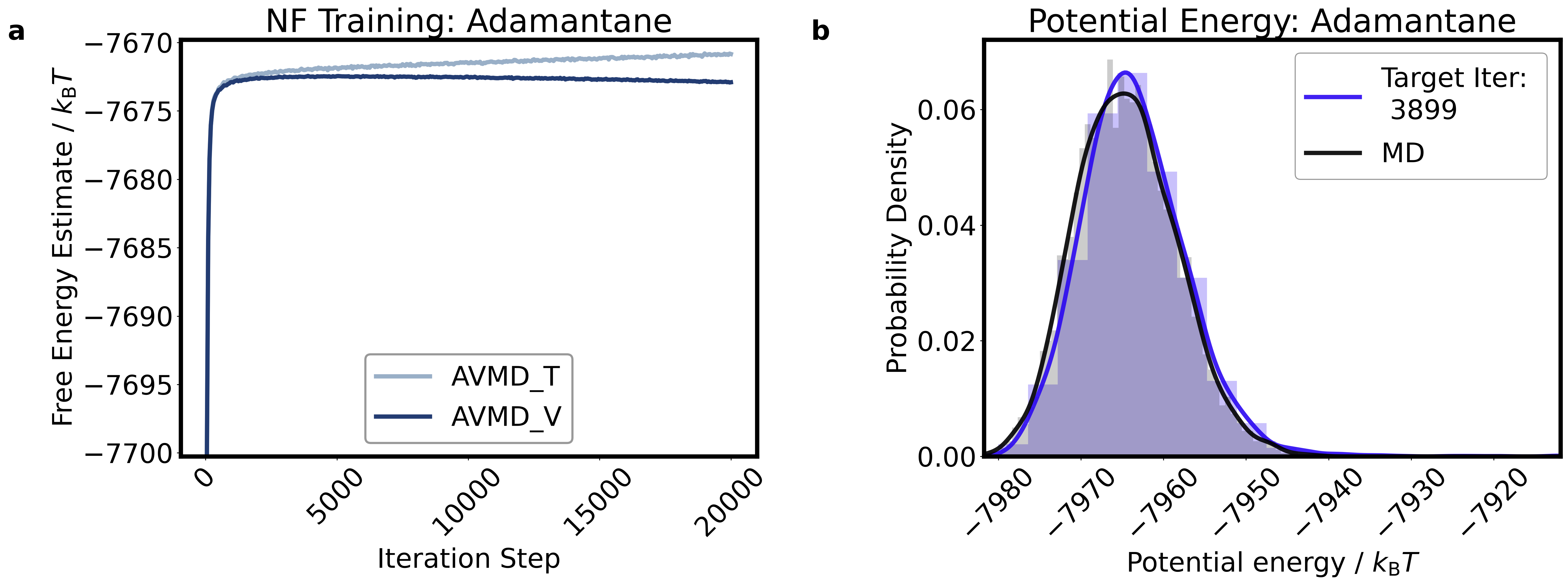}
  \caption[Adamantane (gas phase): NF training and potential energy density]{\textbf{a} Training progression of the normalizing flow trained for the gas phase of adamantane. \textbf{b} Potential energy density of the normalizing flow model chosen for the free energy calculation, compared with configurations from NVT simulation of adamantane. 99.95\% of data points from the normalizing flow model are plotted.}
  \label{fig:si-gas-03_adamantane}
\end{figure}

\begin{figure}[htbp]
  \centering
  \includegraphics[width=\linewidth]{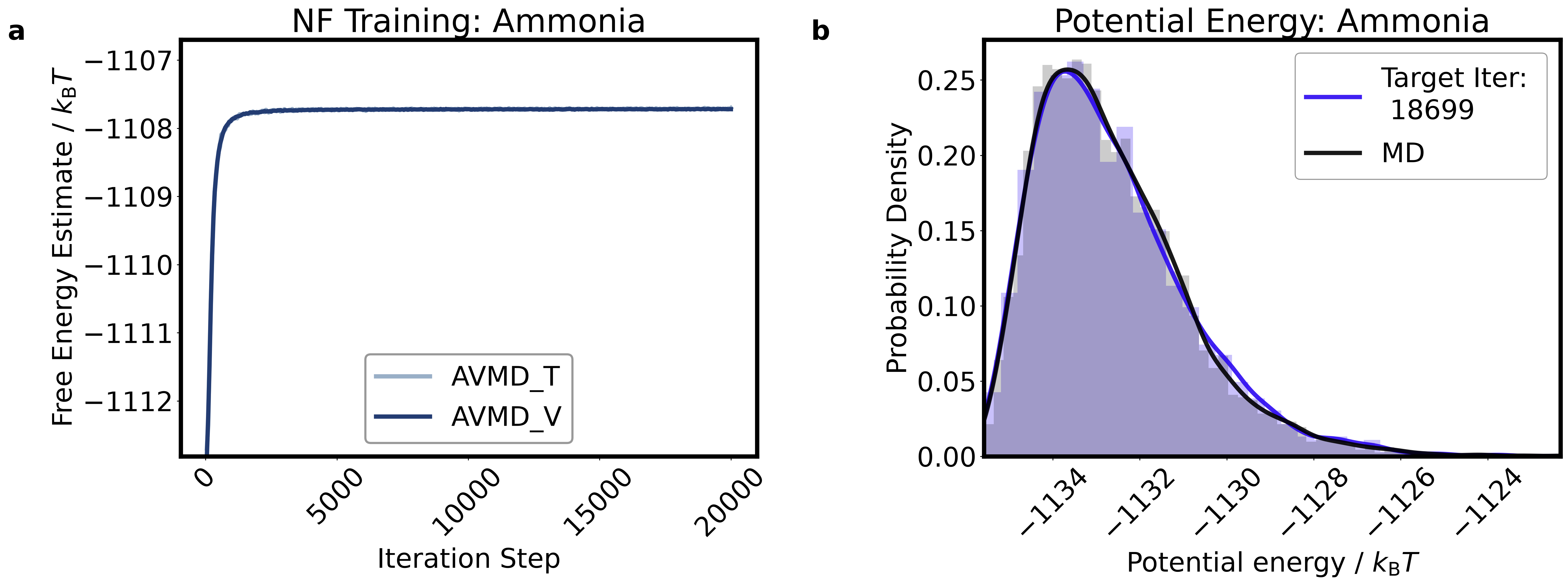}
  \caption[Ammonia (gas phase): NF training and potential energy density]{\textbf{a} Training progression of the normalizing flow trained for the gas phase of ammonia. \textbf{b} Potential energy density of the normalizing flow model chosen for the free energy calculation, compared with configurations from NVT simulation of ammonia. 99.95\% of data points from the normalizing flow model are plotted.}
  \label{fig:si-gas-04_ammonia}
\end{figure}

\begin{figure}[htbp]
  \centering
  \includegraphics[width=\linewidth]{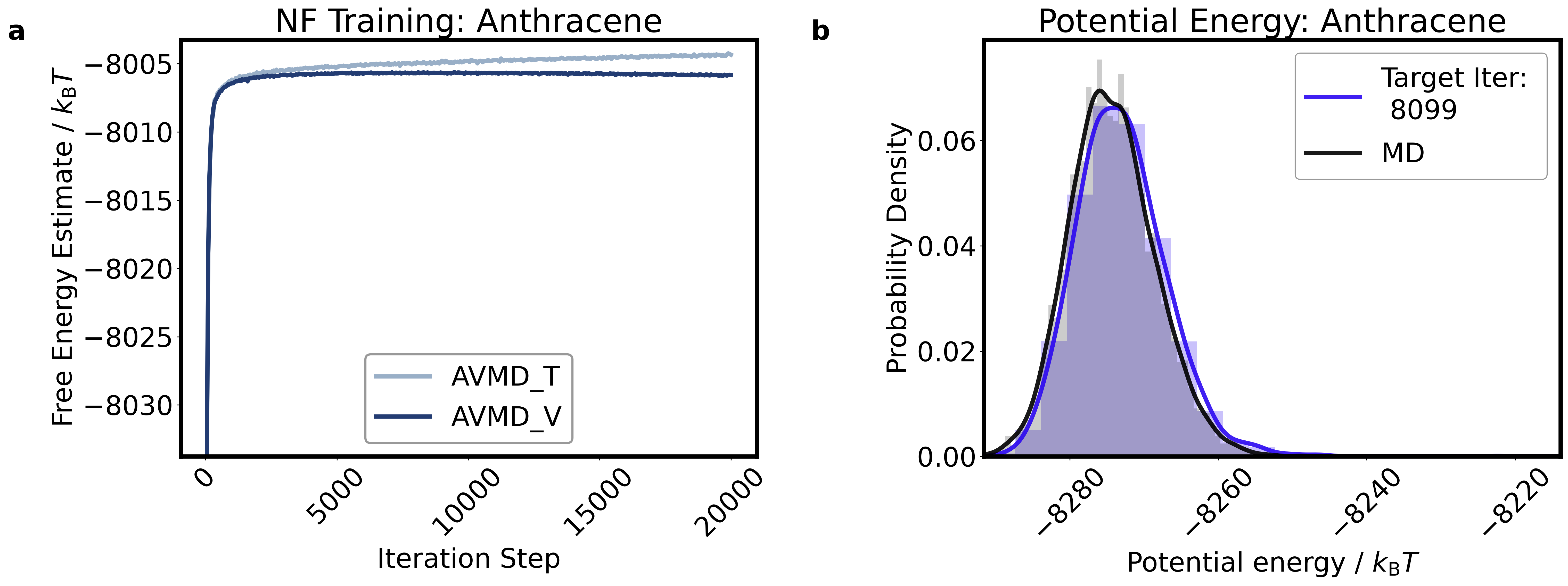}
  \caption[Anthracene (gas phase): NF training and potential energy density]{\textbf{a} Training progression of the normalizing flow trained for the gas phase of anthracene. \textbf{b} Potential energy density of the normalizing flow model chosen for the free energy calculation, compared with configurations from NVT simulation of anthracene. 99.95\% of data points from the normalizing flow model are plotted.}
  \label{fig:si-gas-05_anthracene}
\end{figure}

\begin{figure}[htbp]
  \centering
  \includegraphics[width=\linewidth]{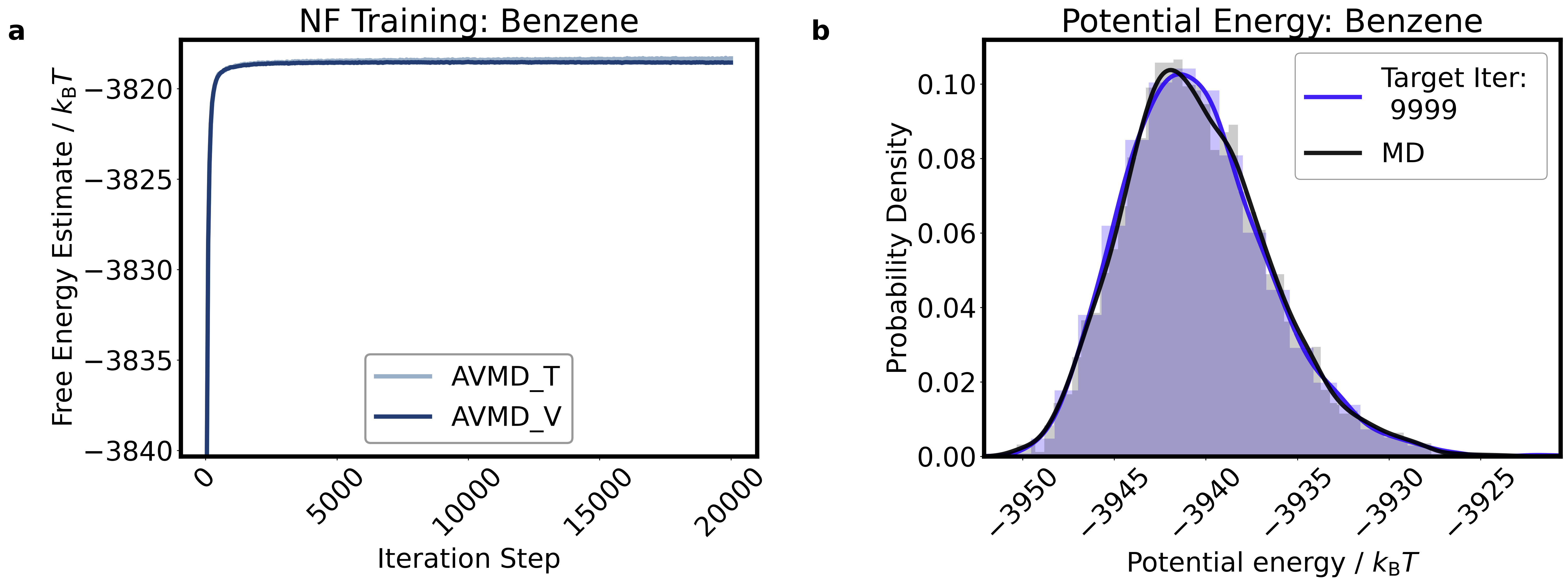}
  \caption[Benzene (gas phase): NF training and potential energy density]{\textbf{a} Training progression of the normalizing flow trained for the gas phase of benzene. \textbf{b} Potential energy density of the normalizing flow model chosen for the free energy calculation, compared with configurations from NVT simulation of benzene. 99.95\% of data points from the normalizing flow model are plotted.}
  \label{fig:si-gas-06_benzene}
\end{figure}

\begin{figure}[htbp]
  \centering
  \includegraphics[width=\linewidth]{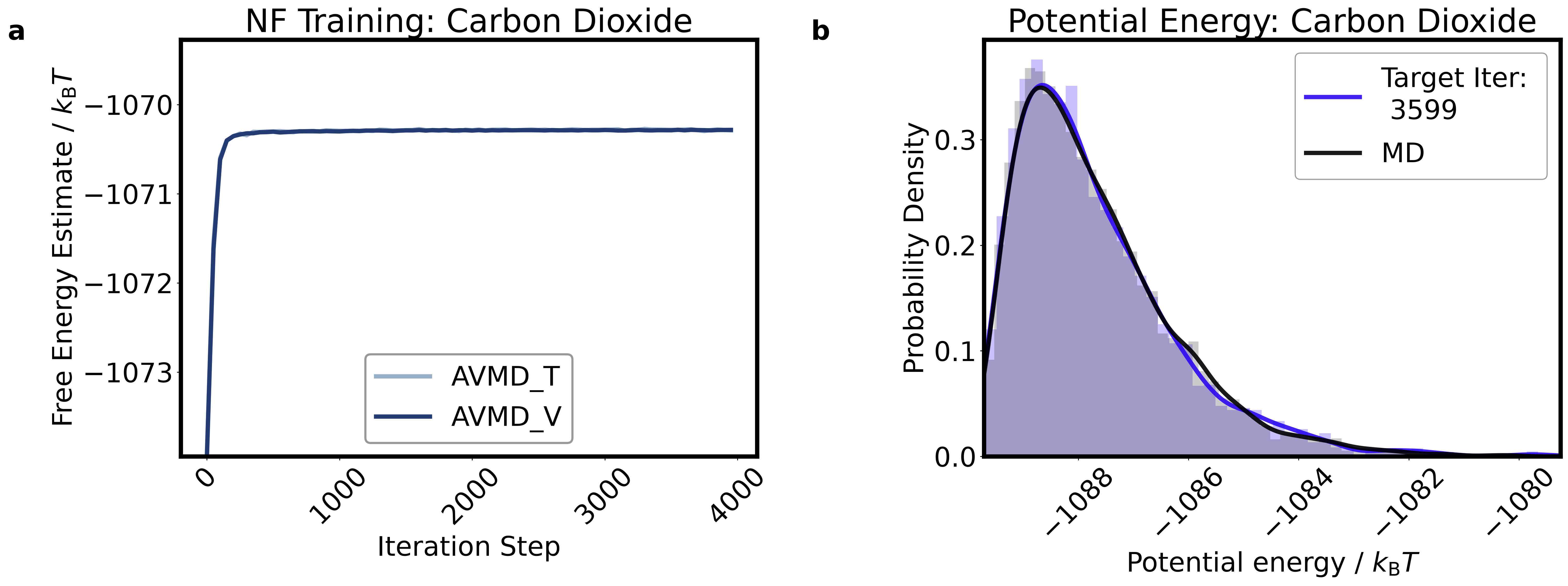}
  \caption[Carbon dioxide (gas phase): NF training and potential energy density]{\textbf{a} Training progression of the normalizing flow trained for the gas phase of carbon dioxide. \textbf{b} Potential energy density of the normalizing flow model chosen for the free energy calculation, compared with configurations from NVT simulation of carbon dioxide. 99.95\% of data points from the normalizing flow model are plotted.}
  \label{fig:si-gas-07_co2}
\end{figure}

\begin{figure}[htbp]
  \centering
  \includegraphics[width=\linewidth]{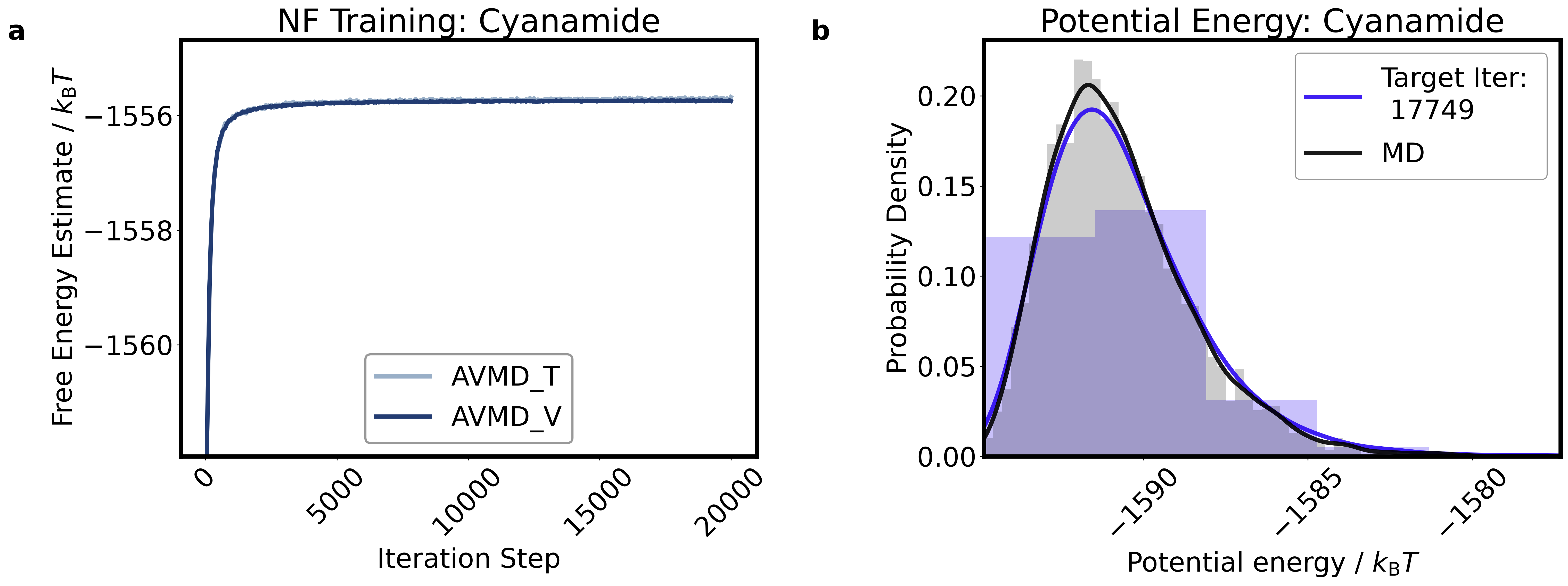}
  \caption[Cyanamide (gas phase): NF training and potential energy density]{\textbf{a} Training progression of the normalizing flow trained for the gas phase of cyanamide. \textbf{b} Potential energy density of the normalizing flow model chosen for the free energy calculation, compared with configurations from NVT simulation of cyanamide. 99.95\% of data points from the normalizing flow model are plotted.}
  \label{fig:si-gas-08_cyanamide}
\end{figure}

\begin{figure}[htbp]
  \centering
  \includegraphics[width=\linewidth]{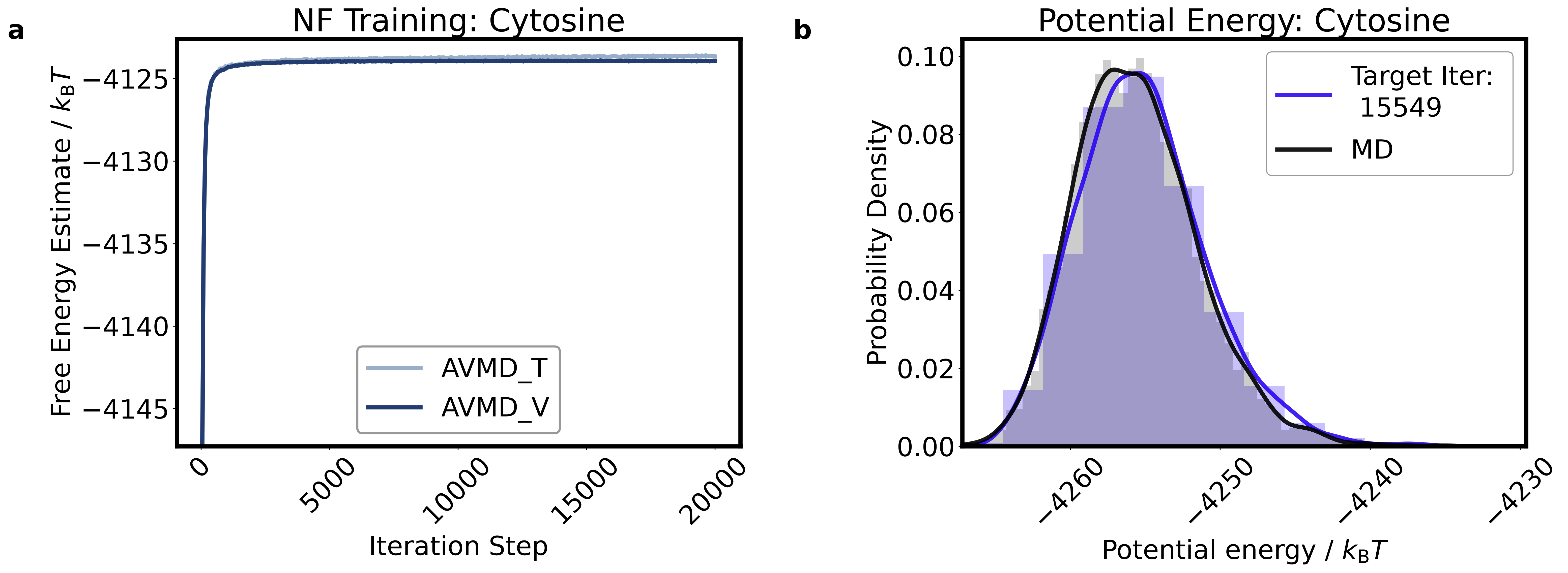}
  \caption[Cytosine (gas phase): NF training and potential energy density]{\textbf{a} Training progression of the normalizing flow trained for the gas phase of cytosine. \textbf{b} Potential energy density of the normalizing flow model chosen for the free energy calculation, compared with configurations from NVT simulation of cytosine. 99.95\% of data points from the normalizing flow model are plotted.}
  \label{fig:si-gas-09_cytosine}
\end{figure}

\begin{figure}[htbp]
  \centering
  \includegraphics[width=\linewidth]{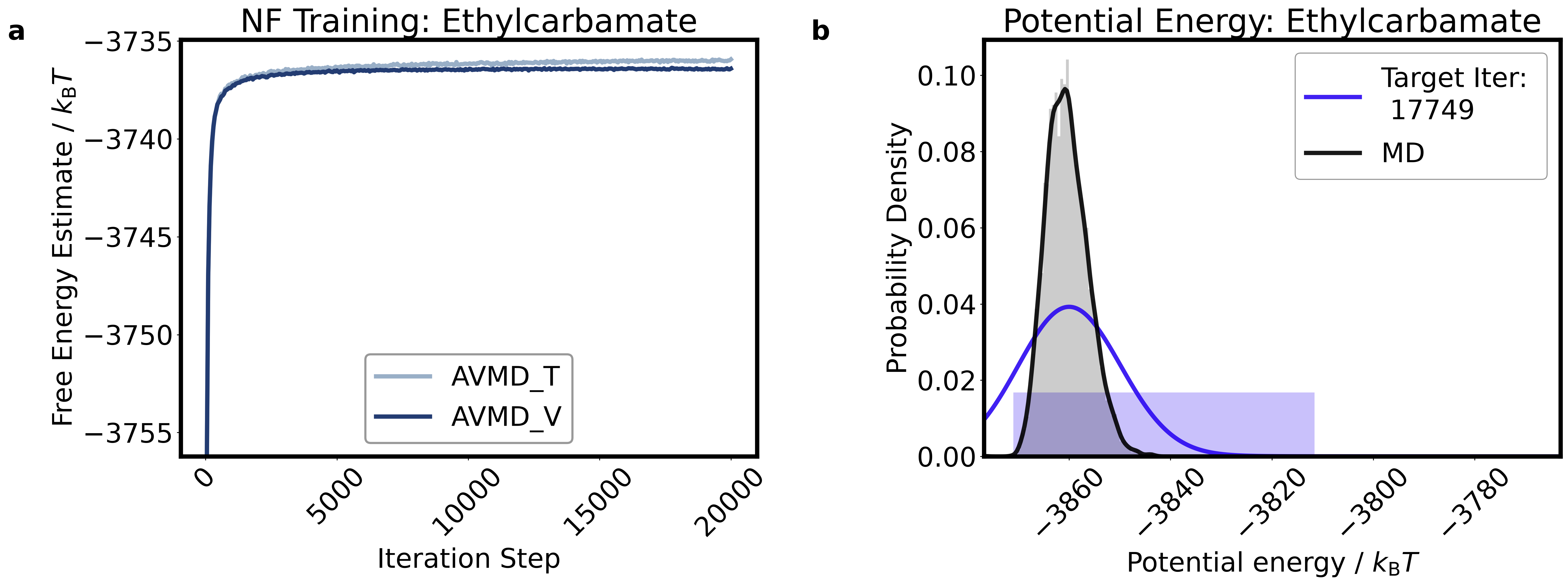}
  \caption[Ethyl carbamate (gas phase): NF training and potential energy density]{\textbf{a} Training progression of the normalizing flow trained for the gas phase of ethyl carbamate. \textbf{b} Potential energy density of the normalizing flow model chosen for the free energy calculation, compared with configurations from NVT simulation of ethyl carbamate. 99.95\% of data points from the normalizing flow model are plotted.}
  \label{fig:si-gas-10_ethylcarbamate}
\end{figure}

\begin{figure}[htbp]
  \centering
  \includegraphics[width=\linewidth]{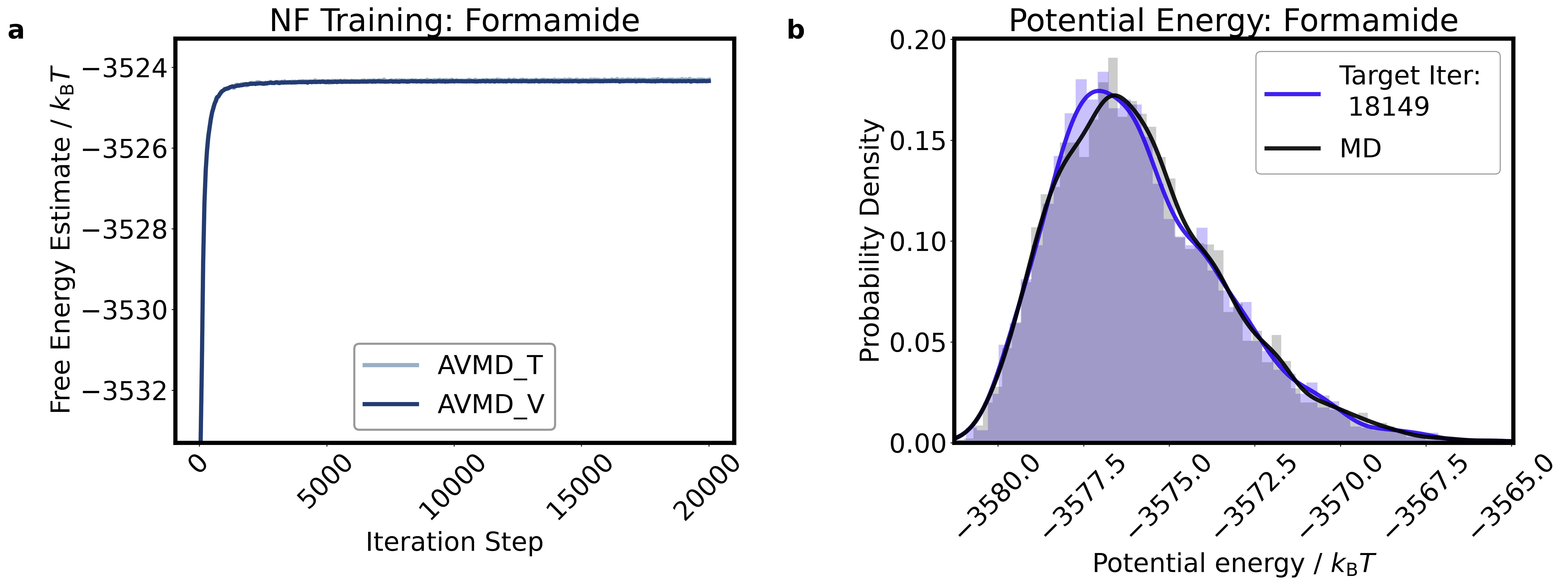}
  \caption[Formamide (gas phase): NF training and potential energy density]{\textbf{a} Training progression of the normalizing flow trained for the gas phase of formamide. \textbf{b} Potential energy density of the normalizing flow model chosen for the free energy calculation, compared with configurations from NVT simulation of formamide. 99.95\% of data points from the normalizing flow model are plotted.}
  \label{fig:si-gas-11_formamide}
\end{figure}

\begin{figure}[htbp]
  \centering
  \includegraphics[width=\linewidth]{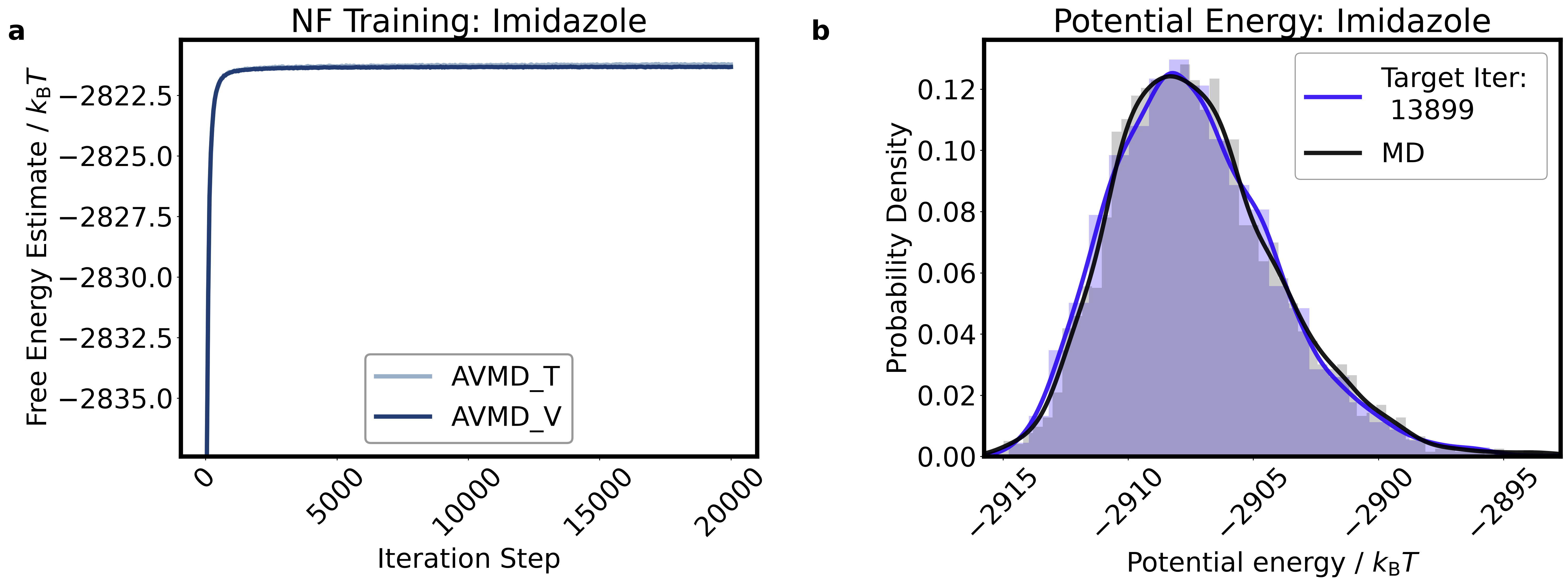}
  \caption[Imidazole (gas phase): NF training and potential energy density]{\textbf{a} Training progression of the normalizing flow trained for the gas phase of imidazole. \textbf{b} Potential energy density of the normalizing flow model chosen for the free energy calculation, compared with configurations from NVT simulation of imidazole. 99.95\% of data points from the normalizing flow model are plotted.}
  \label{fig:si-gas-12_imidazole}
\end{figure}

\begin{figure}[htbp]
  \centering
  \includegraphics[width=\linewidth]{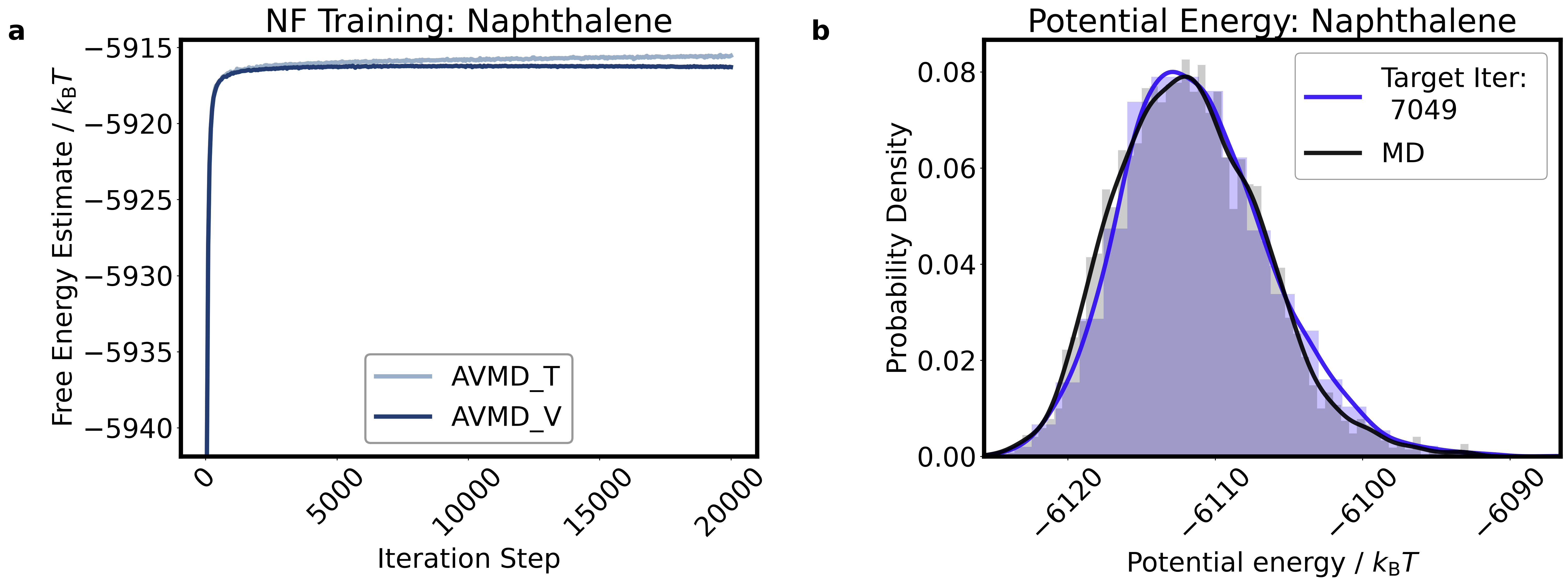}
  \caption[Naphthalene (gas phase): NF training and potential energy density]{\textbf{a} Training progression of the normalizing flow trained for the gas phase of naphthalene. \textbf{b} Potential energy density of the normalizing flow model chosen for the free energy calculation, compared with configurations from NVT simulation of naphthalene. 99.95\% of data points from the normalizing flow model are plotted.}
  \label{fig:si-gas-13_naphthalene}
\end{figure}

\begin{figure}[htbp]
  \centering
  \includegraphics[width=\linewidth]{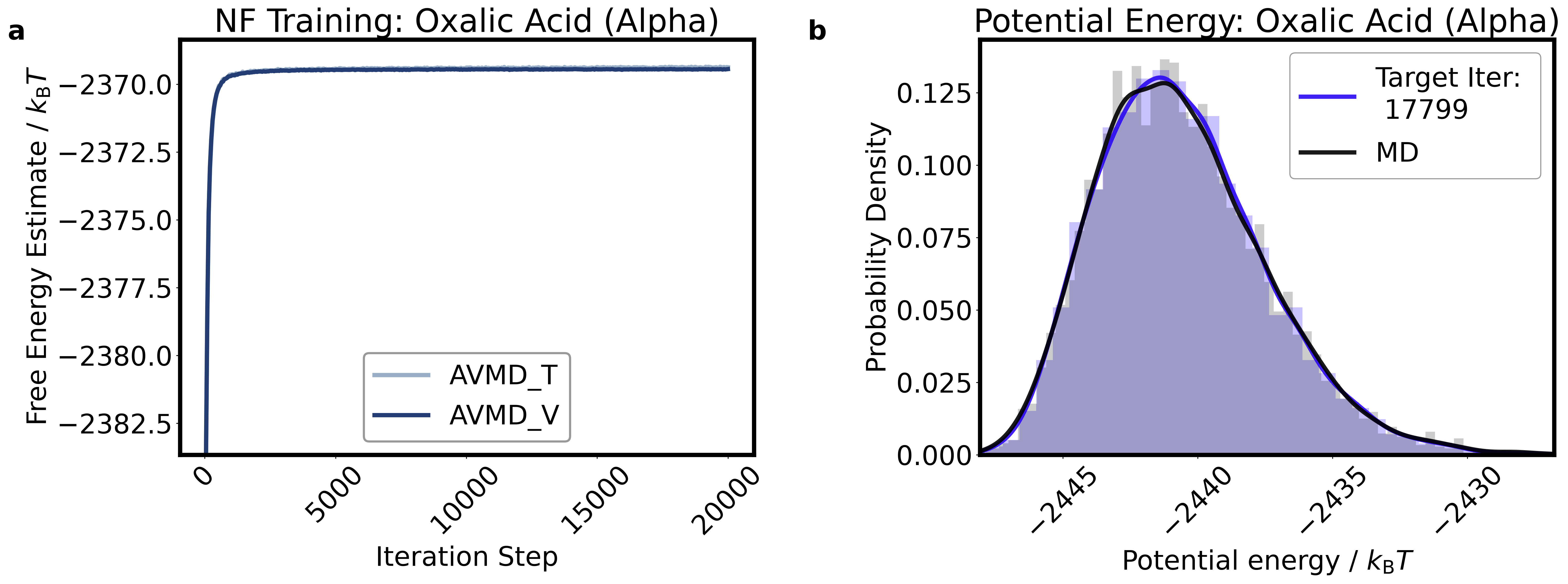}
  \caption[$\alpha$-oxalic acid (gas phase): NF training and potential energy density]{\textbf{a} Training progression of the normalizing flow trained for the gas phase of $\alpha$-oxalic acid. \textbf{b} Potential energy density of the normalizing flow model chosen for the free energy calculation, compared with configurations from NVT simulation of $\alpha$-oxalic acid. 99.95\% of data points from the normalizing flow model are plotted.}
  \label{fig:si-gas-14_oxalic_acid_alpha}
\end{figure}

\begin{figure}[htbp]
  \centering
  \includegraphics[width=\linewidth]{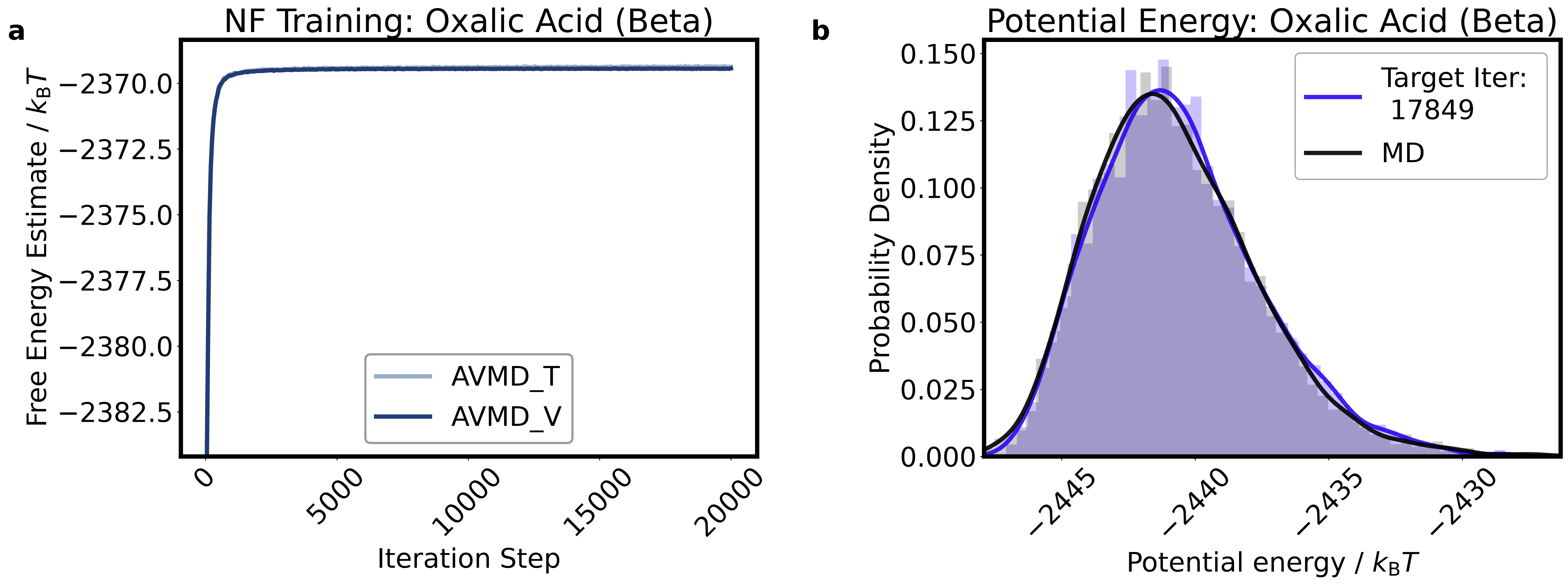}
  \caption[$\beta$-oxalic acid (gas phase): NF training and potential energy density]{\textbf{a} Training progression of the normalizing flow trained for the gas phase of $\beta$-oxalic acid. \textbf{b} Potential energy density of the normalizing flow model chosen for the free energy calculation, compared with configurations from NVT simulation of $\beta$-oxalic acid. 99.95\% of data points from the normalizing flow model are plotted.}
  \label{fig:si-gas-15_oxalic_acid_beta}
\end{figure}

\begin{figure}[htbp]
  \centering
  \includegraphics[width=\linewidth]{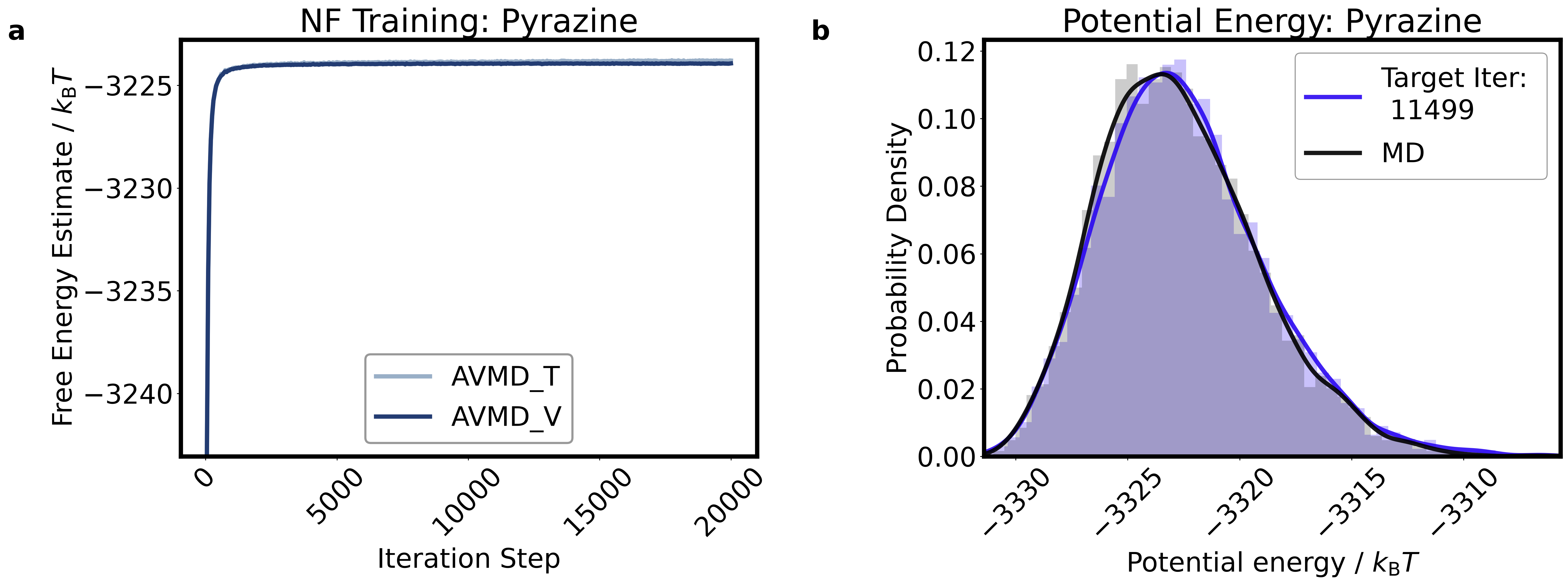}
  \caption[Pyrazine (gas phase): NF training and potential energy density]{\textbf{a} Training progression of the normalizing flow trained for the gas phase of pyrazine. \textbf{b} Potential energy density of the normalizing flow model chosen for the free energy calculation, compared with configurations from NVT simulation of pyrazine. 99.95\% of data points from the normalizing flow model are plotted.}
  \label{fig:si-gas-16_pyrazine}
\end{figure}

\begin{figure}[htbp]
  \centering
  \includegraphics[width=\linewidth]{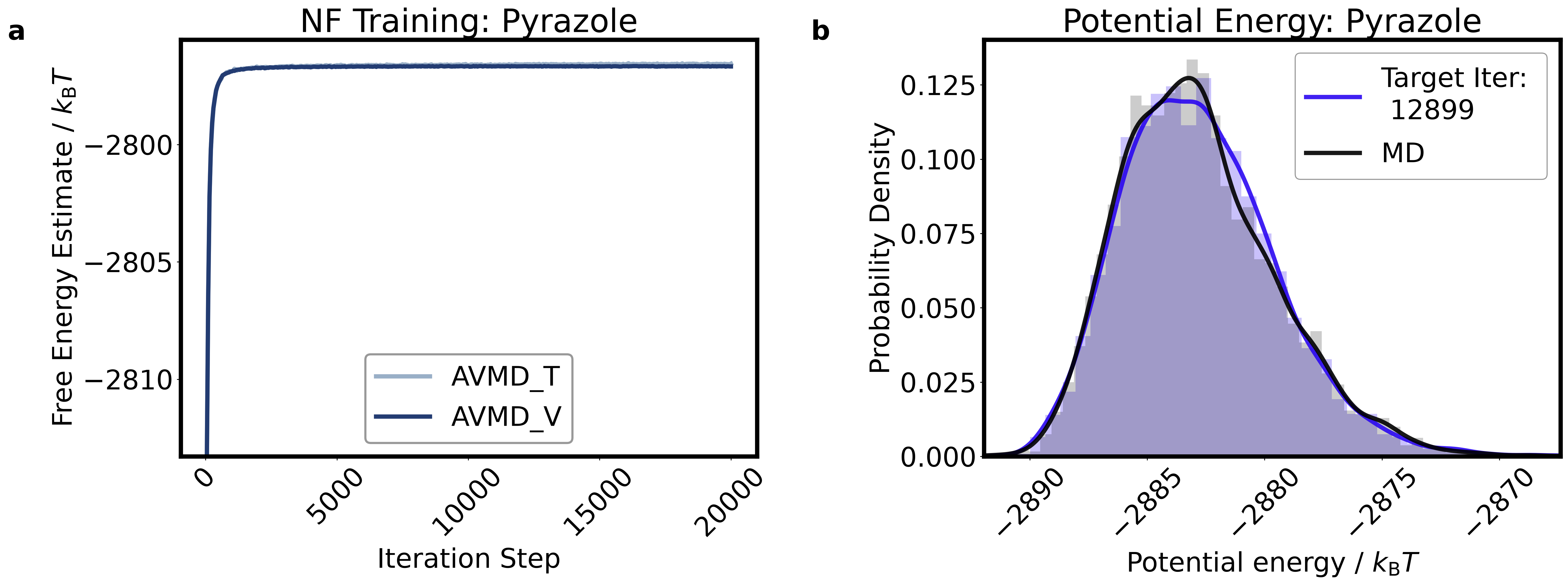}
  \caption[Pyrazole (gas phase): NF training and potential energy density]{\textbf{a} Training progression of the normalizing flow trained for the gas phase of pyrazole. \textbf{b} Potential energy density of the normalizing flow model chosen for the free energy calculation, compared with configurations from NVT simulation of pyrazole. 99.95\% of data points from the normalizing flow model are plotted.}
  \label{fig:si-gas-17_pyrazole}
\end{figure}

\begin{figure}[htbp]
  \centering
  \includegraphics[width=\linewidth]{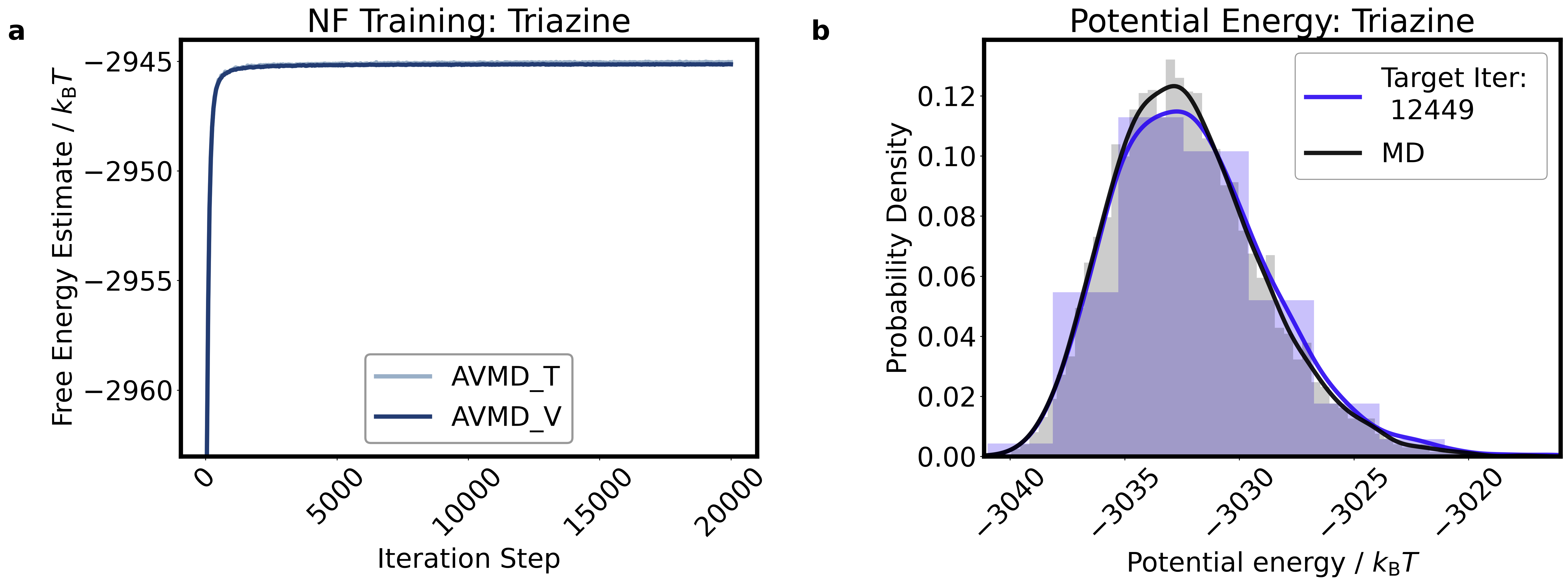}
  \caption[Triazine (gas phase): NF training and potential energy density]{\textbf{a} Training progression of the normalizing flow trained for the gas phase of triazine. \textbf{b} Potential energy density of the normalizing flow model chosen for the free energy calculation, compared with configurations from NVT simulation of triazine. 99.95\% of data points from the normalizing flow model are plotted.}
  \label{fig:si-gas-18_triazine}
\end{figure}

\begin{figure}[htbp]
  \centering
  \includegraphics[width=\linewidth]{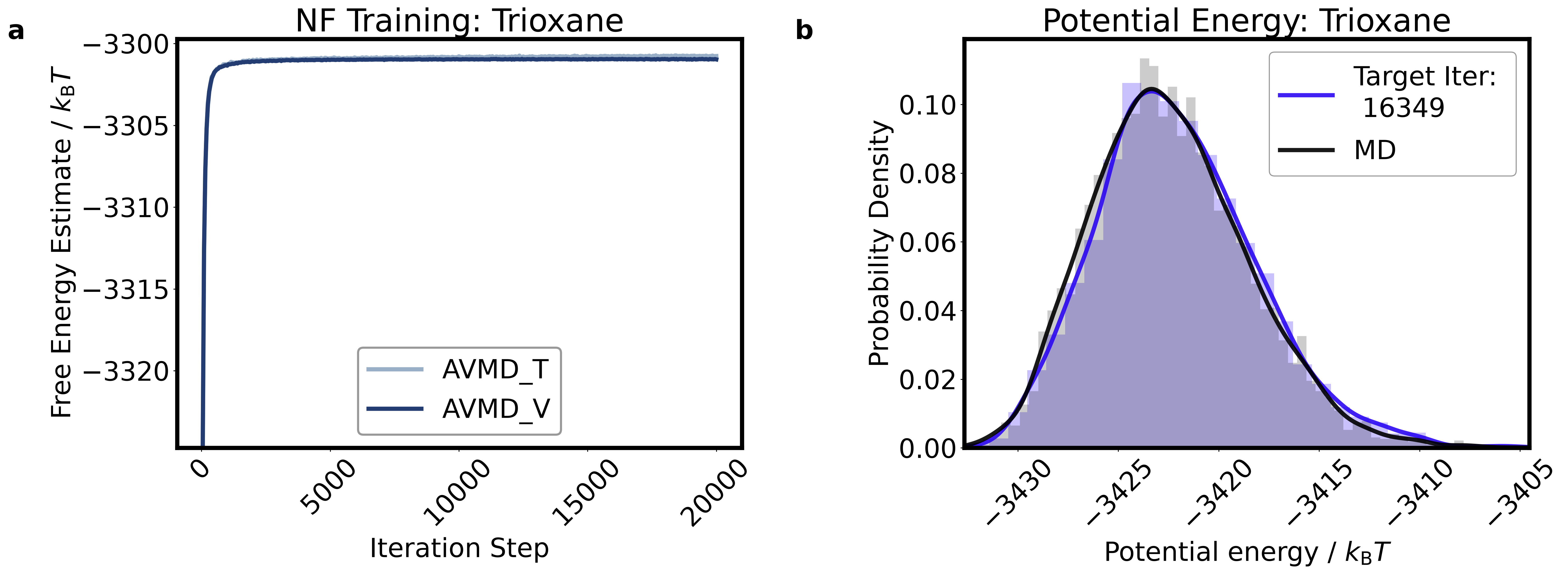}
  \caption[Trioxane (gas phase): NF training and potential energy density]{\textbf{a} Training progression of the normalizing flow trained for the gas phase of trioxane. \textbf{b} Potential energy density of the normalizing flow model chosen for the free energy calculation, compared with configurations from NVT simulation of trioxane. 99.95\% of data points from the normalizing flow model are plotted.}
  \label{fig:si-gas-19_trioxane}
\end{figure}

\begin{figure}[htbp]
  \centering
  \includegraphics[width=\linewidth]{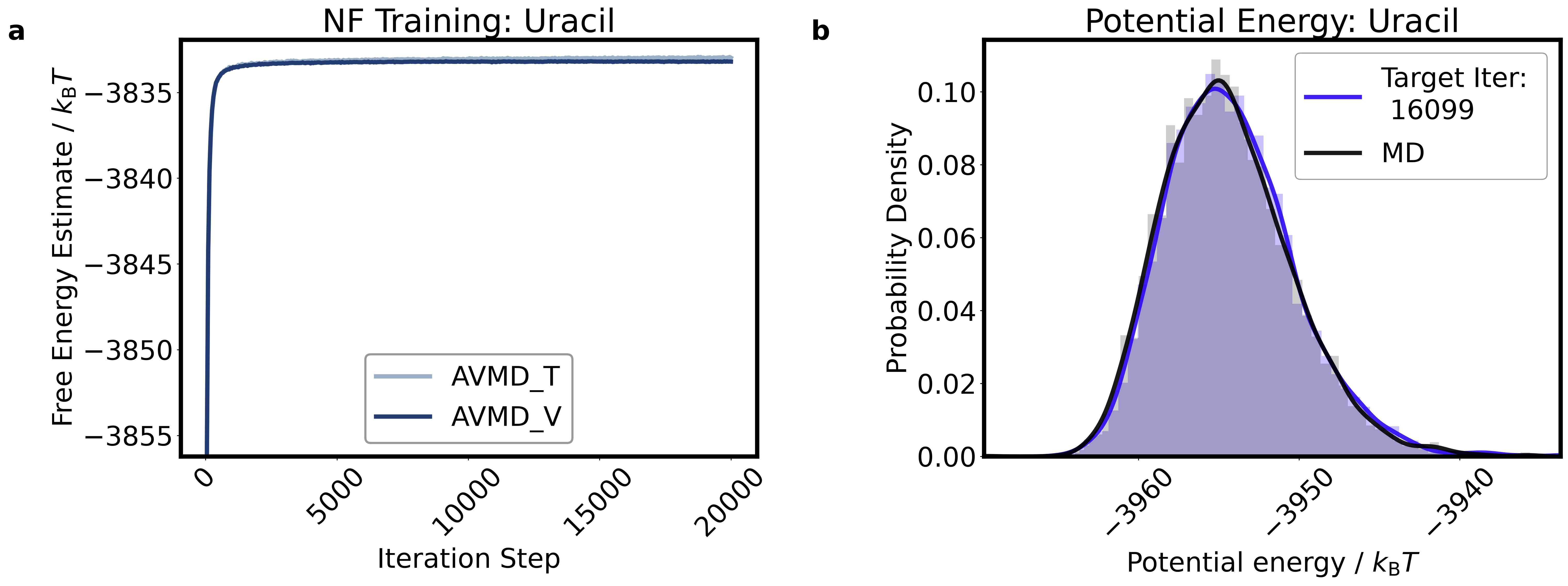}
  \caption[Uracil (gas phase): NF training and potential energy density]{\textbf{a} Training progression of the normalizing flow trained for the gas phase of uracil. \textbf{b} Potential energy density of the normalizing flow model chosen for the free energy calculation, compared with configurations from NVT simulation of uracil. 99.95\% of data points from the normalizing flow model are plotted.}
  \label{fig:si-gas-20_uracil}
\end{figure}

\begin{figure}[htbp]
  \centering
  \includegraphics[width=\linewidth]{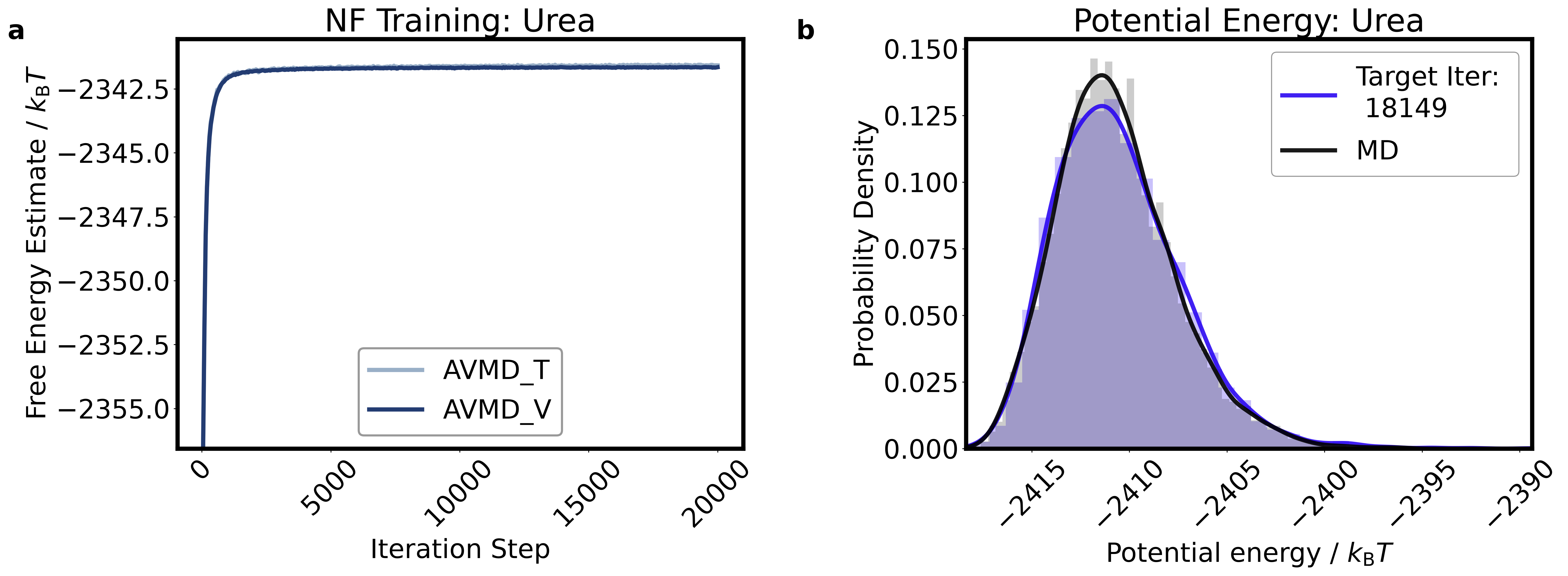}
  \caption[Urea (gas phase): NF training and potential energy density]{\textbf{a} Training progression of the normalizing flow trained for the gas phase of urea. \textbf{b} Potential energy density of the normalizing flow model chosen for the free energy calculation, compared with configurations from NVT simulation of urea. 99.95\% of data points from the normalizing flow model are plotted.}
  \label{fig:si-gas-21_urea}
\end{figure}

\begin{figure}[htbp]
  \centering
  \includegraphics[width=\linewidth]{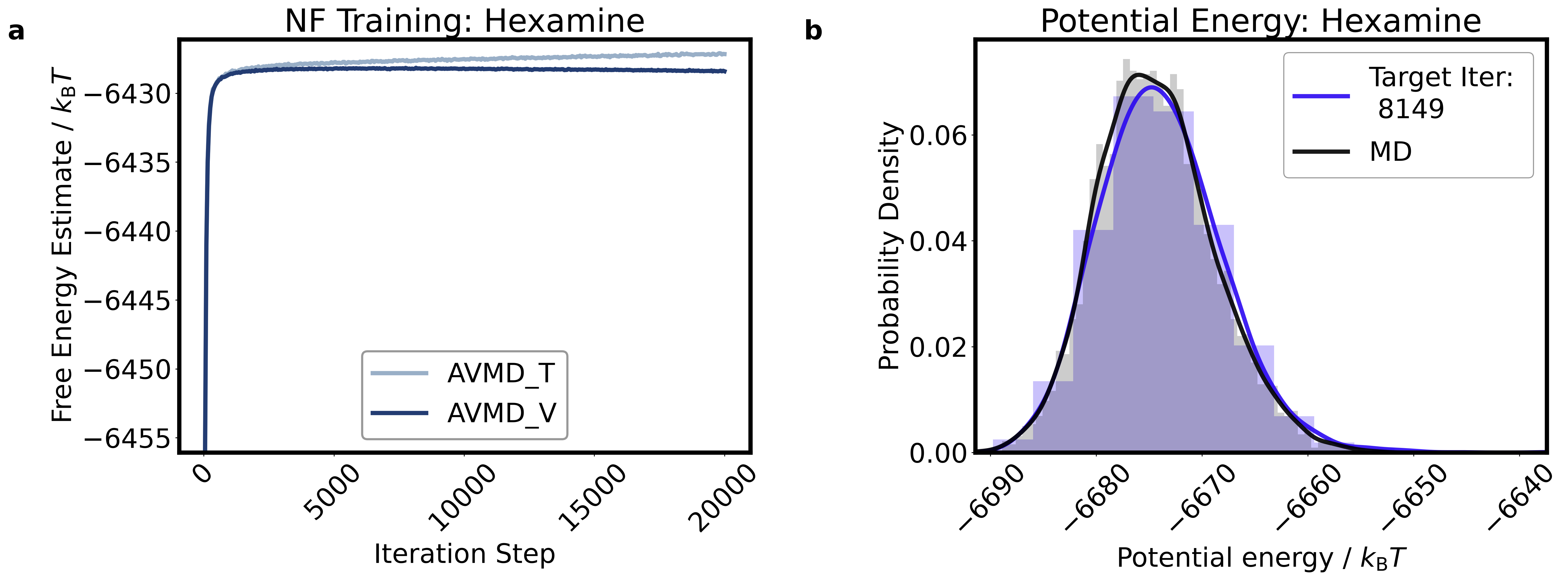}
  \caption[Hexamine (gas phase): NF training and potential energy density]{\textbf{a} Training progression of the normalizing flow trained for the gas phase of hexamine. \textbf{b} Potential energy density of the normalizing flow model chosen for the free energy calculation, compared with configurations from NVT simulation of hexamine. 99.95\% of data points from the normalizing flow model are plotted.}
  \label{fig:si-gas-22_hexamine}
\end{figure}

\begin{figure}[htbp]
  \centering
  \includegraphics[width=\linewidth]{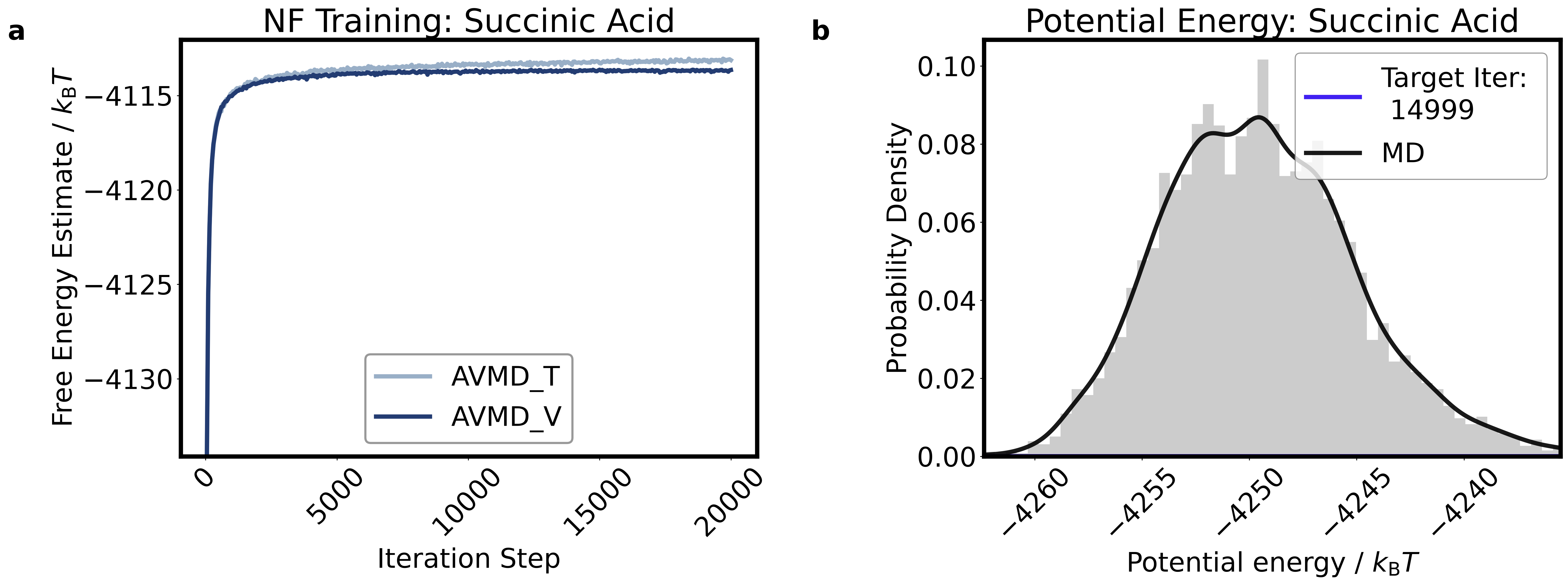}
  \caption[Succinic acid (gas phase): NF training and potential energy density]{\textbf{a} Training progression of the normalizing flow trained for the gas phase of succinic acid. \textbf{b} Potential energy density of the normalizing flow model chosen for the free energy calculation, compared with configurations from NVT simulation of succinic acid. 98\% of data points from the normalizing flow model are plotted.}
  \label{fig:si-gas-23_succinic_acid}
\end{figure}

The training progression of the normalizing flows (NF) for the gas-phase molecules of the X23 dataset is shown in Figures~\ref{fig:si-gas-01_cyclohexanedione}--\ref{fig:si-gas-23_succinic_acid} (part \textbf{a} of each figure). Part \textbf{b} shows the potential energy density obtained from the normalizing flow that maximises the free energy estimate, together with the potential energy distribution from NVT simulations of each system. Unless otherwise stated, the potential energy distributions show 99.95\% of data points from the normalizing flow models. For each system, 5000 configurations were generated from the model; the model used is indicated in the legend of part \textbf{b}. Further implementation details are provided in the main text. The poorest potential energy overlap is observed for the succinic acid molecule (Figure~\ref{fig:si-gas-23_succinic_acid}), where 2.3\% of data points lie outside the range of the NVT simulation samples.

\clearpage

